\documentclass[%
reprint,
nofootinbib,
amsmath,amssymb,
aps,
]{revtex4-2}

\usepackage{graphicx}
\usepackage{dcolumn}
\usepackage{bm}
\usepackage[colorlinks=true,linkcolor=blue,citecolor=blue,urlcolor=blue]{hyperref}
\usepackage{dsfont}
\usepackage{slashed}
\usepackage{multirow}
\usepackage{nicefrac}
\usepackage{booktabs}
\usepackage[usenames]{color}
\usepackage{xcolor}
\usepackage{tikz}
\usetikzlibrary{tikzmark}
\usepackage{array} 
\usepackage{adjustbox}

\usetikzlibrary{tikzmark,calc}

\definecolor{hlyellow}{RGB}{255,242,165}
\definecolor{hlyellowline}{RGB}{235,205,85}
\definecolor{hlblue}{RGB}{215,235,252}
\definecolor{hlblueline}{RGB}{145,190,230}
\definecolor{hlred}{RGB}{255,235,235}
\definecolor{hlredline}{RGB}{235,170,170}

\newcommand{\gr}[1]{\textcolor{black!50}{#1}}

\newcommand{\hl}[2]{\tikzmark{#1-l}#2\tikzmark{#1-r}}
\newcommand{\hlbox}[3]{%
  \draw[rounded corners=3pt, line width=0.4pt, fill=hl#1, draw=hl#1line]
    ([xshift=-3pt,yshift=-\dp\strutbox-1pt]pic cs:#2) rectangle ([xshift=3pt,yshift=\ht\strutbox+1pt]pic cs:#3);}

\newlength{\hlwidth}
\newlength{\hlmargin}
\newcommand{\hlref}{2.47(7)}                        
\newcommand{\hlsetwidth}{%
  \settowidth{\hlwidth}{\hlref}%
  \addtolength{\hlwidth}{2\tabcolsep}%
  \addtolength{\hlwidth}{-2\hlmargin}}
\newcommand{\hlboxc}[3]{%
  \coordinate (hl@c) at ($(pic cs:#2)!0.5!(pic cs:#3)$);
  \draw[rounded corners=3pt, line width=0.4pt, fill=hl#1, draw=hl#1line]
    ([xshift=-0.5\hlwidth,yshift=-\dp\strutbox-1pt]hl@c) rectangle
    ([xshift=0.5\hlwidth,yshift=\ht\strutbox+1pt]hl@c);}

      \newcommand{\vect}[1]{\bm{#1}}
\newcommand{\conjg}[1]{\ensuremath{\hspace{1pt}\overline{\hspace{-1pt}#1\hspace{-1pt}}}\hspace{1pt}}

      \definecolor{violet}{RGB}{111,0,255}
      \definecolor{webgreen}{rgb}{0,0.75,0}
      \definecolor{webred}{rgb}{0.75,0,0}
      \definecolor{webblue}{rgb}{0,0,0.75}
      \definecolor{darkblue}{rgb}{0,0,0.6}
      \definecolor{darkgreen}{rgb}{0,0.5,0.5}
      \definecolor{darkpurple}{rgb}{0.5,0,0.5}
      \definecolor{darkorange}{rgb}{1,0.5,0}
      \definecolor{darkgrey}{rgb}{0.4,0.4,0.4}
      \definecolor{lgray}{rgb}{0.95,0.95,0.95}
      \definecolor{lgreen}{rgb}{0.95,1.00,0.90}
      \definecolor{lred}{rgb}{1.00,0.90,0.80}
      \definecolor{lblue}{rgb}{0.2,0.35,1.00}
      \definecolor{shadecolor}{rgb}{1.00,0.92,0.82}

      \def\bT{\ensuremath{\mathbf{T}}}
      \def\bK{\ensuremath{\mathbf{K}}}
      \def\bG{\ensuremath{\mathbf{G}}}
      \def\bGamma{\ensuremath{\mathbf{\Gamma}}}

      \def\mN{\ensuremath{\mathcal{N}}}

\begin{document}
	
	\preprint{APS/123-QED}
	
	\title{Diquark correlations in the strange and charmed baryon spectrum}
	
	\author{André Torcato$^{1,2}$}
	\email{atorcato@lip.pt}
	    \author{Luca Oberguggenberger$^3$}
	\email{luca.oberguggenberger@uni-graz.at}
    \author{Ana Arriaga$^{2,4}$}
	\email{amarriaga@ciencias.ulisboa.pt}	
    \author{Gernot Eichmann$^3$}
	\email{gernot.eichmann@uni-graz.at}
     \author{M.T. Pe\~na$^{1,2}$}
   \email{teresa.pena@tecnico.ulisboa.pt}

   \affiliation{$^1$Departamento de Física, Instituto Superior Técnico, Universidade de Lisboa,  Av. Rovisco Pais 1, 1049-001 Lisboa, Portugal}
   \affiliation{$^2$Laboratório de Instrumentação e Física Experimental de Partículas, Av. Prof. Gama Pinto 2, 1649-003 Lisboa, Portugal}
   \affiliation{$^3$Institute of Physics, University of Graz, NAWI Graz, Universitätsplatz 5, 8010 Graz, Austria}
   \affiliation{$^4$Faculdade de Ciências, Universidade de Lisboa, Campo Grande, 1749-016 Lisboa, Portugal}

	\begin{abstract}
        We calculate the ground and excitation spectra
       for all baryons with $u$, $d$, $s$ and $c$ quarks and in four quantum number channels $J^P = \{ 1/2^+, 1/2^- , 3/2^+ , 3/2^-\}$.
       For this we solve the covariant quark-diquark Bethe-Salpeter equations including scalar, axialvector, pseudoscalar and vector diquarks. 
       All ingredients of the equations (quark propagators, diquark amplitudes, diquark propagators) are 
       computed  from the underlying quark-quark interaction.
       In addition to masses and excited-state spectra, we calculate orbital angular momentum distributions and  diquark profiles
       for over 200 states. The characteristic excitation patterns for strange and charmed baryons are found to be similar to those for light baryons,
       which indicates that the dynamical  correlations responsible for the spectrum of nucleons and $\Delta$ baryons still persist in charmed baryons.
       Furthermore, in practically all cases the heavy-light diquarks provide the dominant binding in baryons.        Overall, our results show that charmed baryons are not significantly less relativistic than light baryons and, in fact,
       do not substantially differ from them at all.

	\end{abstract}
	
	\maketitle
	
	
	\section{Introduction}
	\label{sec: Introduction}

    Despite major progress in establishing the experimental baryon spectrum over the past decades, our knowledge of strange and charmed baryon excitations remains remarkably sparse compared to the light-baryon sector. Several new states, particularly in the charm sector, have been discovered in recent years at LHCb, Belle and BaBar, yet many predicted excitations are still missing and the spin-parity assignments and internal structure of numerous observed resonances remain uncertain~\cite{Crede:2013kia,Chen:2016spr,Hyodo:2020czb,Klempt:2020bdu,Cheng:2021qpd,Chen:2022asf,Crede:2024hur}.

\begin{figure}[t]
		\centering
		\includegraphics[width=0.98\columnwidth]{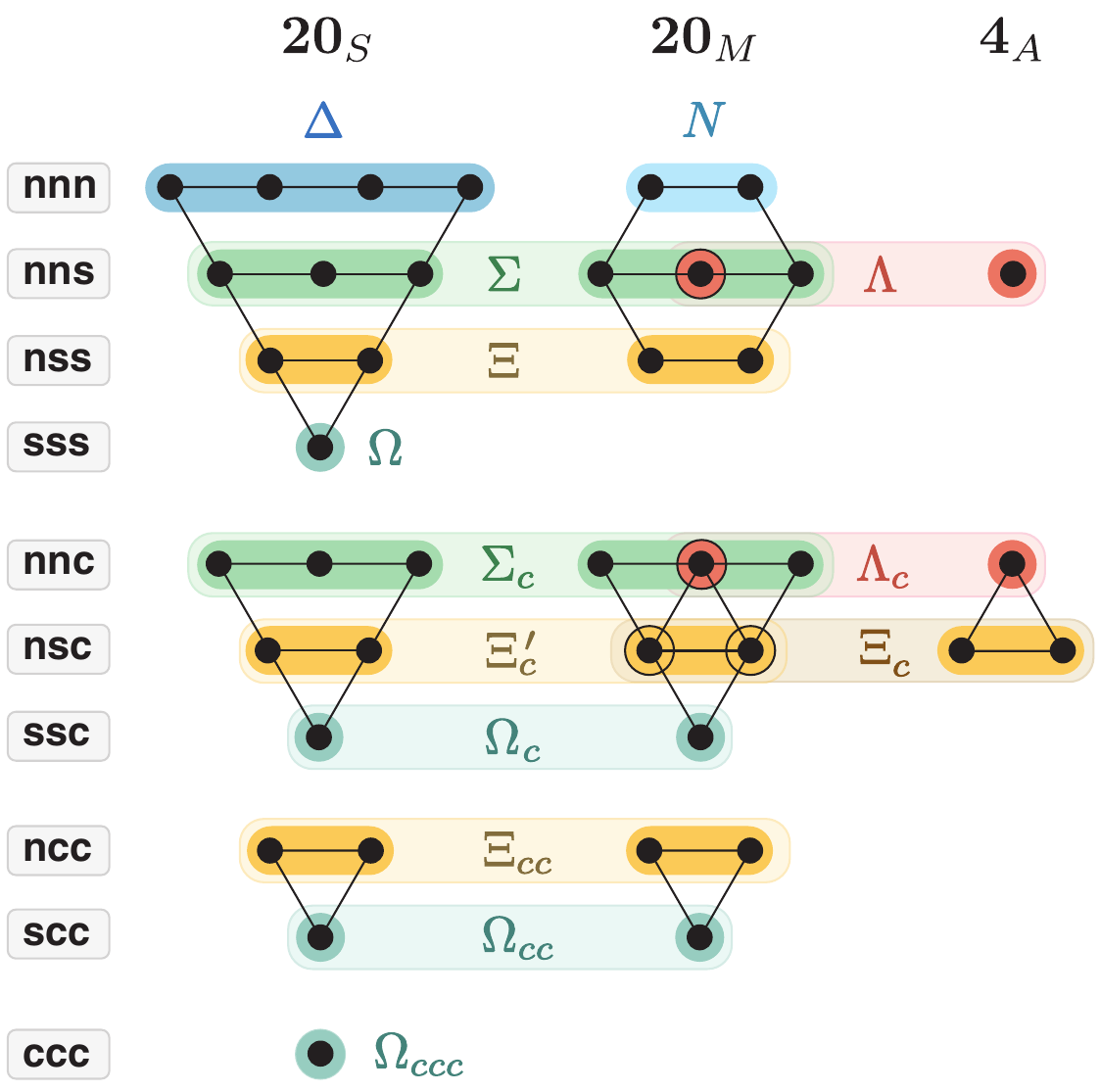}
		\caption{$SU(3)_F$ flavor multiplets for baryons with quark flavors $n=u,d$ (assuming isospin symmetry),
        $s$ and $c$. Their combination gives the $SU(4)_F$ multiplets.}\label{fig:flavor}
	\end{figure}

    Strange and charmed baryons provide an interesting laboratory for studying the nonperturbative dynamics of Quantum Chromodynamics (QCD), since the interplay between light and heavy quarks introduces new scales and patterns of internal correlations. 
    Fig.~\ref{fig:flavor} shows the flavor multiplets obtained from the $SU(4)$ construction
    $\mathbf{4} \otimes \mathbf{4} \otimes \mathbf{4}  = \mathbf{20}_S + \mathbf{20}_{M_S} + \mathbf{20}_{M_A} +  \mathbf{4}_{A} $.
    This results in
    20 totally symmetric flavor wave functions residing in $\mathbf{20}_S$, 20 mixed-symmetric doublets in $\mathbf{20}_{M}$ and four totally antisymmetric
    combinations in $\mathbf{4}_{A}$. For baryons made of light ($n=u,d$) and strange quarks, these are the familiar 
    decuplet, octet and singlet. For charmed baryons, the analogues of the decuplet are the $SU(3)_F$ representations $\bm{6}$, $\bm{3}$ and $\bm{1}$,
    for the octet these are $\bm{6}$, $\bar{\bm{3}}$ and $\bm{3}$, and the partner of the singlet is $\bar{\bm{3}}$
    (we will frequently refer to these as `decuplet-like', `octet-like'and `singlet-like').
    Because the $SU(4)_F$ and $SU(3)_F$ symmetries are broken by the different quark masses but
    the $SU(2)_F$ isospin symmetry still holds approximately, states with the same
     isospin $I$, $I_3$, strangeness $S$ and charm $C$ can mix. 
   This entails an octet-decuplet mixing for $\Sigma$, $\Xi$ and by extension to charm 
    $\Sigma_c$, $\Omega_c$, $\Xi_{cc}$ and $\Omega_{cc}$,
    and an octet-singlet mixing for $\Lambda$ and correspondingly $\Lambda_c$.
    The $\Xi_c$ mixes across all four multiplets, but 
    usually one denotes the $\Lambda$-like $\bar{\bm{3}}$ states    by $\Xi_c$ and the
    $\Sigma$-like $\bm{6}$ states   by $\Xi_c'$.

    The flavor multiplets provide a useful guideline for the expected strange and charmed baryon excitation patterns.
    The  nucleon and $\Delta$ spectra are experimentally
    well established: For each of the spin-parity channels $J^P = 1/2^\pm$, $3/2^\pm$ and $5/2^\pm$,
    the PDG lists between one and five $N$ and $\Delta$ states  with at least a two-star rating~\cite{ParticleDataGroup:2026mpi},
    and the highest experimentally known spin state is a $\Delta$ resonance with $J^P = 15/2^+$.
    Given that the $N(1/2^+)$ and $\Delta(3/2^+)$ ground states have well-established multiplet
    partners across the strange and charm spectra, the same should hold for their excitations and other  quantum numbers.
    One can then expect octet-decuplet-like mixtures ($\Sigma$, $\Xi$, $\Sigma_c$, $\Omega_c$, $\Xi_{cc}$, $\Omega_{cc}$) 
    to resemble superpositions of nucleon and $\Delta$ spectra  shifted in the mass,
    while  octet-singlet-like mixtures ($\Lambda$, $\Lambda_c$) should resemble the nucleon spectrum with the addition of 
    flavor-singlet states, which are typically expected for $J^P = 1/2^-$ and $3/2^-$.
    For the $\Xi_c$ all multiplets mix, which should result in a combination of two nucleon spectra, a $\Delta$ spectrum,
     and further singlet-like states. Such excitation patterns are  natural to expect in quark models~\cite{Capstick:2000qj,Loring:2001kx,Loring:2001ky,Melde:2008yr,Klempt:2009pi,Klempt:2020bdu,Crede:2024hur,Burkert:2025coj}  
    and can also be seen in results from lattice QCD~\cite{Edwards:2011jj,Edwards:2012fx,Padmanath:2013zfa,Padmanath:2015jea,Perez-Rubio:2015zqb,Padmanath:2018zqw,Mathur:2018rwu,Bahtiyar:2020uuj,Dhindsa:2024erk}.
    The same pattern is also clearly visible in our results, as we will discuss  (in connection with Fig.~\ref{fig:mixing}) below.

    Another guiding principle is heavy-quark spin symmetry~\cite{Neubert:1993mb,Hosaka:2016ypm}.
    For singly heavy $qqQ$ baryons, it
    implies that  the spin $\bm{S}_Q$  of the heavy quark in the heavy-quark limit  decouples from all remaining degrees of freedom. 
   As a consequence, both the total angular momentum $\bm{J}$ and the difference $\bm{j}_\ell = \bm{J} - \bm{S}_Q$ are conserved.
   Coupling $\bm{j}_\ell$ and $\bm{S}_Q$ then gives a spin singlet with $J=1/2$ for $j_\ell = 0$,
   and a degenerate doublet $J = j_\ell \pm 1/2$ for $j_\ell > 0$.
    Therefore, singly heavy baryons should arrange themselves in multiplets of the form
   \begin{equation*}
      J^P = \frac{1}{2}^+, \; \frac{1}{2}^-, \; 
            \left( \frac{1}{2}^+, \,\frac{3}{2}^+ \right), \;
            \left( \frac{1}{2}^-, \,\frac{3}{2}^- \right), \;
            \left( \frac{3}{2}^+, \,\frac{5}{2}^+ \right), 
   \end{equation*}
   etc. 
   The heavy quark may then be thought of as a static color source for the two light quarks.
   One should note, however, that heavy-quark spin symmetry alone does not imply light diquark clustering, i.e., it does not prefer
    $(qq)Q$ configurations with a light $qq$ diquark over  heavy-light diquark configuration $(qQ)q$.
   Such expectations rely on further dynamical assumptions and are often explored in nonrelativistic quark models.    
   By contrast, our covariant calculations  show that  the $(qQ)q$ configurations usually dominate over $(qq)Q$,
   which is a  consequence of quark exchange as the  binding mechanism~\cite{Yin:2019bxe,Yin:2021uom,Torcato:2023ijg}.

   For doubly heavy $qQQ$ baryons, heavy-quark-diquark symmetry similarly implies that the heavy $QQ$ diquark
   eventually becomes a pointlike color-antitriplet source analogous to a $\bar{Q}$ quark.
   This leads to relations between  mass splittings of $qQQ$ baryons and those of $q\bar{Q}$ mesons, among other quantities,
   as well as between $QQ\bar{q}\bar{q}$ tetraquarks and $qQQ$ baryons, which have been explored in effective field theories
   such as (p)NRQCD and Born-Oppenheimer approaches~\cite{Brambilla:1999xf,Braaten:2014qka,Bicudo:2017szl,Soto:2020xpm,Berwein:2024ztx}.
   However, it  does also not imply a dominance of $q(QQ)$ over $(qQ)Q$ diquark configurations in a baryon,
   and we will see that even for doubly charmed baryons the heavy-light diquarks provide the larger contributions.
   
   In general, the important role of diquarks in the structure of baryons is well-established~\cite{Barabanov:2020jvn}.    
   The $SU(3)$ relation $\mathbf{3}\otimes \mathbf{3} = \conjg{\mathbf{3}}_A \oplus \mathbf{6}_S$ 
     implies that color-antitriplet diquarks combine with the remaining quark
     to form a color-singlet baryon. The $qq$ interaction in the antitriplet channel is attractive,
     which gives rise to strong $qq$ correlations. 
    Moreover, the leading irreducible three-body force between three quarks in a baryon mediated by the three-gluon vertex 
     vanishes due to color, which provides further support for the dominance of $qq$ interactions~\cite{Eichmann:2016yit}.

    In this work we employ functional methods via Dyson-Schwinger equations (DSEs),
    Bethe-Salpeter equations (BSEs) and Faddeev equations, which allow one to calculate hadron observables from the underlying quark and gluon
    $n$-point correlation functions of QCD~\cite{Roberts:1994dr,Alkofer:2000wg,Cloet:2013jya,Eichmann:2016yit,Sanchis-Alepuz:2017jjd,Ding:2022ows}; see~\cite{Eichmann:2025wgs,Huber:2025cbd,Binosi:2026tre} for recent pedagogical introductions.
    Our starting point is the covariant three-quark Faddeev equation, which is an exact equation in QCD~\cite{Eichmann:2009qa,Eichmann:2016yit,Sanchis-Alepuz:2017jjd}.
    By neglecting  irreducible three-body interactions and approximating the $qq$ four-point function by a sum over diquark correlations,
    one can convert it into a quark-diquark BSE where the quarks and diquarks interact through quark exchange~\cite{Cahill:1988dx,Cahill:1988zi,Reinhardt:1989rw,Hellstern:1997pg,Oettel:1998bk}.
    
    The quark-diquark BSE has been frequently employed for investigating  light baryons, see~\cite{Eichmann:2016yit,Barabanov:2020jvn} for reviews.
    It turns out that once all its ingredients are computed self-consistently, the spectra and form factors of baryons
     from the three-quark and quark-diquark calculations are almost the same~\cite{Eichmann:2016hgl,Eichmann:2016yit}.
     In fact, the emergence of diquark correlations  in baryons is almost unavoidable:
     Even though they are not directly visible in the three-quark equation, it generates them dynamically, just like
     the analogous four- and five-quark equations dynamically generate meson-meson and meson-baryon coupled channels~\cite{Eichmann:2015cra,Hoffer:2024alv,Eichmann:2025gyz}.
     The longstanding question of whether baryon excitations are dominated
     by a three-quark or quark-diquark structure is therefore somewhat misleading:
      such a distinction may arise in approximations, e.g., with pointlike diquarks,
     but  largely disappears once diquark correlations are treated  systematically.

      While there is a body of work on hyperon spectroscopy in the quark-diquark and three-quark approaches~\cite{Sanchis-Alepuz:2011egq,Sanchis-Alepuz:2014sca,Qin:2019hgk,Miramontes:2026fhw,Chen:2012qr,Lu:2017cln,Yin:2019bxe,Yin:2021uom,Chen:2019fzn,Liu:2023reo,Eichmann:2018adq},
      the charm sector is not yet as well explored. In Refs.~\cite{Sanchis-Alepuz:2012reb,Qin:2018dqp,Qin:2019hgk} the three-quark equation was solved 
      for baryons with three identical quarks and in~\cite{Qin:2018dqp,Qin:2019hgk} extended to unequal-mass baryons using an equal-spacing rule. 
      In Refs.~\cite{Yin:2019bxe,Yin:2021uom} the full baryon spectrum was calculated in a quark-diquark approach based on a $qq$ contact interaction.
      In our preceding work~\cite{Torcato:2023ijg} we computed the $\Sigma_c$ and $\Lambda_c$ baryons in the quark-diquark approach
      using a rainbow-ladder interaction, where the $qq$ kernel is approximated by momentum-dependent gluon exchange.
     
     Extending Refs.~\cite{Eichmann:2009zx,Eichmann:2011aa,Eichmann:2016hgl,Eichmann:2018adq,Torcato:2023ijg}, our present work is the first fully consistent rainbow-ladder quark-diquark calculation
      of the complete baryon spectrum including light, strange and charm quarks and for quantum numbers $J^P = 1/2^\pm$ and $3/2^\pm$.
      It turns out that this setup also naturally accommodates heavy baryons.
      Once the quark-quark interaction is fixed in the meson sector, all further quark, diquark and baryon properties are calculated
      self-consistently, which also implies that no parameters are needed in the baryon sector.
      The exceptions are the normalizations of the unequal-mass $ns$, $nc$ and $sc$ diquarks, which for technical reasons explained in Sec.~\ref{sec:parameters}
      we need to readjust to certain baryon ground states.
      Also the aforementioned flavor breaking and mixing is automatic in the quark-diquark BSE:
      $SU(4)_F$ symmetry is explicitly broken by the different light, strange and charm current-quark masses,
      and flavor mixing is automatic so that all computed spectra correspond to mixed states.

      What our approach currently does not accommodate are meson-baryon interactions.
      There are many well-established exotic states with molecular components in the heavy-meson sector ~\cite{Chen:2016qju,Lebed:2016hpi,Esposito:2016noz,Ali:2017jda,Olsen:2017bmm,Guo:2017jvc,Liu:2019zoy,Brambilla:2019esw}.
      Given the experimental evidence for pentaquarks with hidden charm,
       exotic baryons with open charm may exist as well and mix with  three-quark states, especially if they are close to meson-baryon thresholds.
      There have been numerous predictions for such states from effective field theories~\cite{Hofmann:2005sw,Romanets:2012hm,
Liang:2014kra,Debastiani:2017ewu,Dias:2018qhp,Yu:2018yxl,Wang:2020dhf}.
      Our setup does not consider  multiquark components, but in Sec.~\ref{sec: Results} we  discuss how they can be implemented in the future. 
      Therefore, the baryon properties we compute in this work should be viewed as three-quark results without meson-baryon admixtures.
      
      This paper is organized as follows. In Sec.~\ref{sec: Methodology}, we discuss the quark-diquark BSE and its numerical implementation.
      In Sec.~\ref{sec: Results}, we present our results for the baryon spectra and their orbital-angular momentum and diquark compositions.
      Comparisons with the PDG and lattice QCD results are made where possible. 
      In Sec~\ref{sec: Conclusions} we discuss the main takeaways from our results and give a brief outlook. 
      Further details on the calculations can be found in the appendices.


	\section{Methodology}
	\label{sec: Methodology}

	\subsection{Quark-diquark BSE}
	\label{subsec: Quark-diquark BSE}

\begin{figure}[t]
		\centering
		\includegraphics[width=1\columnwidth]{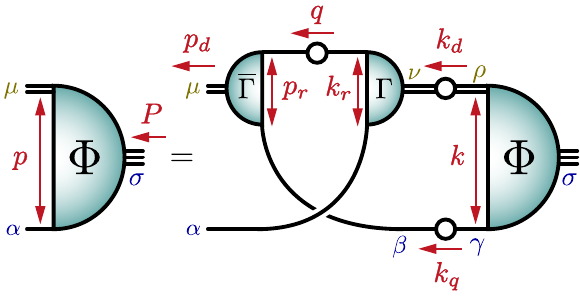}
		\caption{Quark-diquark BSE from Eq.~\eqref{qdq-bse}. Single and double lines with circles are dressed quark and diquark propagators. $\mathbf{\Gamma}$ is the diquark amplitude,
        $\overline{\mathbf{\Gamma}}$
        its charge conjugate, and
        $\mathbf{\Phi}$  is the quark-diquark amplitude.}\label{fig:qdq-bse}
	\end{figure}

	Our starting point is the quark-diquark BSE shown in Fig.~\ref{fig:qdq-bse},
    which describes the binding of the baryon through  iterated quark exchange between 
    the quark and the diquark~\cite{Cahill:1988dx,Cahill:1988zi,Reinhardt:1989rw,Hellstern:1997pg,Oettel:1998bk}.
    It amounts to coupled linear homogeneous integral equations for the quark-diquark Bethe-Salpeter amplitudes (BSAs), which are given by  
           \begin{equation}\label{qdq-bse}
           \begin{split}
              &\big[\mathbf\Phi^{\mu\ldots}(p,P)\big]_{\alpha\sigma} = \int \!\!\frac{d^4k}{(2\pi)^4}\,\big[\mathbf K_\text{Q-DQ}^{\mu\ldots \nu\ldots}\big]_{\alpha\beta} \\
              &\qquad \times \big[S(k_q)\big]_{\beta\gamma}\,D^{\nu\ldots\rho\ldots}(k_d)\,\big[\mathbf\Phi^{\rho\ldots}(k,P)]_{\gamma\sigma}\,.
           \end{split}
           \end{equation}
   The baryon's quark-diquark BSA $\mathbf\Phi^{\mu(\sigma)}(p,P)$ 
     depends on the quark-diquark relative momentum $p$ and the onshell baryon momentum $P$, where
    $P^2 = -M_B^2$ identifies the mass $M_B$ of the respective baryon.
    The Lorentz indices depend on the spin of the baryon and its diquark content (see Sec.~\ref{sec:bsa} below)
    and the Dirac indices refer to the quark ($\alpha$) and the baryon ($\sigma$).
    $S(k_q)$ is the dressed quark propagator and $D^{\nu\ldots\rho\ldots}(k_d)$ the
      diquark propagator  with quark and diquark momenta $k_q$ and $k_d$, respectively.
    The quark-diquark kernel is given by
           \begin{equation}
                \mathbf K_\text{Q-DQ}^{\mu\ldots \nu\ldots} =  \mathbf{\Gamma}^{\nu\ldots}(k_r,k_d)\,S^T(q)\,\conjg{\mathbf{\Gamma}}^{\mu\ldots}(p_r,p_d)\,,
           \end{equation}
     where $\mathbf{\Gamma}^{\mu\ldots}$ is the diquark BSA, $\conjg{\mathbf{\Gamma}}^{\mu\ldots}$ its charge conjugate
     and the subscript $T$ on the exchanged quark propagator denotes a matrix transpose.
     For further details we refer to Appendix~\ref{subappendix: Singularities restrictions} and Refs.~\cite{Eichmann:2009zx,Eichmann:2016yit}.
     
     The ingredients in the quark-diquark BSE are the dressed quark propagator for light ($n=u/d$), strange ($s$) and charm ($c$) quarks,
     the diquark BSAs for $nn$, $ns$, $nc$, $ss$, $sc$ and $cc$ diquarks, and the respective diquark propagators.
     We  calculate them beforehand from their quark DSEs, diquark BSEs and two-body scattering equations in a rainbow-ladder truncation,
     see Appendix~\ref{appendix: Diquark BSE} for details.

     \subsection{Diquarks} \label{sec:diquarks}

    In this work we implement scalar ($J^P = 0^+$), axialvector ($1^+$), pseudoscalar ($0^-$) and vector ($1^-$) diquarks.
    The scalar diquarks (often called the `good' diquarks) are the lightest ones;
    for light $u/d$ quarks their typical mass scales are around 800~MeV. 
    A scalar-diquark BSA ${\mathbf\Gamma}^0$ is constructed from four Dirac tensors  whose leading one is   $\gamma_5 C$, 
    where $C = \gamma^4 \gamma^2$ is the charge-conjugation matrix.
    The axialvector (`bad') diquarks with ${\mathbf\Gamma}^\mu \sim \gamma^\mu C$ 
    are equally important for describing the baryon spectrum
    and have masses around 1~GeV for light $u/d$ quarks.
    The heavier pseudoscalar diquarks (${\mathbf\Gamma}^5 \sim C$) 
    and vector diquarks (${\mathbf\Gamma}^{5\mu} \sim \gamma^\mu \gamma_5 C$) still play an important role for negative-parity baryons~\cite{Maris:2002yu,Roberts:2011cf,Chen:2012qr,Eichmann:2016jqx,Eichmann:2016hgl,Chen:2017pse,Lu:2017cln}.
    Using a combined notation for  scalar ($\mu=0$), axialvector ($\mu=1\dots 4$), pseudoscalar ($\mu=5$) and vector diquarks ($\mu=6\dots 9$),
    the diquark BSAs in Lorentz/Dirac, flavor and color space can  be collectively written as
    \begin{equation}\label{diquark-BSA}
    \mathbf{\Gamma}^{\mu}(p,P) = \Gamma^{\mu}(p,P)\otimes \text{Flavor} \otimes \frac{\varepsilon_{ABC}}{\sqrt{2}} \,.
    \end{equation}
    The color subscripts $A$, $B$, $C$ refer to the quark and diquark legs.
    The Lorentz-Dirac part $\Gamma^{\mu}(p,P)$ depends on the relative momentum $p$ between the quarks and the total diquark momentum $P$,
    and we include all tensors in the basis
    (see Appendix~\ref{sec:dq-basis} for details).

\begin{figure}[t]
		\centering
		\includegraphics[width=1\columnwidth]{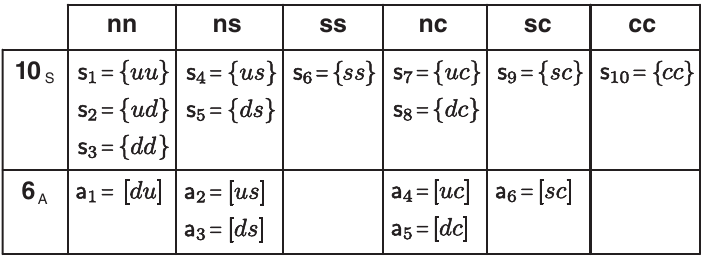}
		\caption{Diquark flavor wave functions in $SU(4)_F$, 
       with $[ab] = \frac{1}{\sqrt{2}}(ab-ba)$, $\{ab\}=\frac{1}{\sqrt{2}}(ab+ba)$ for $a \neq b$ and $\{aa\} = aa$.}\label{fig:dq-flavor}
	\end{figure}

     To describe the spectrum of baryons made of $u$, $d$, $s$ and $c$ quarks,
     one must consider six flavor combinations of diquarks:
     $nn$, $ns$, $nc$, $ss$, $sc$ and $cc$, where $n=u,d$ denotes the light quarks. 
     Their  $SU(4)_F$ flavor wave functions are built from $\mathbf{4} \otimes \mathbf{4} = \mathbf{10}_S \oplus \mathbf{6}_A$
     and collected in Fig.~\ref{fig:dq-flavor}.
    We denote the ten symmetric combinations in $\mathbf{10}_S$ by $\mathsf{s}_i$ 
    and the four antisymmetric ones in $\mathbf{4}_A$ by $\mathsf{a}_i$. 

    The Pauli principle demands the diquark BSAs to be fully antisymmetric under exchange of the quark momenta and corresponding
    Dirac, flavor and color indices.
    Because the color part in Eq.~\eqref{diquark-BSA} is  antisymmetric,
    this implies that an (anti-)symmetric flavor part must be coupled to  an (anti-)symmetric
     Lorentz-Dirac part. Since $\gamma_5 C$ and $C$ are antisymmetric in the Dirac indices and $\gamma^\mu C$ is symmetric,
     scalar and pseudoscalar diquarks for equal quark masses are antisymmetric in flavor while
axialvector and vector diquarks are symmetric:
     \begin{equation}\label{diquark-symmetry}
        \Gamma^0 \otimes \mathsf{a}_i\,, \quad
        \Gamma^\mu \otimes \mathsf{s}_i\,, \quad
        \Gamma^5 \otimes \mathsf{a}_i\,, \quad
        \Gamma^{5\mu} \otimes \mathsf{s}_i\,.
     \end{equation}

     For diquarks with unequal quark masses, the Pauli principle still holds
     but the diquark amplitudes calculated from their BSEs no longer have a definite symmetry.
     In principle one would need to symmetrize and antisymmetrize them,
     so that the symmetric combination comes with $\mathsf{s}_i$ and the 
     antisymmetric one with $\mathsf{a}_i$.
     In this way, e.g., a scalar diquark can pick up corrections that are symmetric in flavor and  scale with the quark mass difference. 
     We do not implement this here as it would go far beyond the scope of the present work.
     Due to the momentum partitioning for heavy-light diquarks,
     the calculable domains of the exchanged amplitudes are much narrower and would require contour deformations
     to avoid singularities in the integrands.
     Instead, we keep the identification in Eq.~\eqref{diquark-symmetry}
     and adjust the normalization factors of the diquark amplitudes with unequal quark content ($ns$, $nc$ and $sc$)
     to reproduce certain ground states in the spectrum,
     see  Sec.~\ref{sec:parameters} for further discussions.

     \subsection{Quark-diquark amplitudes} \label{sec:bsa}
     
     The quark-diquark BSAs in Eq.~\eqref{qdq-bse} carry a Lorentz-Dirac, flavor and color structure:
     \begin{equation}\label{phi-general}
        \mathbf\Phi^{\mu\ldots}(p,P) = \Phi^{\mu\ldots}(p,P) \otimes \text{Flavor}  \otimes \frac{\delta_{AB}}{\sqrt{3}} \,.
     \end{equation}
     The flavor wave functions will be discussed in Sec.~\ref{sec:flavor}.
     The color wave function $\delta_{AB}/\sqrt{3}$ is the same for all baryons; 
     the subscript $A$ refers to the quark and $B$ to the diquark. Combined with the color wave function
      of the diquark in Eq.~\eqref{diquark-BSA}, this amounts to a color factor $-1$ in front of the quark-diquark kernel.
     
     Let us now determine the structure of the Lorentz-Dirac amplitudes $\Phi^{\mu\ldots}(p,P)$.
     In this work we consider baryons with spin $J=\nicefrac{1}{2}$ and $J=\nicefrac{3}{2}$.
     For a $J^P=\nicefrac{1}{2}^+$ state, the quark-diquark BSA components associated with scalar, axialvector and pseudoscalar diquarks take the most general form
     \begin{equation}\label{phi-decomp-12}
     \begin{split}
        \Phi^0(p,P) &= \sum_{k=1}^2 f_k^S(p^2,z)\,\tau_k(p,P)\,\Lambda_+(P)\,, \\
        \Phi^\mu(p,P) &= \sum_{k=3}^8 f_k^A(p^2,z)\,\tau_k^\mu(p,P)\,\gamma_5 \Lambda_+(P)\,, \\
        \Phi^5(p,P) &= \sum_{k=1}^{2} f_k^P(p^2,z)\,\tau_k(p,P)\,\gamma_5\Lambda_+(P)\,, \\
        \Phi^{5\mu}(p,P) &= \sum_{k=3}^{8} f_k^V(p^2,z)\,\tau_k^\mu(p,P)\,\Lambda_+(P)\,,
     \end{split}
     \end{equation}
     respectively. $\Lambda_+(P) = (\mathds{1} + \hat{\slashed{P}})/2$ is the positive-energy projector,
     with $\hat{P} = P/(iM_B)$  the normalized baryon momentum. 
     The $\tau_k^{(\mu)}(p,P)$ are the Lorentz-covariant basis tensors and 
     the $f_k(p^2,z)$, with $z = \hat{p}\cdot \hat{P}$,  the respective Lorentz-invariant dressing functions.
     These encode the dynamics and are determined by the quark-diquark BSE. 
     The amplitude of a $J^P=\nicefrac{1}{2}^+$ baryon made of scalar, axialvector, pseudoscalar and vector diquarks therefore
     depends at most on 16 dressing functions.
     For $J^P=\nicefrac{1}{2}^-$ states the instances of $\gamma_5$ in Eq.~\eqref{phi-decomp-12} must be swapped, so that 
     the scalar- and vector-diquark components $\Phi^0$ and $\Phi^{5\mu}$ come with $\gamma_5$.

     For a $J^P=\nicefrac{3}{2}^+$ state, the analogous decomposition is
     \begin{equation}\label{phi-decomp-32}
     \begin{split}
        \Phi^{0\nu}(p,P) &= \sum_{k=1}^{2} f_k^S(p^2,z)\,\tau_k^\rho(p,P)\,\gamma_5\,\mathds{P}^{\rho\nu}(P)\,, \\
        \Phi^{\mu\nu}(p,P) &= \sum_{k=3}^{10} f_k^A(p^2,z)\,\tau_k^{\mu\rho}(p,P)\,\mathds{P}^{\rho\nu}(P)\,, \\
        \Phi^{5\nu}(p,P) &= \sum_{k=1}^{2} f_k^P(p^2,z)\,\tau_k^\rho(p,P)\,\mathds{P}^{\rho\nu}(P)\,, \\
        \Phi^{5\mu\nu}(p,P) &= \sum_{k=3}^{10} f_k^V(p^2,z)\,\tau_k^{\mu\rho}(p,P)\,\gamma_5\,\mathds{P}^{\rho\nu}(P)\,.
     \end{split}
     \end{equation}
     The Rarita-Schwinger projector for a spin-$3/2$ particle is 
     \begin{equation}
         \mathds{P}^{\mu\nu}(P) = \Lambda_+(P)\left( T^{\mu\nu}_P - \tfrac{1}{3} \gamma^\mu_\perp \gamma^\nu_\perp\right),
     \end{equation}
     where 
     $T^{\mu\nu} = \delta^{\mu\nu} - \hat{P}^\mu \hat{P}^\nu$ is the transverse projector 
     and $\gamma^\mu_\perp = T^{\mu\nu}_P\,\gamma^\nu$ are the transversely projected $\gamma$-matrices.
     The Rarita-Schwinger projector satisfies $\slashed{\hat{P}} \Lambda_+ = \Lambda_+$
     and $\hat{P}^\mu \mathds{P}^{\mu\nu} = \gamma^\mu \mathds{P}^{\mu\nu} = 0$.
     For a $J^P=\nicefrac{3}{2}^-$ amplitude one must again swap $\gamma_5$.
     
     The basis tensors in Eqs.~(\ref{phi-decomp-12}--\ref{phi-decomp-32}) are collected in Table~\ref{table:basis}.
     They can be arranged into eigenstates of quark-diquark spin and orbital angular momentum
     in the baryon's rest frame~\cite{Oettel:1998bk,Eichmann:2011aa,Eichmann:2016yit}. 
     The resulting partial-wave decomposition is shown
     in the right columns of the table, where $s$ denotes the quark-diquark spin and $l$ its orbital angular momentum.
     The eigenstates of the orbital angular momentum operator $L^2$ can be determined from the Lorentz structure alone:
     If we define $r^\alpha = \widehat{p_\perp}^\alpha$ as the unit vector corresponding to the transversely projected
     relative momentum $p_\perp^\alpha = T^{\alpha\beta}_P p^\beta$,
     then tensors without a dependence on $r^\alpha$ carry $l=0$,
     and the remaining eigenvectors are $r^\alpha$ $(l=1)$, $3\,r^\alpha r^\beta - T_P^{\alpha\beta}$ $(l=2)$,
     and $5\,r^\alpha r^\beta r^\gamma - T_P^{\alpha\beta}r^\gamma - T_P^{\beta\gamma}r^\alpha - T_P^{\gamma\alpha}r^\beta$
     $(l=3)$.
     For the scalar and pseudoscalar quark-diquark amplitudes, 
     the spin operator is simply $S^2 = \frac{3}{4}\,\mathds{1}$, which  implies that 
     they automatically carry $s=1/2$. For axialvector and vector diquarks, the operator is 
     $(S^2)^{\mu\nu} = \frac{3}{4}\,(\delta^{\mu\nu} - \Lambda^{\mu\nu}) + \frac{15}{4}\,\Lambda^{\mu\nu}$ 
     with $\Lambda^{\mu\nu} = T^{\mu\nu}_P - \tfrac{1}{3} \gamma^\mu_\perp \gamma^\nu_\perp$,
     which applied to the tensors in Eqs.~(\ref{phi-decomp-12}--\ref{phi-decomp-32}) returns either $s=1/2$ or $s=3/2$~\cite{Eichmann:2011aa}.
     
     All in all, a $J^P=\nicefrac{1}{2}^\pm$ baryon contains $l=0$  ($s$ waves), $l=1$ ($p$ waves) and $l=2$ components ($d$ waves), while
     for a $J^P=\nicefrac{3}{2}^\pm$ baryon also $l=3$ is possible.
     Due to Poincaré invariance, baryons can carry any value of $l$ according to $J = |l-s| \dots l+s$, without any
     restriction on parity like in the nonrelativistic quark model.      Their orbital angular momentum profiles can serve as a `fingerprint' for a given state, 
     as will be discussed  further in Sec.~\ref{sec:oam} and in the results section.

            \begin{table}
                \centering
                \begin{adjustbox}{max width=\columnwidth}
                \renewcommand{\arraystretch}{1.3}
                \setlength{\extrarowheight}{1pt}
                \setlength{\tabcolsep}{7pt}
                \begin{tabular}{| c | l | >{$}l<{$} | c | c |}
                    \hline
                    \(J^P\) & Diquark & \multicolumn{1}{c|}{Tensor} & \(s\) & \(l\) \\
                    \hline\hline
                    \multirow{8}{*}{\(\dfrac{1}{2}^\pm\)}
                      & SC, PS: & \mathds{1}                                                            & \(\nicefrac{1}{2}\) & 0 \\
                      & $\tau_{k\,=\,1,2}$ & i\slashed{r}                                                          & \(\nicefrac{1}{2}\) & 1 \\[3pt]
                    \cline{2-5}
                      & AV, VC: & \tfrac{1}{\sqrt{3}}\,\gamma^\mu_T                                 & \(\nicefrac{1}{2}\) & 0 \\
                      & $\tau_{k\,=\,3\dots 8}^\mu$       & \hat{P}^\mu                                                       & \(\nicefrac{1}{2}\) & 0 \\
                      &        & \tfrac{1}{\sqrt{3}}\,\gamma^\mu_T\,i\slashed{r}                   & \(\nicefrac{1}{2}\) & 1 \\
                      &        & \hat{P}^\mu\,i\slashed{r}                                         & \(\nicefrac{1}{2}\) & 1 \\
                      &        & \tfrac{i}{\sqrt{6}}\left(\gamma^\mu_T\,\slashed{r} - 3 r^\mu\right)& \(\nicefrac{3}{2}\) & 1 \\
                      &        & \tfrac{1}{\sqrt{6}}\left(\gamma^\mu_T - 3 r^\mu \slashed{r}\right) & \(\nicefrac{3}{2}\) & 2 \\[3pt]
                    \hline\hline
                    \multirow{10}{*}{\(\dfrac{3}{2}^\pm\)}
                      & SC, PS: & \sqrt{3}\,i r^\rho                                               & \(\nicefrac{1}{2}\) & 1 \\
                      & $\tau_{k\,=\,1,2}^\rho$       & \sqrt{3}\,r^\rho \slashed{r}                                     & \(\nicefrac{1}{2}\) & 2 \\[3pt]
                    \cline{2-5}
                      & AV, VC: & \delta^{\mu\rho}                                              & \(\nicefrac{3}{2}\) & 0 \\
                      & $\tau_{k\,=\,3 \dots 10}^{\mu\rho}$       & \tfrac{i}{\sqrt{5}}\left(2\,\gamma_T^\mu\,r^\rho - 3\,\delta^{\mu\rho}\slashed{r}\right) & \(\nicefrac{3}{2}\) & 1 \\
                      &        & \sqrt{3}\,\hat{P}^\mu\,i r^\rho                               & \(\nicefrac{1}{2}\) & 1 \\
                      &        & \gamma_T^\mu\,i r^\rho                                        & \(\nicefrac{1}{2}\) & 1 \\
                      &        & \sqrt{3}\,\hat{P}^\mu\,r^\rho\slashed{r}                      & \(\nicefrac{1}{2}\) & 2 \\
                      &        & \gamma_T^\mu\,r^\rho\slashed{r}                               & \(\nicefrac{1}{2}\) & 2 \\
                      &        &  -\gamma_T^\mu\,r^\rho\slashed{r} - \delta^{\mu\rho} + 3\,r^\mu r^\rho & \(\nicefrac{3}{2}\) & 2 \\
                      &        & \tfrac{i}{\sqrt{5}}\left(\delta^{\mu\rho}\slashed{r} + \gamma_T^\mu\,r^\rho - 5\,r^\mu r^\rho\slashed{r}\right) & \(\nicefrac{3}{2}\) & 3 \\[3pt]
                    \hline
                \end{tabular}
                \end{adjustbox}
                \caption{Orthonormal basis elements for quark-diquark amplitudes of baryons with \(J = \frac{1}{2}\) and \(J = \frac{3}{2}\),
                         see Eqs.~(\ref{phi-decomp-12}--\ref{phi-decomp-32}), together with the eigenvalues
                         \(s(s+1)\) and \(l(l+1)\) of the quark-diquark spin \(S^2\) and orbital angular momentum \(L^2\).}
                \label{table:basis}
            \end{table}

	\subsection{Flavor structure}
	\label{sec:flavor}

	To build the flavor wave functions for the quark-diquark amplitudes in Eq.~\eqref{phi-general},     
    we start from the $SU(4)_F$ baryon flavor wave functions corresponding to  the  multiplets in Fig.~\ref{fig:flavor}.
    Their construction is straightforward using the diquark flavor wave functions in Fig.~\ref{fig:dq-flavor}:
    \begin{equation}
    \begin{array}{rl}
      \mathbf{20}_S:&\, \sum\limits_{i=1}^{10} \mathsf{s}_i \,\mathsf{S}_i\,, \\[3mm]
      \mathbf{4}_A:&\, \sum\limits_{i=1}^{6} \mathsf{a}_i \,\mathsf{A}_i\,,  
    \end{array} \quad
      \mathbf{20}_M:\, \left[ \sum\limits_{i=1}^{6} \mathsf{a}_i \,\mathsf{A}_i \atop \sum\limits_{i=1}^{10} \mathsf{s}_i \,\mathsf{S}_i \right].
    \end{equation}
    The quark remainders $\mathsf{S}_i$ and $\mathsf{A}_i$ depend on the baryon 
    and are collected in Tables~\ref{tab:20S}, \ref{tab:20M} and \ref{tab:4A}.
    For example, the $\Delta^{++}$ flavor wave function is $\mathsf{s}_1 \mathsf{S}_1^{(\Delta^{++})} = uuu$ (first column in Table~\ref{tab:20S}), and the one for the proton  (first column in Table~\ref{tab:20M})  is
    \begin{equation*}
       \left[ \mathsf{a}_1  \mathsf{A}_1^{(p)} \atop \mathsf{s}_1 \,\mathsf{S}_1^{(p)} + \mathsf{s}_2 \,\mathsf{S}_2^{(p)} \right] = \frac{1}{\sqrt{2}} \left[ duu-udu \atop \frac{1}{\sqrt{3}}(udu+duu-2uud) \right].
    \end{equation*}

\begin{table*}[!ht] \renewcommand{\arraystretch}{1.6}
\centering
\resizebox{\textwidth}{!}{%
\begin{tabular}{|@{\;}c|cccc|ccc|cc|c|ccc|cc|c|cc|c|c|} 
\hline \rule{-0.0mm}{0.4cm}
 & $\Delta^{++}$ & $\Delta^{+}$ & $\Delta^{0}$ & $\Delta^{-}$ & $\Sigma^{+}$ & $\Sigma^{0}$ & $\Sigma^{-}$ & $\Xi^{0}$ & $\Xi^{-}$ & $\Omega^{-}$ & $\Sigma_c^{++}$ & $\Sigma_c^{+}$ & $\Sigma_c^{0}$ & $\Xi_c^{+}$ & $\Xi_c^{0}$ & $\Omega_c^{0}$ & $\Xi_{cc}^{++}$ & $\Xi_{cc}^{+}$ & $\Omega_{cc}^{+}$ & $\Omega_{ccc}^{++}$ \\[0.5mm]
\hline\hline \rule{-0.1cm}{0.4cm}
$\mathsf S_{1}$ & $u$ & $\frac{d}{\sqrt{3}}$ &  &  & $\frac{s}{\sqrt{3}}$ &  &  &  &  &  & $\frac{c}{\sqrt{3}}$ &  &  &  &  &  &  &  &  &  \\
$\mathsf S_{2}$ &  & $\sqrt{\tfrac{2}{3}}\,u$ & $\sqrt{\tfrac{2}{3}}\,d$ &  &  & $\frac{s}{\sqrt{3}}$ &  &  &  &  &  & $\frac{c}{\sqrt{3}}$ &  &  &  &  &  &  &  &  \\
$\mathsf S_{3}$ &  &  & $\frac{u}{\sqrt{3}}$ & $d$ &  &  & $\frac{s}{\sqrt{3}}$ &  &  &  &  &  & $\frac{c}{\sqrt{3}}$ &  &  &  &  &  &  &  \\[1mm]
\hline \rule{-0.1cm}{0.4cm}
$\mathsf S_{4}$ &  &  &  &  & $\sqrt{\tfrac{2}{3}}\,u$ & $\frac{d}{\sqrt{3}}$ &  & $\sqrt{\tfrac{2}{3}}\,s$ &  &  &  &  &  & $\frac{c}{\sqrt{3}}$ &  &  &  &  &  &  \\
$\mathsf S_{5}$ &  &  &  &  &  & $\frac{u}{\sqrt{3}}$ & $\sqrt{\tfrac{2}{3}}\,d$ &  & $\sqrt{\tfrac{2}{3}}\,s$ &  &  &  &  &  & $\frac{c}{\sqrt{3}}$ &  &  &  &  &  \\[1mm]
\hline \rule{-0.1cm}{0.4cm}
$\mathsf S_{6}$ &  &  &  &  &  &  &  & $\frac{u}{\sqrt{3}}$ & $\frac{d}{\sqrt{3}}$ & $s$ &  &  &  &  &  & $\frac{c}{\sqrt{3}}$ &  &  &  &  \\[1mm]
\hline \rule{-0.1cm}{0.4cm}
$\mathsf S_{7}$ &  &  &  &  &  &  &  &  &  &  & $\sqrt{\tfrac{2}{3}}\,u$ & $\frac{d}{\sqrt{3}}$ &  & $\frac{s}{\sqrt{3}}$ &  &  & $\sqrt{\tfrac{2}{3}}\,c$ &  &  &  \\
$\mathsf S_{8}$ &  &  &  &  &  &  &  &  &  &  &  & $\frac{u}{\sqrt{3}}$ & $\sqrt{\tfrac{2}{3}}\,d$ &  & $\frac{s}{\sqrt{3}}$ &  &  & $\sqrt{\tfrac{2}{3}}\,c$ &  &  \\[1mm]
\hline \rule{-0.1cm}{0.4cm}
$\mathsf S_{9}$ &  &  &  &  &  &  &  &  &  &  &  &  &  & $\frac{u}{\sqrt{3}}$ & $\frac{d}{\sqrt{3}}$ & $\sqrt{\tfrac{2}{3}}\,s$ &  &  & $\sqrt{\tfrac{2}{3}}\,c$ &  \\[1mm]
\hline \rule{-0.1cm}{0.4cm}
$\mathsf S_{10}$ &  &  &  &  &  &  &  &  &  &  &  &  &  &  &  &  & $\frac{u}{\sqrt{3}}$ & $\frac{d}{\sqrt{3}}$ & $\frac{s}{\sqrt{3}}$ & $c$ \\[1mm]
\hline
\end{tabular}}
\caption{Quark--diquark flavour amplitudes $\mathsf S_i$ of the fully symmetric $\mathbf{20}_S$ multiplet.
The six row blocks correspond to $\{nn\}$, $\{ns\}$, $\{ss\}$, $\{nc\}$, $\{sc\}$ and $\{cc\}$.}
\label{tab:20S}
\end{table*}
 
\begin{table*}[!ht]  \renewcommand{\arraystretch}{1.6}   
\centering
\resizebox{\textwidth}{!}{%
\begin{tabular}{|@{\;}c|cc|ccc|c|cc|ccc|c|cccc|c|cc|c|}
\hline \rule{-0.0mm}{0.4cm}
 & $p$ & $n$ & $\Sigma^{+}$ & $\Sigma^{0}$ & $\Sigma^{-}$ & $\Lambda^{0}$ & $\Xi^{0}$ & $\Xi^{-}$ & $\Sigma_c^{++}$ & $\Sigma_c^{+}$ & $\Sigma_c^{0}$ & $\Lambda_c^{+}$ & $\Xi_c^{+}$ & $\Xi_c^{0}$ & $\Xi_c^{\prime +}$ & $\Xi_c^{\prime 0}$ & $\Omega_c^{0}$ & $\Xi_{cc}^{++}$ & $\Xi_{cc}^{+}$ & $\Omega_{cc}^{+}$ \\[0.5mm]
\hline\hline \rule{-0.1cm}{0.4cm}
$\mathsf A_{1}$ & $u$ & $d$ &  &  &  & $\sqrt{\tfrac{2}{3}}\,s$ &  &  &  &  &  & $\sqrt{\tfrac{2}{3}}\,c$ &  &  &  &  &  &  &  &  \\[1mm]
\hline \rule{-0.1cm}{0.4cm}
$\mathsf A_{2}$ &  &  & $u$ & $\frac{d}{\sqrt{2}}$ &  & $-\frac{d}{\sqrt{6}}$ & $s$ &  &  &  &  &  & $\sqrt{\tfrac{2}{3}}\,c$ &  &  &  &  &  &  &  \\
$\mathsf A_{3}$ &  &  &  & $\frac{u}{\sqrt{2}}$ & $d$ & $\frac{u}{\sqrt{6}}$ &  & $s$ &  &  &  &  &  & $\sqrt{\tfrac{2}{3}}\,c$ &  &  &  &  &  &  \\[1mm]
\hline \rule{-0.1cm}{0.4cm}
$\mathsf A_{4}$ &  &  &  &  &  &  &  &  & $u$ & $\frac{d}{\sqrt{2}}$ &  & $-\frac{d}{\sqrt{6}}$ & $\frac{s}{\sqrt{6}}$ &  & $\frac{s}{\sqrt{2}}$ &  &  & $c$ &  &  \\
$\mathsf A_{5}$ &  &  &  &  &  &  &  &  &  & $\frac{u}{\sqrt{2}}$ & $d$ & $\frac{u}{\sqrt{6}}$ &  & $\frac{s}{\sqrt{6}}$ &  & $\frac{s}{\sqrt{2}}$ &  &  & $c$ &  \\[1mm]
\hline \rule{-0.1cm}{0.4cm}
$\mathsf A_{6}$ &  &  &  &  &  &  &  &  &  &  &  &  & $-\frac{u}{\sqrt{6}}$ & $-\frac{d}{\sqrt{6}}$ & $\frac{u}{\sqrt{2}}$ & $\frac{d}{\sqrt{2}}$ & $s$ &  &  & $c$ \\[1mm]
\hline\hline \rule{-0.1cm}{0.4cm}
$\mathsf S_{1}$ & $-\sqrt{\tfrac{2}{3}}\,d$ &  & $\sqrt{\tfrac{2}{3}}\,s$ &  &  &  &  &  & $\sqrt{\tfrac{2}{3}}\,c$ &  &  &  &  &  &  &  &  &  &  &  \\
$\mathsf S_{2}$ & $\frac{u}{\sqrt{3}}$ & $-\frac{d}{\sqrt{3}}$ &  & $\sqrt{\tfrac{2}{3}}\,s$ &  &  &  &  &  & $\sqrt{\tfrac{2}{3}}\,c$ &  &  &  &  &  &  &  &  &  &  \\
$\mathsf S_{3}$ &  & $\sqrt{\tfrac{2}{3}}\,u$ &  &  & $\sqrt{\tfrac{2}{3}}\,s$ &  &  &  &  &  & $\sqrt{\tfrac{2}{3}}\,c$ &  &  &  &  &  &  &  &  &  \\[1mm]
\hline \rule{-0.1cm}{0.4cm}
$\mathsf S_{4}$ &  &  & $-\frac{u}{\sqrt{3}}$ & $-\frac{d}{\sqrt{6}}$ &  & $-\frac{d}{\sqrt{2}}$ & $\frac{s}{\sqrt{3}}$ &  &  &  &  &  &  &  & $\sqrt{\tfrac{2}{3}}\,c$ &  &  &  &  &  \\
$\mathsf S_{5}$ &  &  &  & $-\frac{u}{\sqrt{6}}$ & $-\frac{d}{\sqrt{3}}$ & $\frac{u}{\sqrt{2}}$ &  & $\frac{s}{\sqrt{3}}$ &  &  &  &  &  &  &  & $\sqrt{\tfrac{2}{3}}\,c$ &  &  &  &  \\[1mm]
\hline \rule{-0.1cm}{0.4cm}
$\mathsf S_{6}$ &  &  &  &  &  &  & $-\sqrt{\tfrac{2}{3}}\,u$ & $-\sqrt{\tfrac{2}{3}}\,d$ &  &  &  &  &  &  &  &  & $\sqrt{\tfrac{2}{3}}\,c$ &  &  &  \\[1mm]
\hline \rule{-0.1cm}{0.4cm}
$\mathsf S_{7}$ &  &  &  &  &  &  &  &  & $-\frac{u}{\sqrt{3}}$ & $-\frac{d}{\sqrt{6}}$ &  & $-\frac{d}{\sqrt{2}}$ & $\frac{s}{\sqrt{2}}$ &  & $-\frac{s}{\sqrt{6}}$ &  &  & $\frac{c}{\sqrt{3}}$ &  &  \\
$\mathsf S_{8}$ &  &  &  &  &  &  &  &  &  & $-\frac{u}{\sqrt{6}}$ & $-\frac{d}{\sqrt{3}}$ & $\frac{u}{\sqrt{2}}$ &  & $\frac{s}{\sqrt{2}}$ &  & $-\frac{s}{\sqrt{6}}$ &  &  & $\frac{c}{\sqrt{3}}$ &  \\[1mm]
\hline \rule{-0.1cm}{0.4cm}
$\mathsf S_{9}$ &  &  &  &  &  &  &  &  &  &  &  &  & $-\frac{u}{\sqrt{2}}$ & $-\frac{d}{\sqrt{2}}$ & $-\frac{u}{\sqrt{6}}$ & $-\frac{d}{\sqrt{6}}$ & $-\frac{s}{\sqrt{3}}$ &  &  & $\frac{c}{\sqrt{3}}$ \\[1mm]
\hline \rule{-0.1cm}{0.4cm}
$\mathsf S_{10}$ &  &  &  &  &  &  &  &  &  &  &  &  &  &  &  &  &  & $-\sqrt{\tfrac{2}{3}}\,u$ & $-\sqrt{\tfrac{2}{3}}\,d$ & $-\sqrt{\tfrac{2}{3}}\,s$ \\[1mm]
\hline
\end{tabular}}
\caption{Quark--diquark flavour amplitudes of the mixed-symmetric $\mathbf{20}_M$ multiplet. The $\Xi_c$ is the $\bar{\mathbf{3}}$-type state corresponding to 
an antisymmetric diquark $[ns]$, and $\Xi_c^\prime$ is the $\mathbf{6}$-type state with a symmetric diquark $\{ns\}$.
The four antisymmetric row blocks correspond to $[nn]$, $[ns]$, $[nc]$, $[sc]$ and the six symmetric blocks are like in Table~\ref{tab:20S}.}
\label{tab:20M}
\end{table*}
 
\begin{table}[!ht] \renewcommand{\arraystretch}{1.6}   
\centering
\resizebox{0.5\columnwidth}{!}{%
\begin{tabular}{|@{\;}c|c|c|cc|}
\hline \rule{-0.0mm}{0.4cm}
 & $\Lambda^{0}$ & $\Lambda_c^{+}$ & $\Xi_c^{+}$ & $\Xi_c^{0}$ \\[0.5mm]
\hline\hline \rule{-0.1cm}{0.4cm}
$\mathsf A_{1}$ & $\frac{s}{\sqrt{3}}$ & $\frac{c}{\sqrt{3}}$ &  &  \\[1mm]
\hline \rule{-0.1cm}{0.4cm}
$\mathsf A_{2}$ & $\frac{d}{\sqrt{3}}$ &  & $\frac{c}{\sqrt{3}}$ &  \\
$\mathsf A_{3}$ & $-\frac{u}{\sqrt{3}}$ &  &  & $\frac{c}{\sqrt{3}}$ \\[1mm]
\hline \rule{-0.1cm}{0.4cm}
$\mathsf A_{4}$ &  & $\frac{d}{\sqrt{3}}$ & $-\frac{s}{\sqrt{3}}$ &  \\
$\mathsf A_{5}$ &  & $-\frac{u}{\sqrt{3}}$ &  & $-\frac{s}{\sqrt{3}}$ \\[1mm]
\hline \rule{-0.1cm}{0.4cm}
$\mathsf A_{6}$ &  &  & $\frac{u}{\sqrt{3}}$ & $\frac{d}{\sqrt{3}}$ \\[1mm]
\hline
\end{tabular}}
\caption{Quark--diquark flavour amplitudes $\mathsf A_i$ of the totally antisymmetric $\mathbf{4}_A$ multiplet.}
\label{tab:4A}
\end{table}

    The flavor wave functions for the quark-diquark amplitudes are then these quark remainders. Writing
    \begin{equation}
       u = \left[ \begin{array}{c} 1 \\ 0 \\ 0 \\ 0 \end{array}\right], \;
       d = \left[ \begin{array}{c} 0 \\ 1 \\ 0 \\ 0 \end{array}\right], \;
       s = \left[ \begin{array}{c} 0 \\ 0 \\ 1 \\ 0 \end{array}\right], \;
       c = \left[ \begin{array}{c} 0 \\ 0 \\ 0 \\ 1 \end{array}\right], 
    \end{equation}
     the combined flavor wave functions for proton and neutron are (first two columns in Table~\ref{tab:20M}): 
    \begin{equation}
    \begin{split}
       \mathsf{A}_1 &= \left[ \begin{array}{cc} 1 & 0 \\ 0 & 1  \\ 0 & 0  \\ 0 & 0  \end{array}\right], \quad
       \mathsf{S}_1 = -\sqrt{\frac{2}{3}}\left[ \begin{array}{cc} 0 & 0 \\  1  & 0 \\ 0 & 0  \\ 0 & 0  \end{array}\right], \\
       \mathsf{S}_2 &= \frac{1}{\sqrt{3}}\left[ \begin{array}{cc}  1 & 0 \\   0 & -1 \\ 0 & 0  \\ 0 & 0  \end{array}\right], \quad
       \mathsf{S}_3 =\sqrt{\frac{2}{3}}\left[ \begin{array}{cc}  0 & 1 \\   0 & 0 \\ 0 & 0  \\ 0 & 0  \end{array}\right], 
    \end{split}   
    \end{equation}
    where the number of rows is the number of flavors and the columns distinguish between proton and neutron.
    The analogous flavor wave functions for the $\Delta$ are $4\times 4$ matrices (four $\Delta$ states), 
    those for the $\Sigma$ are $4\times 3$ matrices (three $\Sigma$ states), etc. 
    This  determines the flavor parts of the scalar, axialvector, pseudoscalar and vector quark-diquark components in Eq.~\eqref{phi-general}:
   \begin{equation}
       \Phi^{0(\nu)} \otimes \mathsf{A}_i\,, \;\;
       \Phi^{\mu(\nu)} \otimes \mathsf{S}_i\,, \;\;
       \Phi^{5(\nu)} \otimes \mathsf{A}_i\,, \;\;
       \Phi^{5\mu(\nu)} \otimes \mathsf{S}_i\,.
    \end{equation}

     If we collectively denote the 
     diquark flavor wave functions by $\mathsf{v}_i = \{ \mathsf{a}_i, \mathsf{s}_i\}$
     and the quark-diquark flavor wave functions by $\mathsf{V}_i = \{ \mathsf{A}_i, \mathsf{S}_i\}$,
     then the flavor structure of the quark-diquark BSE~\eqref{qdq-bse} for a given baryon has the form 
     $\mathsf{V}_i = \mathsf{v}_j \,\mathsf{v}_i^\dag\,\mathsf{V}_j$, whose  
     flavor trace yields
     \begin{equation}
         \mathsf{F}_{ij} = \frac{\mathsf{V}_i^\dag \mathsf{v}_j \,\mathsf{v}_i^\dag\,\mathsf{V}_j}{\mathsf{V}_i^\dag \mathsf{V}_i}\,.
     \end{equation}
     This is a $16 \times 16$  matrix for each baryon, corresponding to the
      16 diquark flavor wave functions in Fig.~\ref{fig:dq-flavor}.
      Moreover, because we work under the assumption of isospin symmetry,
     the momentum-dependent Dirac parts attached to, e.g., $\{uu\}$, $\{ud\}$ and $\{dd\}$ are identical,
     so the matrix collapses to a $10 \times 10$ matrix according to the ten compartments in  Fig.~\ref{fig:dq-flavor}:
     \begin{equation*}
        [nn], \; \{nn\}, \; [ns],\; \{ns\}, \; \{ss\}, \; [nc],\; \{nc\},\; [sc], \{sc\}, \; \{cc\}.
     \end{equation*}
     
     These $10 \times 10$ matrices are not yet symmetric, but one can perform a similarity transformation 
     to obtain a symmetric matrix $\mathsf{F}' = \mathsf{H} \,\mathsf{F} \,\mathsf{H}^{-1}$, where $\mathsf{H}$ is a diagonal matrix~\cite{Torcato:2023ijg}.
     This does not change the eigenvalues of the BSE, which has the structural form
     \begin{equation} \label{similarity}
         \mathsf{F}\,\psi = \psi \quad \Rightarrow \quad (\mathsf{H}\, \mathsf{F} \,\mathsf{H}^{-1})( \mathsf{H}\,\psi) = \mathsf{H}\,\psi\,.
     \end{equation}
     Because $\mathsf{H}$ is diagonal, it only redistributes the magnitudes of the entries of $\psi$ in a given basis, but those are anyway determined dynamically.
     
\begin{figure}[t]
		\centering
		\includegraphics[width=\columnwidth]{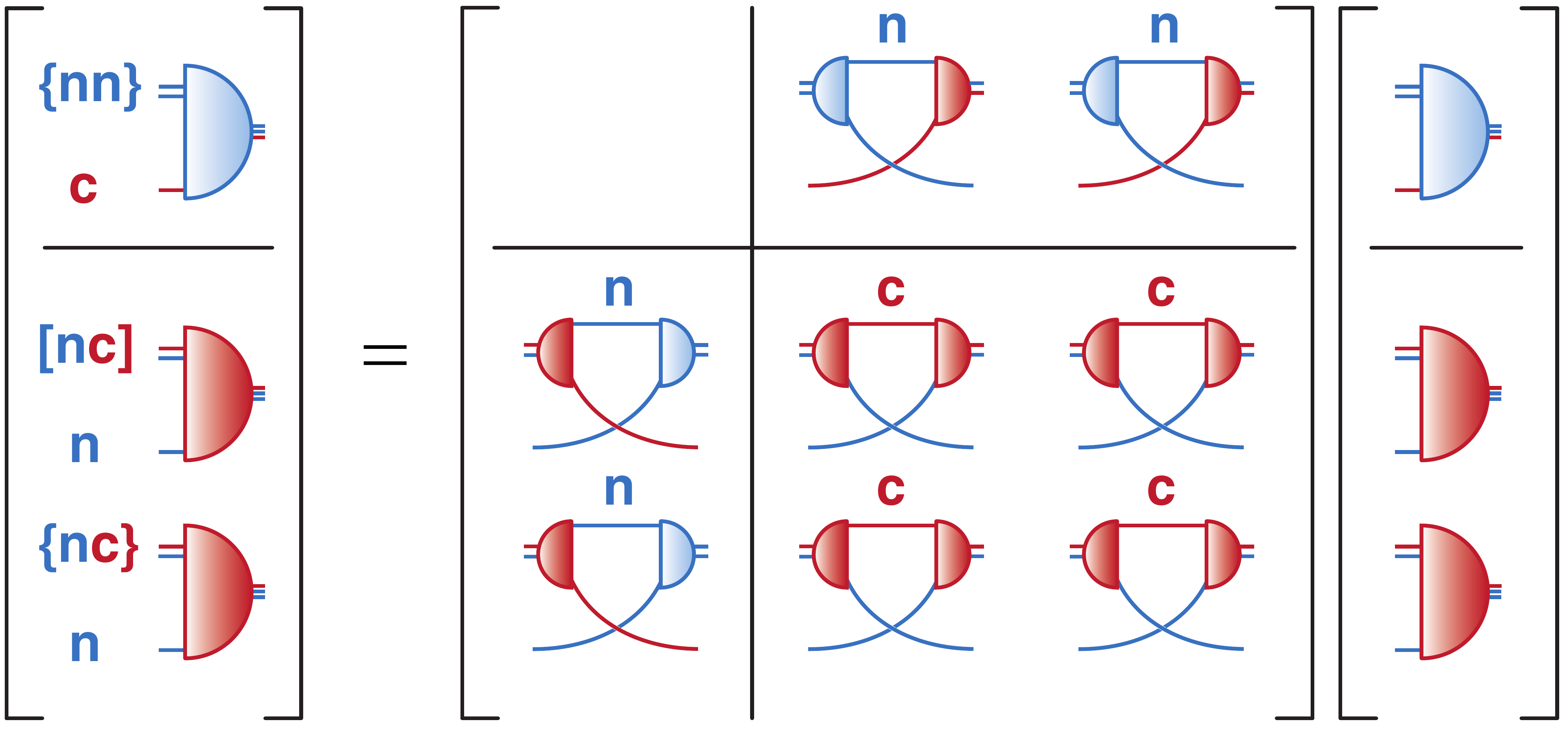}
		\caption{Quark-diquark BSE for the $\Sigma_c$. Note that the top left entry is empty, which 
                 implies that the light-diquark components $\{nn\}c$ cannot exist on their own
                 if the interaction is mediated by quark exchange.}\label{fig: Sigma_c BSE matrix}
	\end{figure}

     The resulting flavor matrices are collected in Table~\ref{tab:flavor}.
     For example, for the $\Sigma_c$ the matrix shown in the table is the nonvanishing $3\times 3$ submatrix
     of the original $10 \times 10$ matrix corresponding to the rows and columns $\{nn\}$, $[nc]$ and $\{nc\}$.
     The resulting system of equations for the $\Sigma_c$ is also visualized in Fig.~\ref{fig: Sigma_c BSE matrix}.
     Note that the top left entry is zero, which reflects the fact that the light-diquark $\{nn\}c$ component 
     inside the $\Sigma_c$ cannot stay intact
     under a quark exchange. In particular, one cannot omit the heavy-light diquark components
     $[nc]n$ and $\{nc\}n$ because this would destroy the equation, while neglecting the $\{nn\}c$ component
      still yields a solution. Therefore, the structure of the equation already suggests that
     the heavy-light diquark contributions are substantial and perhaps even dominant.
     We will return to this point in Sec.~\ref{sec: Results}.

	\begin{table}[t]
		\centering
		\renewcommand{\arraystretch}{1.4}
		\begin{tabular}{l@{\;}l@{\quad}l@{\quad}c}
			\hline\hline
			 &  & Rows/columns & Flavor matrix \\
			\hline
            $\begin{array}{l} \Delta \\ \Omega  \\ \Omega_{ccc}  \end{array}$  & 
            $\begin{array}{l} nnn \\ sss \\ ccc \end{array}$  & 
            $\begin{array}{l} \{nn\} \\ \{ss\} \\ \{cc\} \end{array}$  &
            $(1)$ \\[1mm] \hline \rule{-0.1cm}{0.7cm}
            
			$\begin{array}{l} N  \end{array}$  &
            $\begin{array}{l} nnn  \end{array}$  &
            $\begin{array}{l} [nn], \{nn\}  \end{array}$  &
            $\displaystyle\frac{1}{2}\begin{pmatrix} 1 & \sqrt{3} \\ \sqrt{3} & -1
            \end{pmatrix}$ \\[4mm] \hline \rule{-0.1cm}{1.0cm}
            
            $\begin{array}{l} \Sigma \\ \Sigma_c  \\ \Xi \\ \Omega_c \\ \Xi_{cc}  \\ \Omega_{cc} \end{array}$  & 
            $\begin{array}{l} nns \\ nnc \\ nss \\ ssc \\ ncc \\ scc \end{array}$   &
            $\begin{array}{l} \{nn\},  [ns],  \{ns\} \\ \{nn\},  [nc],  \{nc\} \\ \{ss\}, [ns],  \{ns\} 
                           \\ \{ss\},  [sc],  \{sc\}  \\ \{cc\}, {}[nc],  \{nc\}   \\ \{cc\}, {}[sc],  \{sc\}\end{array}$  &
            $\displaystyle\frac{1}{2}\begin{pmatrix} 0 & \sqrt{2} & \sqrt{2} \\ \sqrt{2} & 1 & -1 \\ \sqrt{2} & -1 & 1 \end{pmatrix}$ 
            \\[14mm] \hline \rule{-0.1cm}{1.0cm}

            $\begin{array}{l} \Lambda \\ \Lambda_c \end{array}$  & 
            $\begin{array}{l} nns \\ nnc  \end{array}$   &
            $\begin{array}{l} [nn],  [ns],  \{ns\} \\ {} [nn],  [nc],  \{nc\}  \end{array}$  &
            $\displaystyle\frac{1}{2}\begin{pmatrix} 0 &  \sqrt{2} & \sqrt{2} \\ \sqrt{2} & -1 & 1 \\ \sqrt{2} & 1 & -1 \end{pmatrix}$ 
            \\[7mm] \hline \rule{-0.1cm}{1.8cm}

            $\begin{array}{l} \Xi_c  \end{array}$  &
            $\begin{array}{l} nsc  \end{array}$  &
            $\begin{array}{l} [ns], \{ns\}, \\ {}[nc],    \{nc\},\\  {}[sc], \{sc\}   \end{array}$  &
            $\displaystyle\frac{1}{2}\begin{pmatrix} 0 & 0 & 1 & 1 & 1 & 1 \\ 
                                                     0 & 0 & 1 & 1 & -1 & -1 \\
                                                     1 & 1 & 0 & 0 & -1 & 1 \\ 
                                                     1 & 1 & 0 & 0 & 1 & -1 \\ 
                                                     1 & -1 & -1 & 1 & 0 & 0 \\ 
                                                     1 & -1 & 1 & -1 & 0 & 0 \end{pmatrix}$ \\[15mm]
			\hline\hline
		\end{tabular}
		\caption{Flavor matrices in the quark-diquark BSE for all baryons considered in this work.
                 The displayed matrices  are the non-vanishing submatrices of the original $10 \times 10$ matrices
                 for  the given rows and columns. Each matrix is determined up to simultaneous sign flips
                 of rows and columns; the signs chosen here are fixed by a non-negative first row.}
		\label{tab:flavor}
	\end{table}

     Another consequence of the similarity transformation is that it automatically induces flavor mixing.
     For example in the case of the $\Sigma_c$,
     the  flavor matrix in Table~\ref{tab:flavor} is obtained from the octet-like component $\mathbf{20}_M$.
     However, it turns out that the analogous matrix for the $\Sigma_c$ in the decuplet-like $\mathbf{20}_S$ is its submatrix
     \begin{equation}
       \displaystyle\frac{1}{2}\begin{pmatrix} 0 & 0 & \sqrt{2} \\ 0 & 0 & 0 \\ \sqrt{2} & 0 & 1 \end{pmatrix},
     \end{equation}
     which follows from switching off the $[nc]$ component and 
     thus  does not yield any new information. 
     Therefore, the matrices in Table~\ref{tab:flavor} already determine the mixed states.
     This is true also for   other baryons where mixing occurs, i.e., the pure decuplet-like and singlet-like matrices
     are submatrices of those shown in the table and obtained by dropping particular diquark channels.
     In Sec.~\ref{sec: Results} we will encounter this property also in the spectrum results:
     The states that are mixtures of $\mathbf{20}_M$ and $\mathbf{20}_S$ resemble superpositions of the light nucleon and $\Delta$-baryon spectra,
     and the mixtures of $\mathbf{20}_M$ and $\mathbf{4}_A$ resemble the nucleon spectrum with additional flavor-singlet-like states.
     
     An interesting case is the $\Xi_c$, which is a mixture of everything: $\mathbf{20}_S$, $\mathbf{20}_M$, $\mathbf{20}_M$ and $\mathbf{4}_A$.
     Here the construction   yields two flavor matrices, one for the $\mathbf{20}_M$-$\mathbf{4}_A$-mixed $\Xi_c$ containing
     the $[ns]$ diquark and one for the $\mathbf{20}_M$-$\mathbf{20}_S$-mixed $\Xi_c'$ with the $\{ns\}$ diquark instead.
     However, both can be combined into the $6\times 6$ matrix shown in Table~\ref{tab:flavor} which includes the full mixing.
     Therefore, the distinction between $\Xi_c$ and $\Xi_c'$ is artificial, and they are not  separate states but mix into one common $\Xi_c$ channel.

	\subsection{Spectral reconstruction}\label{sec:sr}

\begin{figure}[t]
		\centering
		\includegraphics[width=\columnwidth]{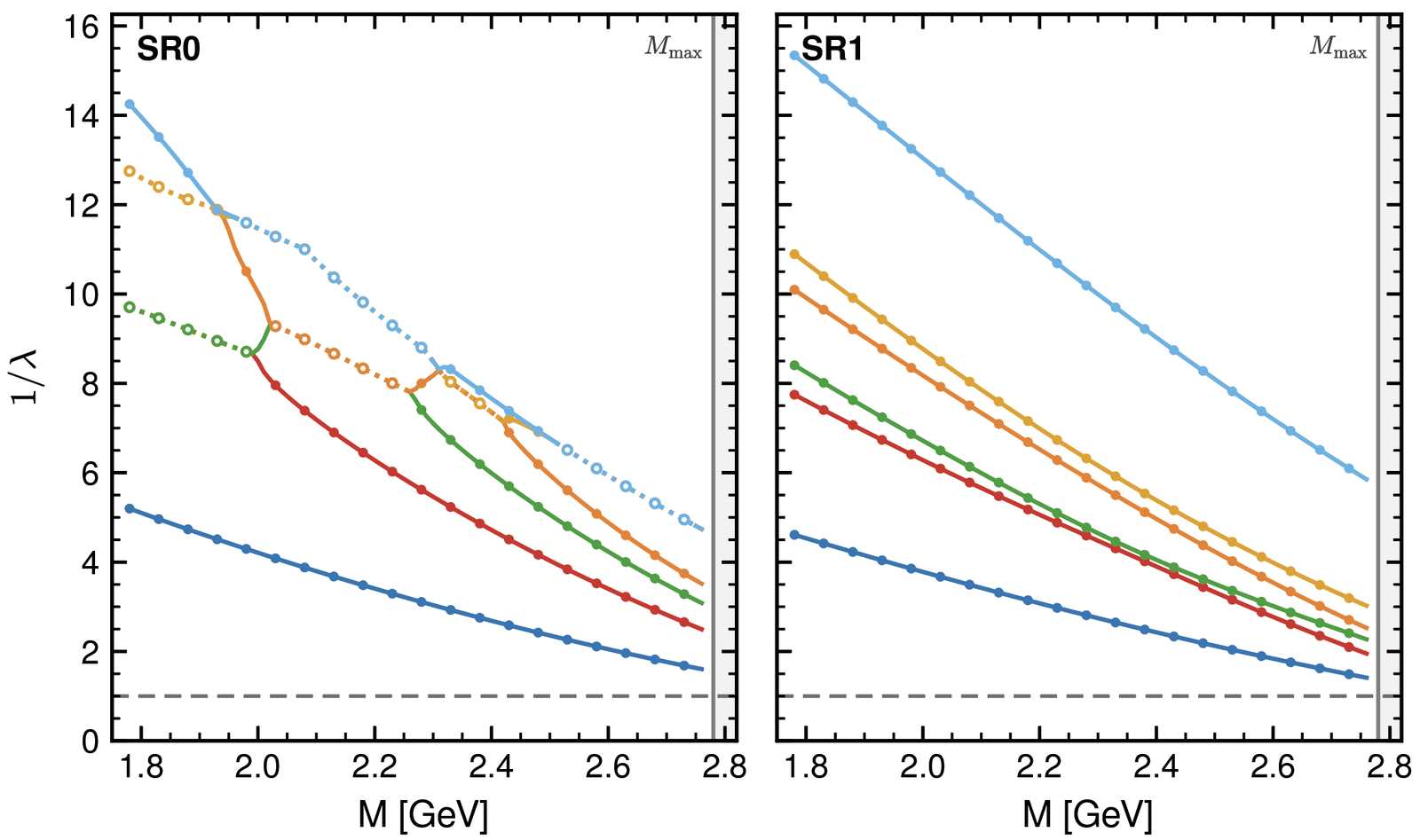}
		\caption{Eigenvalue spectrum in the $J^P = 1/2^-$ $\Xi_c$ channel  without (left) and with (right) spectral reconstruction.}\label{fig:ev-cc}
	\end{figure}

    Through the basis decompositions in Eqs.~(\ref{phi-decomp-12}--\ref{phi-decomp-32}), 
    the quark-diquark BSE turns into a set of coupled Lorentz-invariant homogeneous integral equations for the dressing functions $f_k(p^2,z)$.
    A Chebyshev expansion in the angular variable $z$ and a Gauss-Legendre quadrature 
    in the variable $p^2$ then return a matrix-vector eigenvalue equation of the form  
	\begin{equation}\label{eq:bse-expl}
		\mathbf{K} \,\mathbf{G} \,\mathbf{f}_i = \lambda_i \,\mathbf{f}_i\,,
	\end{equation} 
    where $\mathbf{K}$ is the kernel matrix and $\mathbf{G}$  the propagator matrix. 
    The eigenvalues $\lambda_i$ depend on the baryon mass $M_i$ through $P^2 = -M_i^2$, and the index $i=0,1,2,\dots$ labels the ground state
    and excitations of a given baryon. The baryon mass $M_i$ is then determined by the condition $\lambda_i(P^2 = -M_i^2) = 1$,
    as illustrated in Fig.~\ref{fig:ev-cc} for the $\Xi_c(1/2^-)$ channel.

    The mathematical structure of a BSE is that of an indefinite-metric space.
    If the mass $M$ is below all thresholds, the matrices $\mathbf{K}$ and $\mathbf{G}$ are hermitian (or 
     can be made hermitian by a similarity transformation analogous to Eq.~\eqref{similarity}).
    Their product $\mathbf{A} = \mathbf{K} \mathbf{G}$ is not hermitian, however, but
    because of 
    \begin{equation}
         \mathbf{A}^\dag \mathbf{G} = \mathbf{G}\mathbf{A} 
    \end{equation}
    it is self-adjoint with respect to the indefinite inner product $\langle \mathbf{u}, \mathbf{v} \rangle = \mathbf{u}^\dag \,\mathbf{G}\,\mathbf{v}$.
    If the propagator matrix $\mathbf{G}$ were  positive (i.e., if it had only positive eigenvalues), 
    the spectrum of $\mathbf{A}$ would be real since $\mathbf{A}$ can be transformed into a hermitian matrix by a similarity transformation:
    \begin{equation}\label{KG-similarity-tf}
       \mathbf{A} \; \to \; \mathbf{A}' = \mathbf{G}^{1/2} \mathbf{A} \, \mathbf{G}^{-1/2} 
       = \mathbf{G}^{1/2} \mathbf{K} \, \mathbf{G}^{1/2} \,.
    \end{equation}    
    Another corollary following from $\mathbf{A \,f} = \lambda \,\mathbf{f}$,
    \begin{equation}\label{fGf}
       (\lambda-\lambda^\ast)\,\mathbf{f}^\dag \mathbf{G\,f} = 0 \,,
    \end{equation}
    makes this  even more explicit: if $\mathbf{G}$ is strictly positive or negative, all eigenvalues of $\mathbf{A}$ are real,
    whereas if $\mathbf{G}$ is indefinite, then complex conjugate eigenvalues become possible 
    and their eigenvectors have a vanishing norm $\mathbf{f}^\dag \mathbf{G\,f} = 0$.

    The left panel in Fig.~\ref{fig:ev-cc} shows the original eigenvalue spectrum in the $J^P = \nicefrac{1}{2}^-$ $\Xi_c$ channel.
    One can clearly see that complex conjugate eigenvalues appear indeed in the BSE solutions; 
    they may branch into two real eigenvalues,
    which can merge again to become complex conjugate.
    While this problem usually does not arise for equal-mass mesons,  it becomes increasingly severe 
    for heavy-light systems, including also the charmed baryons studied herein.
    In Ref.~\cite{Ahlig:1998qf} the origin of complex conjugate eigenvalues was related to an interference
    of `normal' and `abnormal' eigenvalues, which are well-known from the Wick-Cutkosky model~\cite{Wick:1954eu,Cutkosky:1954ru}.
    
    To remedy the problem, we perform a spectral reconstruction of the propagator matrix~\cite{Eichmann:2016nsu}:
    We calculate the eigenvalues $\eta_j$ and eigenvectors $\mathbf{v}_j$ of $\mathbf{G}$ and 
     reconstruct the propagator matrix from its positive eigenvalues only:
    \begin{equation}
        \mathbf{G}_+ = \sum_{\eta_j > 0} \eta_j\,\mathbf{v}_j \mathbf{v}_j^\dag\,.
    \end{equation}
    The resulting eigenvalues of $\mathbf{A}_+ = \mathbf{K\,G}_+$ are purely real due to Eq.~\eqref{KG-similarity-tf}.

    While this strategy is sufficient to arrive at real eigenvalues, it is not the only possibility.
    Alternatively, one could diagonalize $\mathbf{G}$ such that
    \begin{equation}
    \begin{split}
       \mathbf{G}' &= \mathbf{ U^\dag G U} = \left( \begin{array}{cc} \bm{\eta}_+ & 0 \\ 0 & \bm{\eta}_- \end{array}\right), \\
       \mathbf{K}' &= \mathbf{ U^\dag K U} = \left( \begin{array}{cc} \mathbf{K}_{++} & \mathbf{K}_{+-} \\ \mathbf{K}_{+-}^\dag & \mathbf{K}_{--} \end{array}\right), 
    \end{split}
    \end{equation}   
    where $\bm{\eta}_\pm$ are the diagonal matrices containing the positive and negative eigenvalues of $\mathbf{G}$.
    Then, switching off the off-diagonal blocks in
    \begin{equation}
       \mathbf{K}'\mathbf{G}' = \left( \begin{array}{cc} \mathbf{K}_{++}\bm{\eta}_+ & \mathbf{K}_{+-}\bm{\eta}_- \\ \mathbf{K}_{+-}^\dag\bm{\eta}_+ & \mathbf{K}_{--}\bm{\eta}_- \end{array}\right)
    \end{equation}
    also ensures real eigenvalues, because the diagonal blocks can be converted into hermitian matrices
    by similarity transformations. However, since this procedure would be computationally  much more expensive, 
    we use the previous option of replacing $\mathbf{G}$ by $\mathbf{G}_+$.

    In general, the fact that the kernel and propagators determine the grade of contamination with complex eigenvalues
    suggests that these are truncation artifacts, and hence the spectral reconstruction  is  a useful tool to `clean up' the spectrum.
    The contamination is usually stronger in more drastic approximations, e.g., when using free propagators instead of DSE solutions 
    or  simple particle exchanges with point couplings that require momentum cutoffs.
    In cases without complex eigenvalues, the reconstruction with $\mathbf{K\,G}_+$ leaves the spectrum unchanged, see~\cite{Eichmann:2016nsu} for examples.
    Interestingly, 
    the reconstruction with $\mathbf{G}_-$ (negative eigenvalues only) instead of $\mathbf{G}_+$
    returns eigenvalues that are rather flat and do not cross 1, so they do not produce poles in the corresponding correlation functions.
    Since their interference leads to complex conjugate eigenvalues, this also supports the findings of Ref.~\cite{Ahlig:1998qf}.

    The resulting eigenvalue spectrum in the $J^P = \nicefrac{1}{2}^.$ $\Xi_c$ channel 
    is shown in the right panel of Fig.~\ref{fig:ev-cc}.
    All eigenvalues are real, and they also no longer cross each other but rather show a  level repulsion.
    Their intersections with 1 define the baryon masses that we quote in Sec.~\ref{sec: Results}.

	\subsection{Extrapolations}\label{sec:extrapolations}

    The remaining  issue in practice is that the baryon mass range in Fig.~\ref{fig:ev-cc} 
    cannot be scanned up to arbitrarily large masses 
    due to the singularities of the quark and diquark propagators in the integrands of  the quark-diquark BSE.
    We calculate the quark  and diquark propagators in the complex plane,
    and the quark-diquark BSE samples them inside complex parabolas
    that grow with the baryon mass. The contour that touches the nearest poles in the quark propagator
    defines the quark pole mass $m_q^\text{pole}$, which is defined from the apex $p^2 = -(m_q^\text{pole})^2$ of the respective parabola,
    and the pole mass in a diquark propagator is the diquark mass $m_\text{dq}$.
    The freedom in choosing the momentum partitioning parameters in the quark-diquark BSE allows one to maximize
    the accessible domain in the baryon mass, whose maximum value we denote by $M_\text{max}$.
    For example, for light baryons one has $m_q^\text{pole} \approx 0.55$ GeV from the quark DSE solution,
    $m_\text{dq} \approx 0.8$ GeV from the scalar diquark BSE, and the optimal momentum partitioning
    leads to $M_\text{max} = m_q^\text{pole} + m_\text{dq} \approx 1.35$~GeV. For  baryons containing several diquark flavors 
    the procedure gets more involved and is explained in Appendix~\ref{subappendix: Singularities restrictions},
    where also the resulting $M_\text{max}$ values are given.

    For the lowest-lying baryons, the eigenvalue curves intersect with 1 for $M < M_\text{max}$. In these cases we employ
    a cubic interpolation of the eigenvalue curves and a root search (using bisection method) to a tolerance well below the grid spacing
    to extract the baryon mass.

    For  eigenvalues that do not intersect with 1 below  $M = M_\text{max}$, 
    in principle one would need to employ contour deformations which is well beyond the scope of the present work.
    On the other hand,  $M_\text{max}$ does not correspond to a physical threshold since the nearest quark poles are complex conjugate,
    hence crossing $M_\text{max}$ does not involve non-analyticities. Therefore, extrapolations are well justified.
    To this end, for each eigenvalue an ensemble of up to  $1000$ random sample points are generated within a given mass window.
    We then perform polynomial, Gaussian and continued-fraction Schlessinger fits~\cite{Schlessinger:1968vsk,Tripolt:2016cya,Tripolt:2018xeo,Binosi:2019ecz}
    and take their averages and combined uncertainties to determine the extrapolated masses. 
    The mass window only goes up until $5-10\%$ of $M_\text{max}$ to exclude the region where the singularities begin to affect the eigenvalues,
    and we discard regions where two curves show a strong curvature due to  level repulsion.
    If two extrapolated eigenvalues cross each other, this would also induce level repulsion
    so that one eigenvalue is the continuation of the other. However, multiple crossings may dilute such behavior,
    so we discard eigenvalues whose continuations cross with other curves more than once.
    We also exclude eigenvalues that bend over and do not intersect with~1.
    Since higher-lying eigenvalues require progressively longer extrapolations beyond $M_\text{max}$,
    their resulting masses become increasingly unreliable. Therefore, we restrict the analysis to the ground  
    and  first three excited states in each $J^P$ and flavor channel, and a channel contains fewer states when curves are discarded by the criteria above.  

	\begin{figure}[t]
		\centering
		\includegraphics[width=0.9\columnwidth]{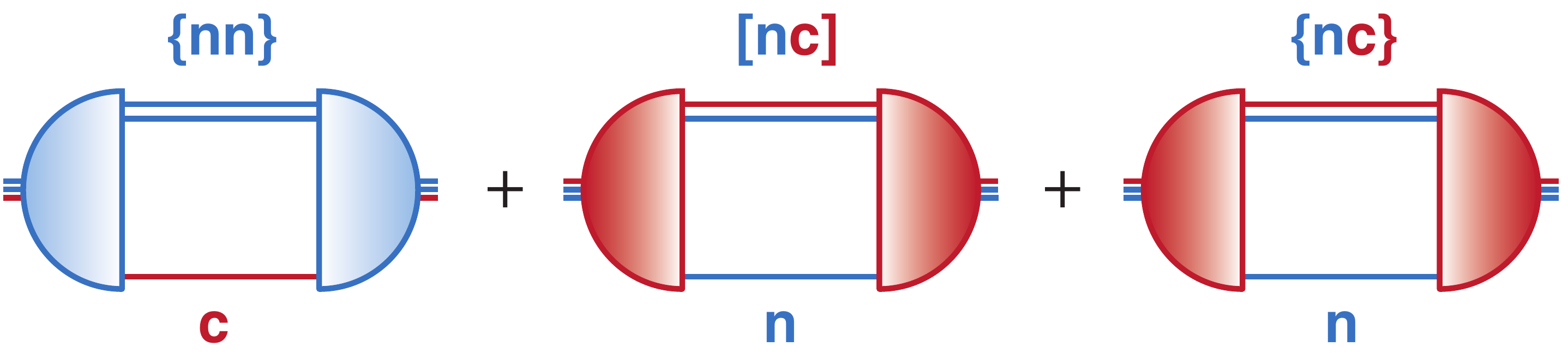}
		\caption{Norm integral for the $\Sigma_c$ ($nnc$), with the same contributions as in Fig.~\ref{fig: Sigma_c BSE matrix}. }\label{fig: Norm integral}
	\end{figure}

	\begin{table*}[t]
		\centering

\begingroup
\setlength{\tabcolsep}{5pt}           
\renewcommand{\arraystretch}{1.5}    
\begin{tabular}{|c|cc|}
    \cline{2-3}
    \multicolumn{1}{c|}{} & $m_q$ & $m_q^\text{pole}$ \\ \hline
    $n$ & 0.004 & 0.55 \\
    $s$ & 0.085 & 0.75 \\
    $c$ & 0.860 & 1.82 \\[1mm] \hline
\end{tabular}
\quad
\hlsetwidth
\tikz[remember picture,overlay]{
  \hlbox{yellow}{y1-l}{y1-r}
  \hlbox{yellow}{y2a-l}{y2b-r}
  \hlbox{yellow}{y3a-l}{y3b-r}
  \hlbox{blue}{b1-l}{b1-r}
  \hlbox{blue}{b2b-l}{b2a-r}
  \hlboxc{red}{r1-l}{r1-r}
  \hlboxc{red}{r2-l}{r2-r}
  \hlboxc{red}{r3-l}{r3-r}
  \hlboxc{red}{r4-l}{r4-r}
  \hlboxc{red}{r5-l}{r5-r}
  \hlboxc{red}{r6-l}{r6-r}
  \hlbox{blue}{b2b-l}{b2a-r}
  \hlbox{blue}{b3b-l}{b3a-r}
}%
\begin{tabular}{|c|c||cc|cc||cc|cc|}
    \cline{2-10}
    \multicolumn{1}{c|}{} & $M_\text{max}$ & $0^{-+}$ & $1^{--}$ & $0^{++}$ & $1^{+-}$ & SC & AV & PS & V  \\ \hline
    $nn$  & 1.09 & \hl{y1}{0.14}  & 0.75           & 1.12(1) & \hl{b1}{1.24(1)}  & 0.81              & 1.01              & 1.24(2)       & 1.34(1)    \\
    $ns$  & 1.30 & \hl{y2a}{0.46} & \hl{y2b}{0.91} & 1.07    & \hl{b2a}{1.25(1)} & \hl{r1}{1.05}     & \hl{r2}{1.24(2)}  & 1.43(2)       & 1.51(2)    \\
    $ss$  & 1.50 & 0.70           & 1.08           & 1.35(1) & \hl{b2b}{1.44(1)} & \gr{1.26}         & 1.41(2)           & \gr{1.61(2)}  & 1.69(2)    \\
$nc$      & 2.37 & 1.77           & 2.07           & 2.28(3) & \hl{b3a}{2.42(3)} & \hl{r3}{2.48(7)}  & \hl{r4}{2.58(10)} & 2.84(10)      & 2.94(13) \\
$sc$      & 2.57 & 1.89           & 2.17           & 2.43(3) & 2.51(3)           & \hl{r5}{2.60(4)}  & \hl{r6}{2.69(8)}  & 3.00(9)       & 2.98(8) \\
$cc$      & 3.63 & \hl{y3a}{2.95} & \hl{y3b}{3.14} & 3.41(9) & \hl{b3b}{3.48(4)} & \gr{3.54(5)}      & 3.59(9)           & \gr{3.77(18)} & 3.90(8) \\[0.3mm] \hline
\end{tabular}
\endgroup
		\caption{Left: Current-quark masses and resulting quark pole masses for $n$, $s$ and $c$. Right: Calculated meson and diquark masses
                 and contour mass $M_\text{max}$. The  pseudoscalar mesons highlighted in yellow
                 are used to set the current-quark masses, and the  axialvector mesons highlighted in blue determine the strengths
                 of the scalar- and axialvector-meson channels. For the  scalar and axialvector diquarks highlighted in red
                 we readjust the normalizations by certain baryon ground states as described in the text.
                 For $ss$ and $cc$, only the axialvector and vector
                 diquarks are allowed due to symmetry. All numbers are given in GeV.}
		\label{tab:mesons-diquarks}
	\end{table*}

	\subsection{Orbital angular momentum and diquark profiles}   \label{sec:oam}

     Since the structure of a baryon is encoded in its amplitudes $f_k(p^2,z)$ in Eqs.~(\ref{phi-decomp-12}--\ref{phi-decomp-32}), 
     a useful diagnostic of a state is its orbital angular momentum (OAM) content.
     This can be computed from its norm integral, which in the matrix-vector notation of Eq.~\eqref{fGf} is given by $\mathbf{f}^\dag \mathbf{G\,f}$.
     Each incoming and outgoing amplitude has contributions from different OAM sectors $l=0,1,2,3$
     in the baryon's rest frame according to Table.~\ref{table:basis}, i.e., from $s$, $p$, $d$ and $f$ waves.
     The resulting norm contribution matrix has the structure
	\begin{equation}\label{eq: Partial waves matrix}
		\mathbf{f}^\dag_i \mathbf{G\,f_j} = \begin{pmatrix}
			ss & sp & sd & sf \\
			ps & pp & pd & pf \\
			ds & dp & dd & df \\
			fs & fp & fd & ff
		\end{pmatrix}\, 
	\end{equation}
     and contains also mixed contributions such as $sp = ps$, which we attribute proportionally to $s$ and $p$ to
    arrive at a norm contribution vector $\{s,p,d,f\}$. 
    In this way, the $s$, $p$, $d$ and $f$ contributions are the respective sums over the first, second, third and fourth rows or columns of the matrix.
    Dividing its entries by their sum, which is the norm,
    gives the percentage of each OAM sector contributing to the baryon in question.
    In Sec.~\ref{sec: Results} we  plot these OAM profiles for each computed baryon.

    Another useful diagnostic is the diquark content of a given baryon.
    This is also determined from the norm integral $\mathbf{f}^\dag \mathbf{G\,f}$,
    but in this case there are no off-diagonal components because the propagator matrix
    does not mix the diquark content.
    An example is shown in Fig.~\ref{fig: Norm integral} for the $\Sigma_c$, which
    consists of $\{nn\}$, $[nc]$ and $\{nc\}$ diquarks. 
    The  antisymmetric components can be  scalar and pseudoscalar
    and their symmetric components belong to axialvector and vector diquarks.
    These diquark profiles will also be shown 
    in Sec.~\ref{sec: Results} for each baryon. 

	For states whose eigenvalue curves require extrapolation, the OAM and diquark contributions 
    must also be extrapolated. We extrapolate them using simple linear regression up to the predicted mass interval.
    Their uncertainties are obtained from the values obtained from the lower and upper bounds of this interval. 

    \subsection{Parameters and numerical setup}
	\label{sec:parameters}

    In the following we describe the parameters used in our calculations.
    We solve the quark DSEs, meson BSEs and diquark BSEs in a rainbow-ladder truncation
    using the Maris-Tandy interaction (see Appendix~\ref{sec:q+dq}). 
    Its scale parameter $\Lambda=0.74$~GeV is determined by the experimental pion decay constant $f_\pi = 92$~MeV.
    We used a fixed shape parameter $\eta = 1.8$; a variation of 
    $\eta = 1.6 \dots 2.0$ has little effect on many hadron observables, and its effect on the baryon spectrum is
    commensurate with the extrapolation errors quoted in Sec.~\ref{sec: Results}.
    
\begin{figure}[t]
		\centering
		\includegraphics[width=0.9\columnwidth]{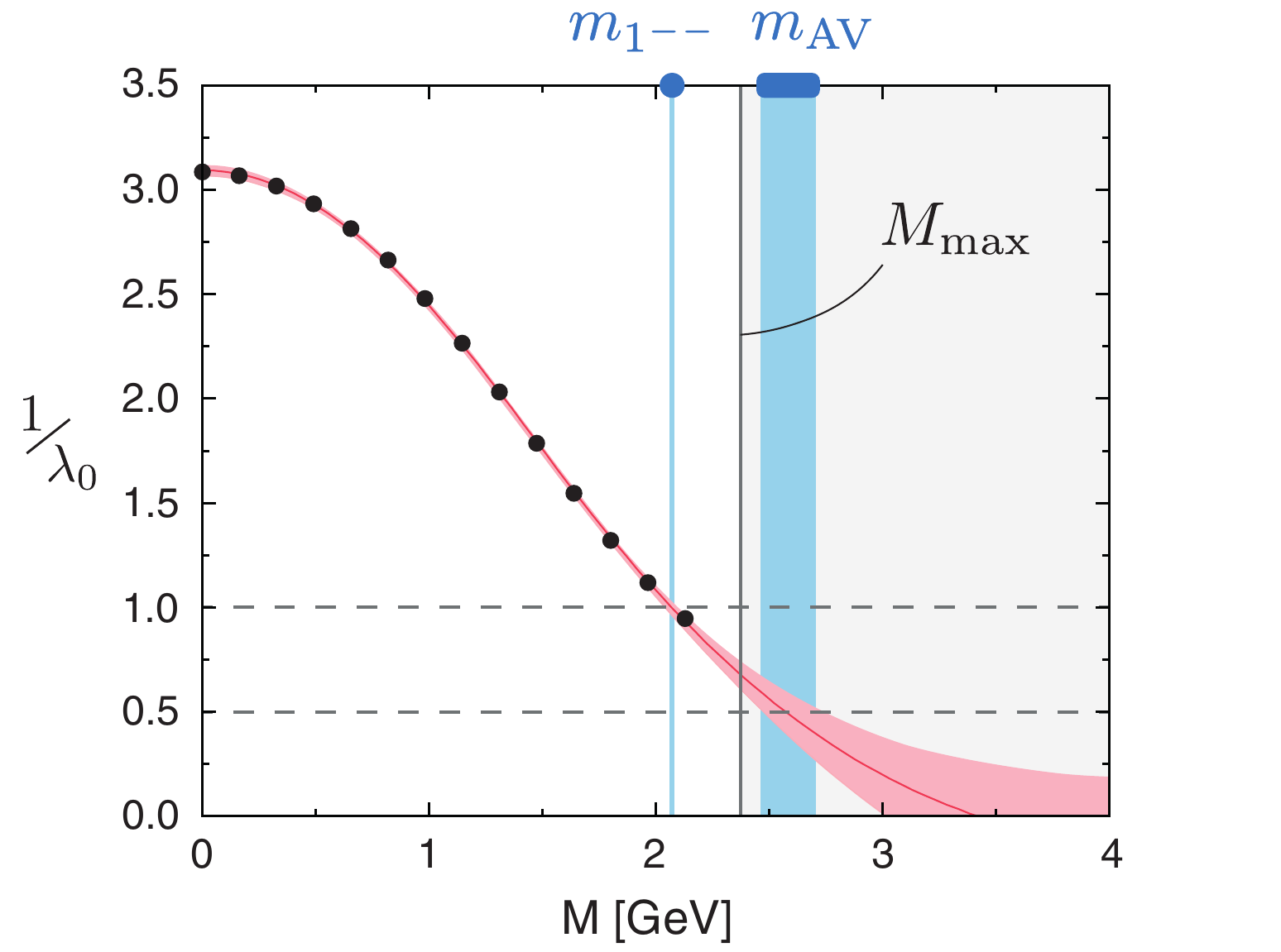}
		\caption{Eigenvalue curve for the $n\bar{c}$ vector meson and $nc$ axialvector diquark ground state,
        plotted over the mass.
         The data points are calculated from the BSE and extrapolated beyond $M_\text{max}$.
         The intersection with 1 determines the meson mass and the intersection with $\nicefrac{1}{2}$ the diquark mass.}\label{fig:ns-ev}
	\end{figure}

    The meson and diquark BSEs in rainbow-ladder are identical up to a  factor~2 stemming from the color trace,
    which implies that diquarks are less strongly bound than their meson partners.
    Therefore, mesons and diquarks are connected:
    pseudoscalar mesons ($0^{-+}$) are linked with scalar diquarks (SC),
    vector mesons ($1^{--}$) with axialvector diquarks (AV),
    scalar mesons ($0^{++}$) with pseudoscalar diquarks (PS),
    axialvector mesons ($1^{+-}$) with vector diquarks (VC), and so on.
    When plotting the inverse BSE eigenvalues over the mass, the intersection  $1/\lambda_i = 1$
    determines the meson mass and the intersection $1/\lambda_i = \nicefrac{1}{2}$ 
     the  diquark mass from the same eigenvalue. This is illustrated in Fig.~\ref{fig:ns-ev} for the ground state
     in the $n\bar{c}$ vector-meson and $nc$ axialvector diquark channel.
     The  eigenvectors are the meson and diquark BSAs.

    The corresponding quark, meson and diquark masses are collected in Table~\ref{tab:mesons-diquarks}.
    The left table lists the input current-quark masses $m_q = m_n, m_s, m_c$ for light, strange and charm quarks
    at the renormalization point $\mu = 19$~GeV.
    These are fixed by the pseudoscalar and vector-meson masses highlighted in yellow in the right table; the light quark mass is fixed by the pion mass, the strange quark by the average of the $K$ and $K^\ast$ masses,
    and the charm quark by the average of the $\eta_c$ and $J/\psi$ masses. 
    The left table also shows the
    quark pole masses $m_q^\text{pole}$ obtained from the parabolic contour
    that intersects with the nearest poles in the complex plane of the quark propagator.
    Their sums define the contour masses $M_\text{max}$ for mesons and diquarks displayed in the right table,
    which are the maximum masses that can be reached in their respective BSEs without performing contour deformations.
    All the masses in the vicinity and beyond this threshold are then extrapolated, using a combination of polynomial and Gaussian fits, as depicted for the $nc$ axialvector diquark in Fig.~\ref{fig:ns-ev}. Below the threshold, we obtain them directly by bisection. The errors of the diquark masses result in a maximum deviation of approximately $2.5$~\% for their associated baryon estimates; on average less than that. Overall, these contributions are negligible relative to the extrapolation error and thus have little effect on the total uncertainty of our baryon mass estimates.

    The rainbow-ladder truncation provides a fair description of pseudoscalar and vector mesons, 
    and by extension their scalar and axialvector diquark partners, which are the dominant diquark channels across the baryon spectrum.
    On the other hand, the scalar and axialvector mesons (and thus the pseudoscalar and vector diquarks)  are more problematic:
    While the scalar mesons are subject to strong mixing effects with four-quark states~\cite{Eichmann:2015cra,Santowsky:2020pwd,Santowsky:2021ugd},
    the axialvector mesons come out too light and obtain large repulsive shifts beyond rainbow-ladder~\cite{Chang:2009zb,Williams:2015cvx,Ferreira:2026gbe}.
    These effects are also visible in the negative-parity baryon spectrum, which comes out too light in rainbow-ladder 
    because pseudoscalar and vector diquarks also play an important role.
    For this reason, we follow Refs.~\cite{Roberts:2011cf,Chen:2012qr,Eichmann:2016hgl} and modify the $n\bar{n}$ scalar and axialvector meson BSEs
    by a common factor $c_n = 0.35$ in front of their kernels, which is fixed by the mass of the $b_1(1235)$ meson.
    This reduces the binding in these channels and pushes their masses up along with their diquark partners. 
    For the $ns$ and $ss$ diquarks, we use $c_s = 0.65$,
    which is fixed by the average of the $n\bar{s}$ and $s\bar{s}$ axialvector mesons $K_1(1270)$ and $h_1(1415)$.
    For the $nc$, $sc$ and $cc$ diquarks, we use a common parameter $c_c = 0.80$,
    which follows from averaging over the axialvector mesons  $D_1(2420)$, $D_{s1}(2460)$ and $h_c(3525)$. All these mesons are highlighted in blue in the $1^{+-}$ column of Table~\ref{tab:mesons-diquarks}.
    The $0^{++}$ mesons, as well as the pseudoscalar and vector diquark masses in this table,
    are obtained with the same parameters $c_n$, $c_s$ and $c_c$ in their respective BSEs.

    Concerning the diquarks with unequal quark flavor content ($ns$, $nc$, $sc$), we are faced with additional challenges.
    One aspect is the loss of symmetry discussed below Eq.~\eqref{diquark-symmetry}, which entails that scalar and pseudoscalar diquarks
    are no longer purely flavor-antisymmetric and axialvector and vector diquarks no longer purely flavor-symmetric; instead they would pick up 
    corrections depending on the quark mass differences. 
    Another aspect is the appearance of complex conjugate eigenvalues in these cases,
    which are eliminated by the spectral reconstruction described in Sec.~\ref{sec:sr}.
    All $ns$, $nc$ and $sc$ meson and diquark masses quoted in Table~\ref{tab:mesons-diquarks}
    were obtained using a spectral reconstruction.
    The third aspect is the fact that the resulting diquark masses
     often lie above $M_\text{max}$ and must be extrapolated. 
     In those cases, also the diquark BSAs cannot be calculated directly. However, these are needed for the calculation of
     the diquark normalizations and propagators, both of which enter in the quark-diquark BSE.
     A clean solution would involve contour deformations, which is not yet feasible in this case.
     Instead, we read off the diquark amplitudes at a mass $M < M_\text{max}$ and restore the onshell normalization
     afterwards; details on this procedure are given in Appendix~\ref{sec:dq-beyond-contour}.

     The accumulation of these effects has the consequence that the spectra for baryons with $ns$, $nc$ and $sc$ diquarks
     are typically shifted  upwards or downwards, which implies
     that the underlying binding from the diquarks is either too weak or too strong. For this reason,
     we readjust the normalizations of the six scalar and axialvector $ns$, $nc$ and $sc$ diquarks
     (highlighted in Table~\ref{tab:mesons-diquarks}) by selected baryon ground states:
     We use the $\Sigma(1/2^+)$ and $\Sigma(3/2^+)$ to adjust the $ns$ diquark normalizations, 
     the $\Sigma_c(1/2^+)$ and $\Sigma_c(3/2^+)$ for the $nc$ diquarks and the
     $\Omega_c(1/2^+)$ and $\Omega_c(3/2^+)$ for the $sc$ diquarks.
     The necessary correction factors are in the range $\sim 0.9 \dots 1.4$, 
     which suggests that the diquark dynamics is  sufficiently robust to describe
     the  features of the baryon spectrum.
     All other states are then predictions, while for $nn$, $ss$ and $cc$ diquarks such readjustments are not needed.
     
     In summary, our setup consists of  seven parameters determined in the meson sector: $f_\pi$ sets the scale,
     three (combinations of) pseudoscalar-and vector meson masses set the current-quark masses, and three (combinations of)
     axialvector-meson masses determine the strength in the pseudoscalar and vector diquark channels,
     thereby simulating beyond-rainbow-ladder effects.
     In addition, six baryon ground states are used to readjust the diquark normalizations for the scalar and axialvector $ns$, $nc$ and $sc$ diquarks,
     although in principle this could be avoided by employing contour deformations and accounting for the mixed flavor symmetries
     of unequal-mass diquarks.

    

	\section{Results}
	\label{sec: Results}

In this section we present our results for the  mass spectra, orbital angular momentum  and diquark contributions 
for  baryons made of light, strange and charm quarks.
Our  guiding assumptions will be the following:
(i) For light baryons, the quark-diquark BSE  yields essentially the same spectrum as the original three-quark equation~\cite{Eichmann:2016hgl}.
Assuming that this extends also to charmed baryons, we  view the quark-diquark BSE as a   sufficiently reliable
proxy for the three-body equation.
(ii) For light baryons, the quark-diquark BSE essentially reproduces the experimental spectrum,
so it appears to capture the essence of the three-quark dynamics of baryons.
What a rainbow-ladder three-body calculation cannot provide are multiquark effects,
which include intermediate meson-baryon channels. These would generate multihadron cuts and shift the baryon poles into the complex plane,
thereby turning them into resonances. 
In principle, such effects could be systematically included by going beyond rainbow-ladder, although 
this would require the dynamical inclusion of $q\bar{q}$ and $qqq$ correlation functions, 
e.g., through a 6PI effective action generalizing Refs.~\cite{Carrington:2011dw,Wessely:2026cqq}. 
Alternatively, one could couple the three- and five-quark equations with each other; 
the groundwork for this has been  laid out in Refs.~\cite{Eichmann:2025gyz,torres-et-al}, where five-body equations have been solved and
 the spectra of heavy pentaquarks were calculated from a five-quark BSE.
In any case, baryons with substantial multiquark components
cannot be expected to be well reproduced by a three-body or quark-diquark equation in rainbow-ladder,
so our guiding assumption will be that states 
with significant discrepancies compared to experiment are candidates for strong multiquark admixtures.

Each figure in the following subsections shows the spectrum for baryons with given quark content
and isospin according to Table~\ref{fig:flavor}: Nucleon, $\Delta$, $\Sigma$, $\Lambda$, $\Xi$, $\Omega$, $\Sigma_c$, $\Lambda_c$, $\Xi_c$, 
$\Omega_c$, $\Xi_{cc}$, $\Omega_{cc}$ and $\Omega_{ccc}$, and for $J^P = 1/2^+$, $1/2^-$, $3/2^+$, and $3/2^-$ each.
As discussed in Sec.~\ref{sec:flavor}, flavor mixing is automatic
so that, e.g., $\Sigma_c$ states in the octet and decuplet appear in the same spectrum.
For each $J^P$ our ground state in black up to the third excited state in  gray
are shown on the left, and the box heights are the extrapolation uncertainties.
The corresponding masses are collected in Table~\ref{tab: Mass summary}.
The contour masses $M_\text{max}$ above which the eigenvalues are extrapolated are shown by horizontal red lines.
We include at most three excited states in each channel because for higher-lying states the extrapolations become increasingly unreliable.
The PDG states~\cite{ParticleDataGroup:2026mpi} are shown  in blue on the right in each $J^P$ channel if $J^P$ is known and in red otherwise.
We quote the real part of the pole position where available and the Breit-Wigner mass otherwise.
The ground states used to adjust the diquark normalizations (see Sec.~\ref{sec:parameters}) are framed by boxes in the figures.

To  judge the importance of coupled-channel dynamics, we also show the lowest-lying meson-baryon thresholds
in the figures by green dashed lines. We only include them in the negative-parity channels, whose quantum numbers are obtained by coupling
pseudoscalar ($0^-$) or vector mesons ($1^-$) with octet or decuplet ground-state baryons ($1/2^+$, $3/2^+$) in an $S$ wave. 
If an experimental state happens to be close to a threshold,
this is suggestive of a molecular nature and thus a five-quark admixture.
For baryons with positive parity the situation is usually more complicated and requires 
a meson-baryon coupling in $P$ wave, or three-body dynamics including the coupling of baryons with the $\sigma/f_0(500)$ resonance.

Let us also remark on the semantics. By Poincaré invariance, baryons are only distinguished by $J^P$ and their mass
(in addition to the flavor quantum numbers), as they are also listed in the PDG. Therefore, each $J^P$ channel consists of a ground state and excitations,
and we will refer, e.g., to the lowest negative-parity states as the $J^P = 1/2^-$ and $J^P = 3/2^-$ ground states.
In the nonrelativistic quark model~\cite{Capstick:2000qj,Burkert:2025coj} 
orbital angular momentum is assumed to be separately conserved, which allows one to distinguish 
radial and orbital excitations. In that sense, the lowest negative-parity $1/2^-$ and $3/2^-$ states
are the $1p$ orbital  excitations of the $1/2^+$ and $3/2^+$ ground states, 
and their mass differences describe the orbital excitation energy.
The Roper-like $1/2^+$ and $3/2^+$ states are  the $2s$ radial excitations,
followed by the $2d$ second orbital excitations in the $3/2^+$ channel, and so on.
Since this language is probably more familiar, and the corresponding patterns are also visible in the spectra, 
we will use both terminologies interchangeably.

As mentioned earlier, relativistically the orbital angular momentum components mix, 
and a baryon can have any rest-frame orbital angular momentum ($l=0,1,2,3$ or $s$, $p$, $d$ and $f$ waves) 
compatible with the angular momentum addition rules, irrespective of parity constraints.
Here the values for $l$ refer to the tensor basis in Table~\ref{table:basis}.
The bottom panels in each of the following figures display the orbital angular momentum profiles described in Sec.~\ref{sec:oam},
together with the diquark profiles.
These will serve as useful diagnostics to identify a state, because states with similar compositions  appear across the spectra.
We will see that the quark model assignments often provide the dominant orbital components, but the mixing is clearly visible in every baryon.

\begin{table*}[!ht]
	\centering
	\renewcommand{\arraystretch}{1.12}
	\setlength{\tabcolsep}{8pt}
	\begin{adjustbox}{max width=\textwidth}
	\begin{tabular}{llcccc@{\hspace{1.6em}}llcccc}
		\toprule
		& & $1/2^+$ & $1/2^-$ & $3/2^+$ & $3/2^-$ & & & $1/2^+$ & $1/2^-$ & $3/2^+$ & $3/2^-$ \\
		\midrule
		  & Grd & $0.94$ & $1.49(4)$ & $1.71(6)$ & $1.52(6)$ &  & Grd & $2.34$ & $2.72(5)$ & $3.01(12)$ & $2.79(7)$ \\
		 $N$ & 1st & $1.64(10)$ & $1.61(5)$ & $1.78(7)$ & $1.71(5)$ & $\Lambda_c$ & 1st & $2.95(4)$ & $2.77(4)$ & $3.12(5)$ & $2.90(8)$ \\
		 ($nnn$) & 2nd & $1.81(7)$ & $1.87(9)$ & $1.86(4)$ & $1.93(9)$ & ($nnc$) & 2nd & $2.99(4)$ & $3.00(5)$ & $3.18(5)$ & $3.05(8)$ \\
		  & 3rd & $1.95(7)$ & -- & -- & $2.16(17)$ &  & 3rd & $3.09(5)$ & $3.10(3)$ & $3.31(13)$ & $3.10(4)$ \\
		\midrule
		  & Grd & $1.79(3)$ & $1.60(2)$ & $1.23$ & $1.67(2)$ &  & Grd & $2.70$ & $3.15(1)$ & $2.76$ & $3.18(2)$ \\
		 $\Delta$ & 1st & $1.92(6)$ & $1.92(9)$ & $1.78(9)$ & $2.00(5)$ & $\Omega_c$ & 1st & $3.29(6)$ & $3.18(3)$ & $3.43(7)$ & $3.28(3)$ \\
		 ($nnn$) & 2nd & $2.29(9)$ & $2.15(10)$ & $1.93(8)$ & $2.25(11)$ & ($ssc$) & 2nd & $3.41(6)$ & $3.30(6)$ & $3.57(10)$ & $3.55(4)$ \\
		  & 3rd & -- & -- & $2.23(13)$ & -- &  & 3rd & $3.49(9)$ & $3.50(7)$ & $3.62(10)$ & -- \\
		\midrule
		  & Grd & $2.31(2)$ & $2.02$ & $1.68$ & $2.08$ &  & Grd & $1.35$ & $1.87$ & $1.54$ & $1.91(3)$ \\
		 $\Omega$ & 1st & $2.51(7)$ & $2.39(3)$ & $2.47(6)$ & $2.41(4)$ & $\Xi$ & 1st & $1.95(5)$ & $1.95(4)$ & $2.25(16)$ & $2.07(6)$ \\
		 ($sss$) & 2nd & $2.63(12)$ & $2.69(7)$ & $2.62(9)$ & $2.60(8)$ & ($nss$) & 2nd & $2.11(7)$ & $2.08(6)$ & $2.29(14)$ & $2.23(6)$ \\
		  & 3rd & -- & $2.91(12)$ & $2.76(8)$ & $2.65(7)$ &  & 3rd & $2.35(15)$ & $2.15(4)$ & -- & $2.26(6)$ \\
		\midrule
		  & Grd & $5.52(13)$ & $5.09$ & $4.76$ & $5.11$ &  & Grd & $3.71(1)$ & $4.00(1)$ & $3.76(1)$ & $4.03(1)$ \\
		 $\Omega_{ccc}$ & 1st & $5.90(18)$ & $5.75(13)$ & $5.72(4)$ & $5.97(17)$ & $\Xi_{cc}$ & 1st & $4.05(10)$ & $4.27(3)$ & $4.33(4)$ & $4.27(5)$ \\
		 ($ccc$) & 2nd & -- & $6.21(22)$ & $6.29(13)$ & $6.24(12)$ & ($ncc$) & 2nd & $4.30(9)$ & $4.35(10)$ & $4.51(6)$ & $4.46(13)$ \\
		  & 3rd & -- & -- & -- & $6.48(9)$ &  & 3rd & -- & -- & $4.61(8)$ & $4.73(17)$ \\
		\midrule
		  & Grd & $1.19$ & $1.69(3)$ & $1.38$ & $1.76(9)$ &  & Grd & $3.77$ & $4.11(1)$ & $3.83(1)$ & $4.15(1)$ \\
		 $\Sigma$ & 1st & $1.87(3)$ & $1.75(4)$ & $1.92(11)$ & $1.84(4)$ & $\Omega_{cc}$ & 1st & $4.45(11)$ & $4.39(4)$ & $4.69(7)$ & $4.38(6)$ \\
		 ($nns$) & 2nd & $2.00(10)$ & $1.90(8)$ & $2.02(9)$ & $2.05(7)$ & ($scc$) & 2nd & $4.59(16)$ & $4.59(11)$ & $4.75(7)$ & $4.42(5)$ \\
		  & 3rd & $2.09(9)$ & $2.22(9)$ & $2.13(15)$ & $2.38(17)$ &  & 3rd & -- & -- & $4.93(11)$ & $4.70(5)$ \\
		\midrule
		  & Grd & $1.13$ & $1.62(6)$ & $1.85(4)$ & $1.68(8)$ &  & Grd & $2.52$ & $2.90(4)$ & $2.64$ & $2.91(7)$ \\
		 $\Lambda$ & 1st & $1.78(7)$ & $1.70(5)$ & $1.89(5)$ & $1.74(7)$ & $\Xi_c$ & 1st & $2.56$ & $2.95(2)$ & $3.15(8)$ & $3.05(3)$ \\
		 ($nns$) & 2nd & $1.89(6)$ & $1.75(7)$ & $1.98(7)$ & $1.84(6)$ & ($nsc$) & 2nd & $2.91(5)$ & $3.01(4)$ & $3.22(4)$ & $3.12(3)$ \\
		  & 3rd & $1.94(8)$ & -- & -- & $2.26(17)$ &  & 3rd & $3.24(5)$ & $3.15(3)$ & $3.30(3)$ & -- \\
		\midrule
		  & Grd & $2.45$ & $2.79(2)$ & $2.52$ & $2.84(5)$ &  & Grd & $1.58(6)$ & $1.73(7)$ & $1.88(10)$ & $1.71(7)$ \\
		 $\Sigma_c$ & 1st & $2.90(4)$ & $2.82(3)$ & $3.04(6)$ & $2.94(6)$ & $\Lambda_1$ & 1st & $1.66(5)$ & $1.80(8)$ & $1.89(4)$ & $2.03(7)$ \\
		 ($nnc$) & 2nd & $3.05(8)$ & $3.01(6)$ & $3.10(4)$ & $3.02(7)$ & ($nns$) & 2nd & $1.78(9)$ & $1.94(11)$ & $2.05(14)$ & $2.28(28)$ \\
		  & 3rd & $3.18(8)$ & $3.09(7)$ & $3.15(4)$ & $3.25(7)$ &  & 3rd & $1.89(8)$ & $2.28(19)$ & $2.42(19)$ & -- \\
		\bottomrule
	\end{tabular}
	\end{adjustbox}
	\caption{Masses (in GeV) of the ground and first three excited states of all baryons in the four $J^P$ channels.
    Numbers without uncertainties are interpolated, all others are extrapolated as described in Sec.~\ref{sec:extrapolations}. $\Lambda_1$ denotes the ummixed flavor-singlet $\Lambda$ baryon.}\label{tab: Mass summary}
\end{table*}

	\subsection{Nucleon and $\Delta$}
	\label{sec:N}

\begin{figure}[t]
		\centering
		\includegraphics[width=\columnwidth]{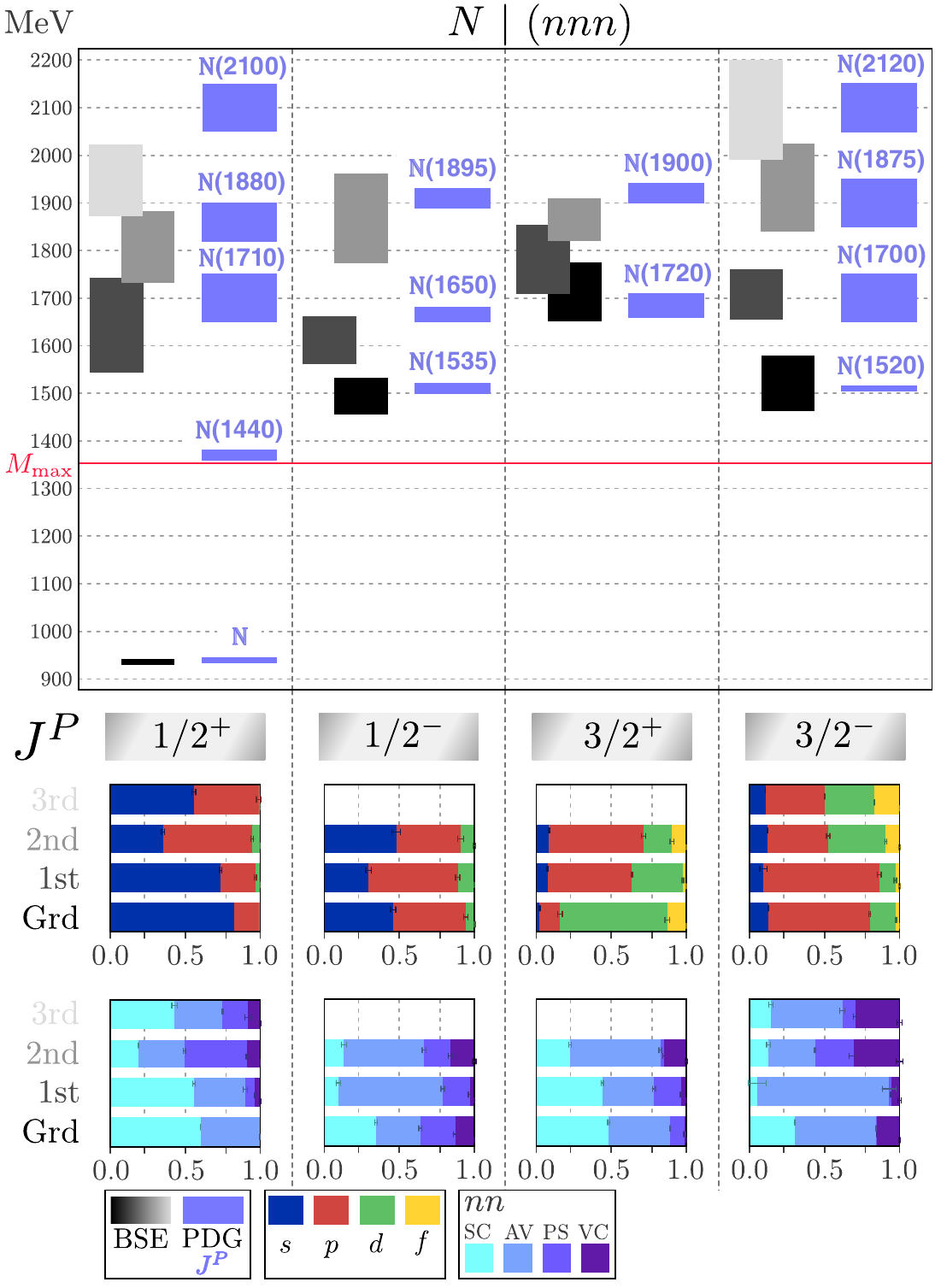}
		\caption{Results for the $N$ ($nnn$) baryons compared to the PDG~\cite{ParticleDataGroup:2026mpi}.
        The bottom panels show the orbital angular momentum and diquark profile of each state.}\label{fig: N results}
	\end{figure}

\begin{figure}[t]
		\centering
		\includegraphics[width=\columnwidth]{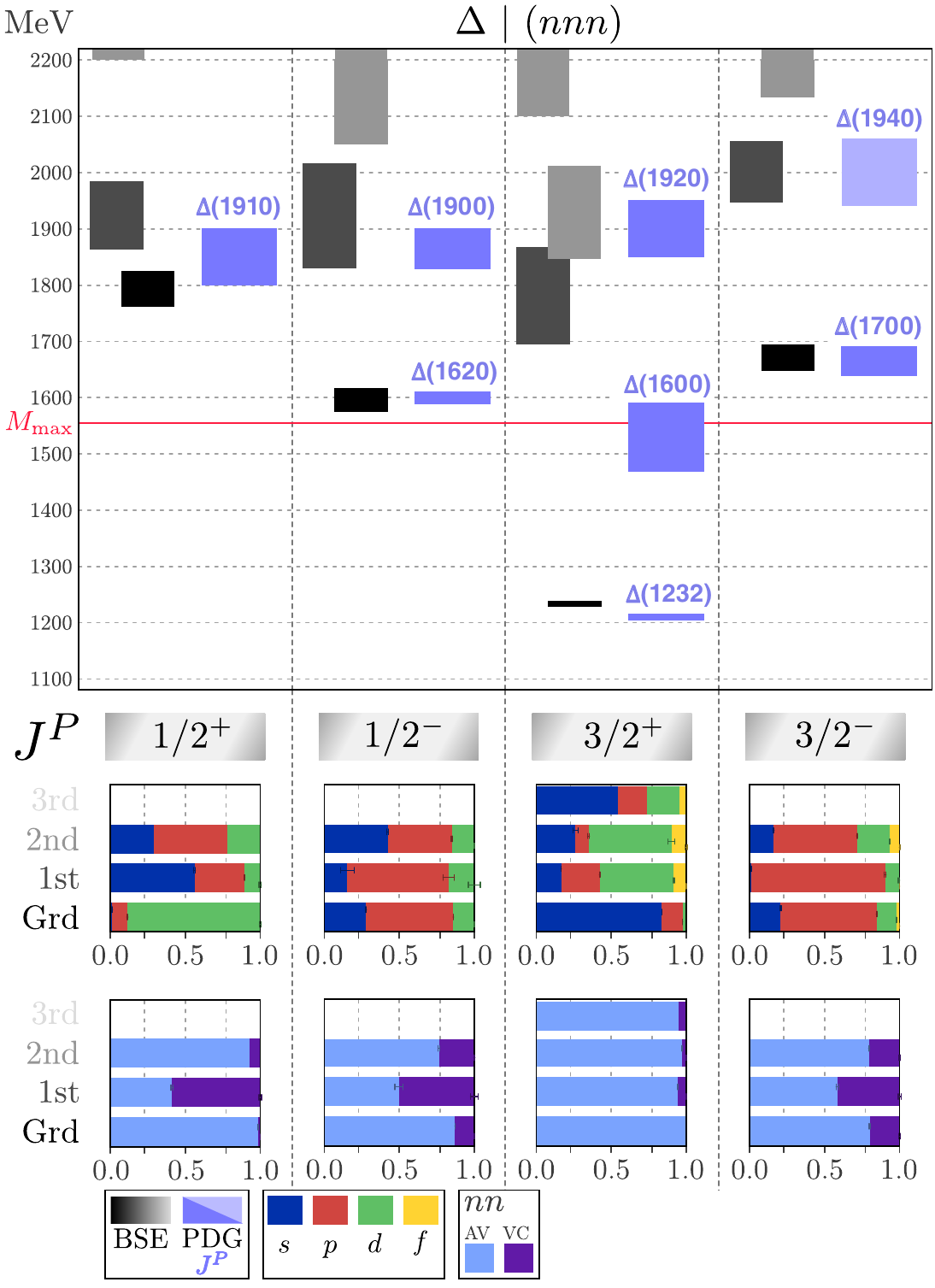}
		\caption{Results for the $\Delta$ ($nnn$) baryons. The arrangements are the same as in Fig.~\ref{fig: N results}.}\label{fig: Delta results}
        \vspace{3mm}
	\end{figure}

While the main focus of this work are heavy baryons, the light baryon spectrum will serve as a useful reference
as it provides the template for `pure' octet and decuplet states.
In Figs.~\ref{fig: N results} and~\ref{fig: Delta results} we show the results for the 
nucleon and $\Delta$ spectra.
We use the same setup as in Ref.~\cite{Eichmann:2016hgl} 
but employ in addition the spectral reconstruction described in Sec.~\ref{sec:sr}.

First of all, we note that the nucleon and $\Delta(1232)$ ground states 
are reproduced  without any adjustments.
The nucleon consists practically only of scalar and axialvector diquarks 
and the $\Delta$ only of axialvector diquarks, so neither of them is sensitive to pseudoscalar and vector diquarks. 
The only parameters  are therefore $m_\pi$ and $f_\pi$, which set the light current-quark mass and the scale. 
The agreement with experiment is rather nontrivial and  relies on the consistent treatment of the quark DSE and diquark BSEs,
including the full momentum and Dirac structure of the diquark amplitudes.
The nucleon and $\Delta(1232)$ are dominated by $s$ waves ($l=0$) 
but also have a substantial $p$-wave admixture ($l=1$), which is a relativistic effect also seen in three-body calculations~\cite{Eichmann:2016hgl}.

$\bm{N(1/2^+)}$: For the first excited state of the nucleon, the $N(1440)$ Roper resonance, the situation is quite different. It
appears to be one of  two states in the light sector that is strongly affected by the spectral reconstruction; 
the other is the $\Delta(1600)$, the Roper-like first excitation of the $\Delta(1232)$.
The corresponding eigenvalue of the Roper extrapolates to the $1600$ MeV region with a large uncertainty.
A large Roper mass is a typical feature in many quark models.
Dynamical coupled-channel analyses suggest that the state is strongly influenced by meson-baryon dynamics,
including $\sigma N$, $\pi N$ and $\pi \Delta$~\cite{Krehl:1999km,Suzuki:2009nj,Doring:2025sgb}.
Lattice calculations also indicate that the Roper couples strongly to $N\pi\pi$~\cite{Lang:2016hnn} 
and that it has large meson-baryon components~\cite{Kiratidis:2016hda,Liu:2016uzk,Wu:2017qve,Owa:2025mep}.
On the other hand, the Roper electromagnetic transition form factors show clear signatures of a three-quark state~\cite{Burkert:2017djo}.
These different pictures are not necessarily exclusive, because if a baryon is a mixture of $3q$, $5q$, $7q$, \dots components,
it may display characteristic features of all these sectors. In any case, the non-robust nature of the Roper 
in our analysis  supports the notion that it is likely more than a simple $3q$ state. We will see similar effects for all Roper-like states
throughout the spectrum, including also heavy baryons.

The remaining $N(1/2^+)$ states are compatible  with the $N(1710)$ and $N(1880)$.

In summary, the characteristics of the $N(1/2^+)$ channel are a nucleon-like ground state and a Roper-like first excitation.
The states are mixtures of scalar and axialvector diquarks in similar proportions, 
where the scalar diquark admixture shrinks in favor of pseudoscalar diquarks when going to higher excitations.
The low-lying states are dominated by $s$ waves, which decrease in favor of $p$ waves for higher excitations.  
The second excited state is dominated by $p$ waves and pseudoscalar diquarks.
$d$ waves ($l=2$) are negligible. 

    $\bm{N(1/2^-)}$ and $\bm{N(3/2^-)}$: The experimentally known negative-parity nucleons with $J^P = 1/2^-$ and $3/2^-$
      are roughly mass-degenerate. In the nonrelativistic quark model the spin-flavor $SU(6)$ construction accommodates this naturally,
      because these states are the $1p$ orbital excitations with one unit of orbital angular momentum in a spin-flavor $\mathbf{70}$-plet.
      For spin $s=1/2$ this gives a doublet with $J^P = \{ 1/2^-, 3/2^-\}$,  which can be assigned to the $N(1535)$ and $N(1520)$, 
      and   $s=3/2$ yields a triplet with $J^P = \{ 1/2^-, 3/2^-, 5/2^-\}$ corresponding to the $N(1650)$, $N(1700)$ and the $5/2^-$ state $N(1675)$.
     The $N(1895)$ and $N(1875)$  then belong to the $3p$ excitation band,
     although the quark model predicts many more states in the same mass region~\cite{Burkert:2025coj}.

    In our covariant calculations the pattern of these states  agrees with experiment. 
    The masses of the $J=1/2^-$ and $3/2^-$ states are indeed  similar, 
    which is nowhere imposed in the quark-diquark BSE and a purely dynamical effect.
    Both channels have large $p$-wave components, as expected in the  quark model,  
     but the  details are  different: in the $J=1/2^-$ channel the $p$ waves are partnered with $s$ waves,
     while in the $J=3/2^-$ channel their partners are mainly $d$ waves. 
     All $N(1/2^-)$ and $N(3/2^-)$ states have large axialvector diquark components,
     which are  the dominant contributions in most cases.

     Especially interesting are the two lowest-lying states in the $N(1/2^-)$ channel corresponding to the parity partner $N(1535)$ of the nucleon
and the $N(1650)$. One has a sizeable pseudoscalar diquark component and the other a large axialvector component.
The pseudoscalar diquark plays a major role in this channel. 
If one reduces the strength of the pseudoscalar diquark
by varying the parameter $c_n$ (described in Sec.~\ref{sec:parameters}) from $c_n = 1$ (full strength) to $c_n = 0$ (pseudoscalar diquark removed),
then the mass of the pseudoscalar-dominated state increases from about $1200$~MeV, switches its role with the first excited state, and
eventually lands high in the spectrum (see Fig.~2.2.13 in Ref.~\cite{Barabanov:2020jvn}).
The value $c_n = 0.35$ determined by the axialvector mesons yields two nearby states, similar to the experimental spectrum.

Other interesting cases are the second and third excitations in the $J=3/2^-$ channel corresponding to the $N(1875)$ and $N(2120)$;
these have substantial $d$- and $f$-wave components and strong pseudoscalar and vector diquark admixtures.

     $\bm{N(3/2^+)}$: In the quark model the $N(3/2^+)$ states are $2d$ states with two units of orbital angular momentum,
     which explains their high masses. In our calculations these are not purely $d$ waves because $p$ waves are also important  or even dominant,
     and they consist of  scalar, axialvector and pseudoscalar diquarks.
     Recent experimental analyses suggest a second $N'(1720)$ state in this channel~\cite{Mokeev:2020hhu}.
     In our present calculation we also find three states in the mass region between the $N(1720)$ and $N(1900)$,
     but the highest one comes from an eigenvalue repulsion close to $M_\text{max}$
     and its extrapolation should thus be interpreted with caution.
     In general, it is not uncommon that higher-lying eigenvalues come in bundles that interact with or repel each other,
     which impedes extrapolations too far beyond $M_\text{max}$.

    $\bm{\Delta}$ \textbf{spectrum}: 
    Like for the nucleons, our $\Delta$  spectrum in Fig.~\ref{fig: Delta results} shows overall agreement with the PDG.
    As mentioned earlier, the Roper-like $\Delta(1600)$ comes out too high, but all other states in the spectrum are compatible with experiment. 
    In addition, we find further states in each channel above 2~GeV (see also Table~\ref{tab: Mass summary}).
    The $\Delta$ states are  made of axialvector and vector diquarks only, because the flavor-antisymmetric 
    scalar and pseudoscalar diquarks with $I=0$ cannot be combined with a quark to produce flavor-symmetric $I=3/2$ states.

    The negative-parity $\Delta(1/2^-)$ and $\Delta(3/2^-)$ states resemble their nucleon partners. 
    In the quark model, they are their multiplet partners with one unit of orbital angular momentum: $\Delta(1620)$ and $\Delta(1700)$ belong to the $\bm{70}$-plet corresponding to $1p$, and $\Delta(1900)$ and $\Delta(1940)$ belong to the $3p$  excitation band.
    Our results are roughly consistent with this because our negative-parity states are overall dominated by $p$ waves, 
    although they have sizeable admixtures from $s$ and $d$ waves.

    Concerning the $\Delta(1/2^+)$ and $\Delta(3/2^+)$ channels, in the quark model 
    the Roper-like $\Delta(1600)$ is a radial excitation while the $\Delta(1910)$ and $\Delta(1920)$
    are $2d$ states with two units of orbital angular momentum. 
    In our calculation all three are dominated by  $d$ waves, however in admixture with other components.
    For the higher-lying $\Delta(1/2^+)$ and $\Delta(3/2^+)$ states the $d$-wave components are again reduced,
    and the lowest $\Delta(3/2^+)$ excitation dominated by $s$ waves is actually the third excited state.
    
    \textbf{Summary:}
    The nucleon and $\Delta(1232)$ spectra are overall well reproduced without adjustments;
     all  parameters are fixed in the meson sector.
    The exceptions are the $N(1440)$ Roper and $\Delta(1600)$ resonances, which come out too high 
    and give a first hint of multiquark admixtures.
    The orbital angular momentum profiles across the spectra resemble the quark model patterns 
    but always come in admixtures, most of which are not possible nonrelativistically.
    The scalar diquark is only prevalent in the nucleon $1/2^+$ and $3/2^+$ channels,
    whereas all other channels are dominated by axialvector and other diquarks.
    The nucleon and $\Delta$ spectra will serve as the pure octet and decuplet templates for all other baryons.

	\subsection{$\Omega$ and $\Omega_{ccc}$}
	\label{subsec: Baryons with three equal flavors}

    Let us now consider the $\Omega$ and $\Omega_{ccc}$ baryons with three identical quark flavors.
    Both are $\Delta$-like baryons in the $\bm{20}_S$ multiplet, which cannot mix with other multiplets
    since they consist of three  quarks in a totally symmetric flavor state.
    Therefore, they only involve  axialvector and vector $\{ss\}$ or $\{cc\}$ diquarks, respectively.
    
\begin{figure}[t]
		\centering
		\includegraphics[width=\columnwidth]{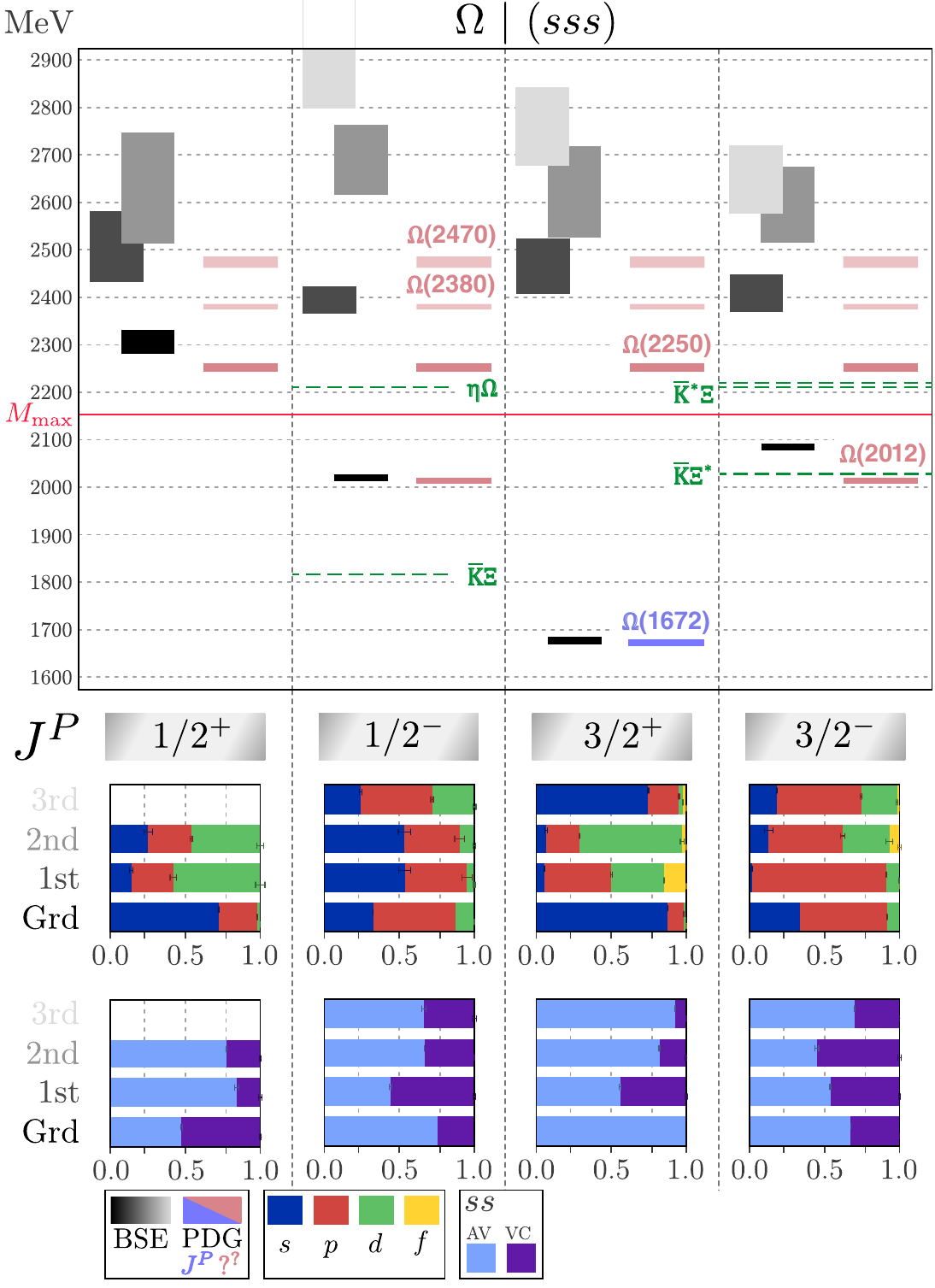}
		\caption{Results for the $\Omega$ ($sss$) baryon. 
        The PDG states  without $J^P$ assignment are displayed in all channels except for the negative-parity $\Omega(2012)$.
        The meson-baryon  thresholds in the negative-parity channels below 2300~MeV are shown by dashed green lines.
        }\label{fig: Omega results}
	\end{figure}

\begin{figure}[t]
		\centering
		\includegraphics[width=\columnwidth]{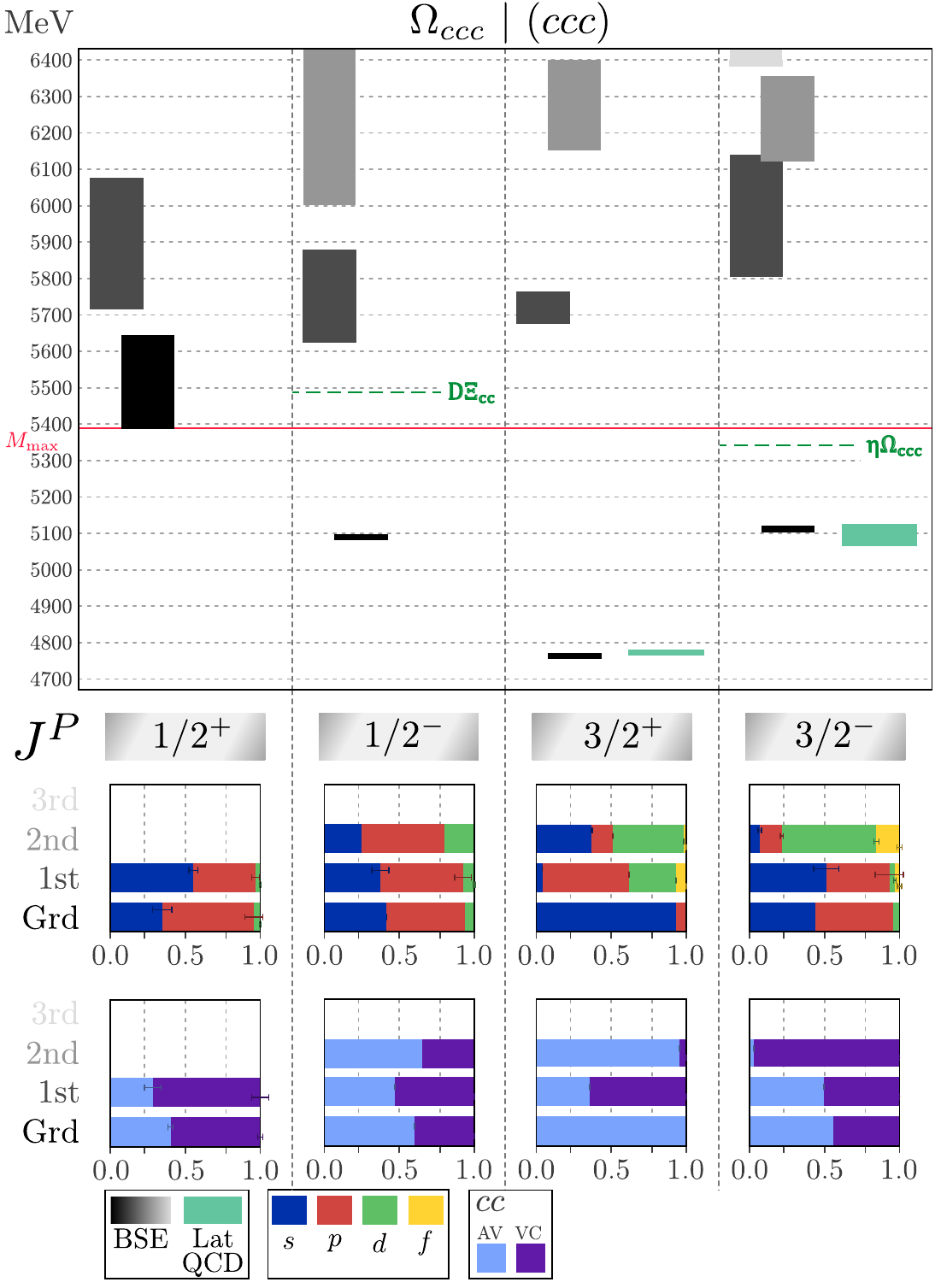}
		\caption{Results for the $\Omega_{ccc}$ ($ccc$) baryons.
                 The lattice results are from~\cite{Dhindsa:2024erk}.
                 The meson-baryon  thresholds in the negative-parity channels below 5500~MeV are shown by dashed green lines. 
                 }\label{fig: Omega_ccc results}
\end{figure}

    It is interesting that our calculated spectra shown in Figs.~\ref{fig: Omega results} 
    and~\ref{fig: Omega_ccc results} look rather similar to the $\Delta$ spectrum,
    with comparable splittings but a larger gap between the $3/2^+$ ground and first excited state.
    Like the $\Delta(1232)$, the $3/2^+$ ground states are  completely dominated by axialvector diquarks,
    and they are mainly $s$-wave, with a $p$-wave admixture that decreases with the quark mass 
    from about 14\% in the $\Delta$ to about 6\% in the $\Omega_{ccc}$. 
    Their masses are in good agreement with experiment for the $\Omega(1672)$  and lattice QCD~\cite{Dhindsa:2024erk} for the $\Omega_{ccc}$.
    The only relevant parameters in these cases are again $f_\pi$, which sets the scale, and the strange and charm current-quark masses
    which are set by the respective pseudoscalar and vector mesons.
    The remaining states in the $\Omega$ and $\Omega_{ccc}$ spectra are also sensitive to vector diquarks whose strength parameters $c_s$ and $c_c$ are fixed by the axialvector mesons.
    Thus, like for the nucleon and $\Delta$, no parameters are needed in the baryon sector.

    The negative-parity $1/2^-$ and $3/2^-$ states resemble their analogues in the $\Delta$ spectrum,
    except that the vector diquarks become increasingly important for heavy quarks and in some cases even dominant.
    When increasing the quark masses from light to strange and charm, 
    the $d$-wave dominated state in the $1/2^+$ channel moves up in the spectrum relative to the ground state in favor of states with $s$ and $p$ content.
    In the $3/2^+$ channel, the  $d$-wave dominated first excitation of the $\Delta$ appears to move further up
    in the $\Omega(3/2^+)$ channel, and for the $\Omega_{ccc}$ it mixes with the $s$-wave second excitation or even 
     disappears into the high-lying spectrum, thereby leaving a large gap relative to the ground state.    

    By comparison with the $\Delta$ spectrum one could then expect a similar experimental pattern of  states for the $\Omega$ and $\Omega_{ccc}$ spectra.
    Experimentally, the $\Omega(1672)$ ground state is the only PDG state with an established $J^P$ assignment.
    Four more $\Omega$ states are listed in the PDG with two- and three-star ratings, the  $\Omega(2012)$, $\Omega(2250)$, $\Omega(2380)$ and $\Omega(2470)$.
    For the latter three there is currently no strong consensus on their interpretation, although various propositions have been made~\cite{Wang:2018hmi,Liu:2019wdr,Hockley:2024aym,Luo:2025cqs,Li:2026wck}. 
    For this reason we display them in all four channels in Fig.~\ref{fig: Omega results}.
    In any case, one can see in the figure that all of them are in the  mass region where three-quark states from all four quantum numbers are expected to appear.
    
    Concerning the $\Omega(2012)$, its leading interpretation is $J^P = 3/2^-$, and
    the fact that its mass is close to the $\bar{K}\Xi(1530)$ threshold and it has a narrow width
    suggests coupled-channel dynamics~\cite{Hudspith:2024kzk,Xie:2024wbd,Han:2025gkp,Li:2026wck}.
    In addition, \mbox{BESIII} observed an $\Omega(2109)$ resonance with a significance of $4.1\sigma$~\cite{BESIII:2024eqk}, which 
    may be the corresponding $J^P = 1/2^-$ partner~\cite{Han:2025gkp} or vice versa.  
    Both are compatible with our calculation, which finds two states with $1/2^-$ and $3/2^-$
    in the $2000 \dots 2100$~MeV mass region. Similar results have been obtained in lattice QCD~\cite{Hockley:2024aym}.

    For the $\Omega_{ccc}$ no experimental states are known.
    Regarding thresholds, the $\Omega_{ccc}$ sector is comparatively clean due to its quark content and isospin; 
    the only two-body thresholds below $5.5$~GeV are those for $\eta\Omega_{ccc}$ and $D\Xi_{cc}$.
    Our lowest-lying $1/2^-$ and $3/2^-$ states appear around $5100$~MeV, which is very similar to recent lattice results~\cite{Dhindsa:2024erk}.
        We emphasize again that for the $\Omega_{ccc}$ no parameters are needed in the baryon sector,
    so this establishes an independent validation of our results.
    
    As a result, our mass splittings between the $3/2^-$ and $3/2^+$ states are
    about 440~MeV for the $\Delta$, 400~MeV for the $\Omega$ and 350~MeV for the $\Omega_{ccc}$,
    and similarly for the $1/2^-$ states.
    This reduction of about $20\%$  implies that the orbital excitation energy does not change dramatically when
    increasing the quark masses from light to strange and charm.
    This provides a useful benchmark for other strange and charmed baryons and suggests similar excitation patterns as for light baryons.
    For the nucleon the analogous splitting with the $1/2^-$ and $3/2^-$ states
    is about 550 \dots 580~MeV, so one could  expect comparable reductions for octet-like strange and charmed baryons.

    \textbf{Summary:} The $\Omega$ and $\Omega_{ccc}$ are $\Delta$-like baryons, which contain only axialvector and vector diquarks and cannot mix with other multiplets. 
    Their spectra resemble the $\Delta$, but with a larger gap above the $3/2^+$ ground state. 
    Also here no parameters are needed in the baryon sector, and 
    our low-lying $\Omega_{ccc}$ spectrum agrees with lattice results.
    The splitting between $3/2^-$ to $3/2^+$ ground states shrinks by only about $20\%$ 
    when replacing three light quarks by three charm quarks, which 
     suggests that the   charmed baryon spectra
    should be quite similar to those of light baryons.

	\subsection{Baryons with two different flavors}
	\label{sec:baryons-2diff}

   We now turn to baryons containing two different quark flavors: $n$ and $s$ ($\Sigma$, $\Lambda$, $\Xi$),
   $n$ and $c$ ($\Sigma_c$, $\Lambda_c$, $\Xi_{cc}$), or $s$ and $c$ ($\Omega_c$, $\Omega_{cc}$).
   These are experimentally much less well established compared to the light baryons, 
   and in several cases only very little is known~\cite{Cheng:2021qpd,Chen:2022asf,Crede:2024hur}. 

   There are several interesting new aspects for baryons with different flavors.
   One is flavor mixing: Because $SU(4)_F$ flavor symmetry is broken by the different quark masses,
   the $\bm{20}_S$, $\bm{20}_M$ and $\bm{4}_A$ flavor multiplets no longer correspond to conserved quantum numbers
   and can  mix. Because $SU(2)_F$ isospin is still approximately conserved,
   the $\Sigma$, $\Sigma_c$, $\Xi$, $\Xi_{cc}$, $\Omega_c$ and $\Omega_{cc}$
   are subject to  $\bm{20}_M$-$\bm{20}_S$ (`octet-decuplet') mixing and the
   $\Lambda$ and $\Lambda_c$ to \mbox{$\bm{20}_M$-$\bm{4}_A$} (`octet-singlet') mixing.
   As discussed in Sec.~\ref{sec:flavor}, the quark-diquark BSE cannot distinguish between these multiplets,
   so all our mass spectra show the mixed states. By deleting the appropriate diquarks from the equations one could still
   compute `pure decuplet' and `pure singlet' states, but a reduction to `pure octet'  is not possible.
   Calculating the mixing strength from the  overlap of the amplitudes is therefore not an option. Below we  introduce a different method to quantify the mixing effects.

	\begin{figure*}[t]
		\centering
		\includegraphics[width=\textwidth]{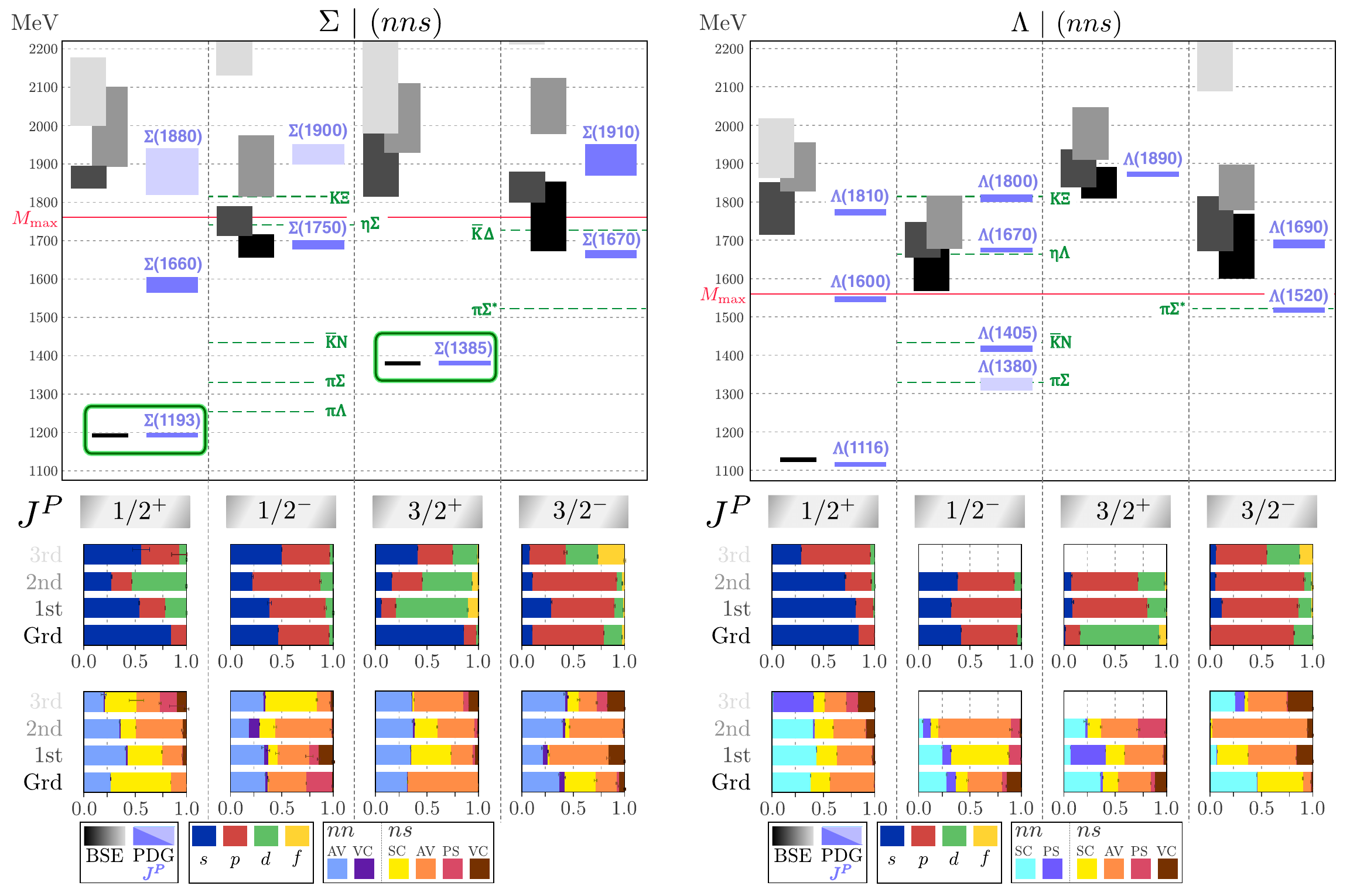}
		\caption{Results for the $\Sigma$ and $\Lambda$ ($nns$) baryons. 
        The dashed green lines are  the  meson-baryon thresholds below $1850$~MeV
        in the negative-parity channels.
        The $\Sigma$ and $\Sigma^\ast$ ground states shown in boxes are used to readjust the scalar and axialvector $ns$ diquark normalizations.}
        \label{fig: Sigma_Lambda results}
	\end{figure*}
   
   The second, related aspect is that baryons with different quarks also depend on different diquarks,
   both those with the same quark content ($nn$, $ss$, $cc$) and those with different flavors ($ns$, $nc$, $sc$).
   For example, the $\Sigma_c$ consists of $\{nn\}$, $[nc]$ and $\{nc\}$ diquarks and the $\Lambda_c$ of
   $[nn]$, $[nc]$ and $\{nc\}$ diquarks, so they differ by the symmetry of the light diquark.
   It is then an interesting question which of these diquarks dominate the structure
   of the baryon: Do the light quarks prefer to cluster into a light diquark, or is it more favorable for a light and heavy quark to cluster? 
   The  expectation from Fig.~\ref{fig: Sigma_c BSE matrix} is clear:
   Because the binding mechanism of the quark-diquark BSE is quark exchange, 
   the heavy-light diquarks should \textit{always} provide
   the dominant contributions, because the equation would simply not exist without them ---
   a static diquark that does not break up cannot exchange quarks.
   In the following we will see that this is indeed the case, i.e., 
   for practically all states the unequal-mass diquarks give the largest contributions.
   As we noted in the introduction, this is not in conflict with heavy-quark spin symmetry
   which does not imply light diquark clustering;
   that property relies on further dynamical assumptions which are usually explored in nonrelativistic quark models.

   As discussed in Sec.~\ref{sec:parameters}, we readjust the normalizations of the
   unequal-mass diquarks by certain baryon ground states; these are the ones encircled by boxes in the figures.
   The  $\Sigma(1/2^+)$ and $\Sigma(3/2^+)$ ground states are used to adjust the $ns$ diquark normalizations,  
    the $\Sigma_c(1/2^+)$ and $\Sigma_c(3/2^+)$ ground states are used for the $nc$ diquarks
   and the $\Omega_c(1/2^+)$ and $\Omega_c(3/2^+)$ for the $sc$ diquarks. All remaining states are then predictions.   
 
  $\bm{\Sigma}$ \textbf{spectrum}:
   We start with the $\Sigma$ baryons with quark content $nns$ shown in the left panel of Fig.~\ref{fig: Sigma_Lambda results}.
   They consist of $\{nn\}$ axialvector and vector, $[ns]$ scalar and pseudoscalar and $\{ns\}$ axialvector and vector diquarks.
   The diquark contributions in each state are shown in the bottom panels. One can see that
   the $ns$ diquarks  provide the dominant contributions in almost all cases:
   For several states the $\{ns\}$ axialvector diquark is the dominant one, but also the scalar, pseudoscalar and vector
   diquarks play a role.
   Averaged over all states, the $ns$ diquark contribution is $(65 \pm 7)\%$.
   The light $\{nn\}$ axialvector diquark usually provides the remaining contributions.

   The $\Sigma$ states are subject to octet-decuplet mixing, and the spectrum in Fig.~\ref{fig: Sigma_Lambda results} shows the mixed states.
   At a quick glance, however, the spectrum  looks almost like a superposition of 
   the $N$ and $\Delta$ spectra in Figs.~\ref{fig: N results}--\ref{fig: Delta results}.
   There are nucleon- and $\Delta$-like ground states, the $\Sigma(1193)$ and $\Sigma^\ast$ or $\Sigma(1385)$; 
   they should come with Roper-like excitations 
   like the $\Sigma(1660)$, which are overestimated in our calculation; 
   and the orbital excitations in the $1/2^-$ and $3/2^-$ channels resemble those for the $N$ and $\Delta$.
   
   The orbital angular momentum and diquark profiles provide further insight.
   The $\Sigma$ ground state in the $1/2^+$ channel is dominated by $s$ waves
   and has a similar admixture of scalar and axialvector diquarks as the nucleon. 
   The first and second $\Sigma(1/2^+)$ excitations
   are dominated by axialvector diquarks and feature $d$ waves, which is uncharacteristic for nucleon-like excitations 
   but matches the profile of the $\Delta(1910)$, so these states have a decuplet admixture.
   The third $\Sigma(1/2^+)$ excitation has pseudoscalar diquarks which cannot appear in the $\Delta$,
   but this profile resembles the second excited $N(1/2^+)$ state in the region of the $N(1710)$, so it is octet-like.
   Interestingly, the pure profile of the $N(1440)1/2^+$ Roper resonance is no longer visible 
   among the first few excitations.

	\begin{figure*}[!p]
		\centering
		\includegraphics[width=1\textwidth]{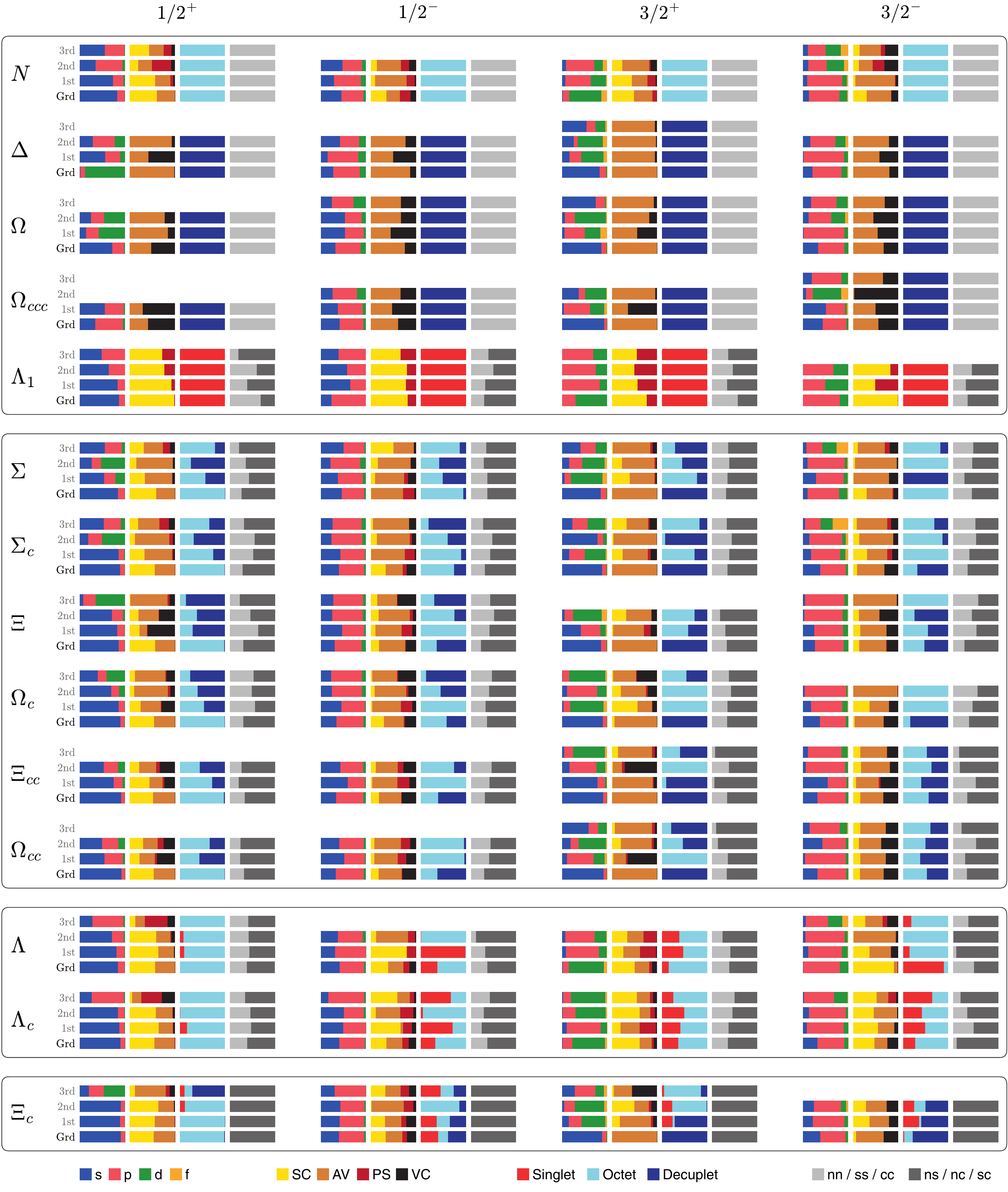}
		\caption{Summary table of all baryon profiles. The top box contains pure octet, decuplet(-like) and singlet states,
        the second box octet-decuplet mixtures, the third box octet-singlet mixtures, and the fourth box mixtures of everything.
        For each baryon and given $J^P$, the first column gives the orbital angular momentum contributions,
        the second column the diquark contributions, the third column the multiplet admixtures,
        and the fourth column the equal- and unequal-mass diquark weights.}\label{fig:mixing}
	\end{figure*}  
   
   The $\Sigma(1/2^-)$ ground state is dominated by axialvector diquarks with a large pseudoscalar component, and
   it is a mixture of $s$ and $p$ waves. This profile resembles the first $N(1/2^-)$ excitation in Fig.~\ref{fig: N results}.
   The first and second excitation have stronger $p$ waves and less pseudoscalar strength, which implies a decuplet admixture.
   In the $\Sigma(3/2^+)$ channel, the $\Sigma(1385)$ ground state is mostly $s$ wave and completely dominated by axialvector diquarks,
    like the $\Delta(1232)$, so it comes from the decuplet. Its first and second excitations are mostly axialvector and $d$-wave,
   but also with strong scalar diquark contributions, so they resemble octet-decuplet mixtures.
   In the $3/2^-$ channel, the ground state is essentially a copy of the $N(1520)$, its first excitation
   resembles the $\Delta(1700)$ and the second excitation the $N(1700)$.

   To systematically determine the octet and decuplet admixture in a given state, 
   it is  suggestive to consider the nucleon and $\Delta$ profiles as proxies.
   To this end, we  combine their diquark and orbital-angular-momentum weights into a vector $v_j$ for each state $j$.
   Each vector $v_j$ has eight entries, four for the diquark contributions (scalar, axialvector, pseudoscalar, vector) which sum to 1, 
   and four for the $s$, $p$, $d$ and $f$ contributions which also sum to~1.
   We then model the weight vector $w$ of a mixed state in a given $J^P$ channel as a mixture of all nucleon and $\Delta$ vectors in the same channel,
   \begin{equation}\label{f-mixture}
       w \approx \Big( \sum_j a_j v_j \Big)_{\bm{8}} + \Big( \sum_j a_j v_j \Big)_{\bm{10}}\,,
   \end{equation}
   with coefficients $a_j\ge0$. Because the entries of $w$ and each $v_j$  sum to~2, we have
   \begin{equation}
      \Big( \sum_j a_j \Big)_{\bm{8}} + \Big( \sum_j a_j \Big)_{\bm{10}} = a_{\bm{8}} + a_{\bm{10}} = 1\,.
   \end{equation}
   Writing Eq.~\eqref{f-mixture} as a matrix equation $w = V a$,  $V$ is not necessarily a square matrix 
   and even if it were,  it would be singular because its entries are linearly dependent. However, by minimizing $w-Va$
   we can determine the octet and decuplet fractions $a_{\bm{8}}$ and $a_{\bm{10}}$.

   The results are shown in Fig.~\ref{fig:mixing} for all baryons considered in this work.
   For each baryon with given $J^P$, the first column gives the orbital angular momentum contributions.
   The second column shows the cumulative scalar, axialvector, pseudscalar and vector diquark contributions
   summed over the quark flavors. The third column gives the singlet, octet and decuplet admixtures.
   The fourth column sums over the equal-mass ($nn$, $ss$ or $cc$) and unequal-mass ($ns$, $nc$ or $sc$) diquark weights.
   This creates a `fingerprint' of each state that contains its essential information.
   The octet-decuplet admixtures  for the $\Sigma$ baryons confirm our preceding analysis:
   The ground states for $\Sigma(1/2^\pm)$ are  pure octet and their excitations  are mixtures;
   the $\Sigma(3/2^+)$ ground state is pure decuplet and its excitations are mixtures;
   and the $\Sigma(3/2^-)$ states are octet-like except for one state which comes from the decuplet.

	\begin{figure*}[t]
		\centering
		\includegraphics[width=\textwidth]{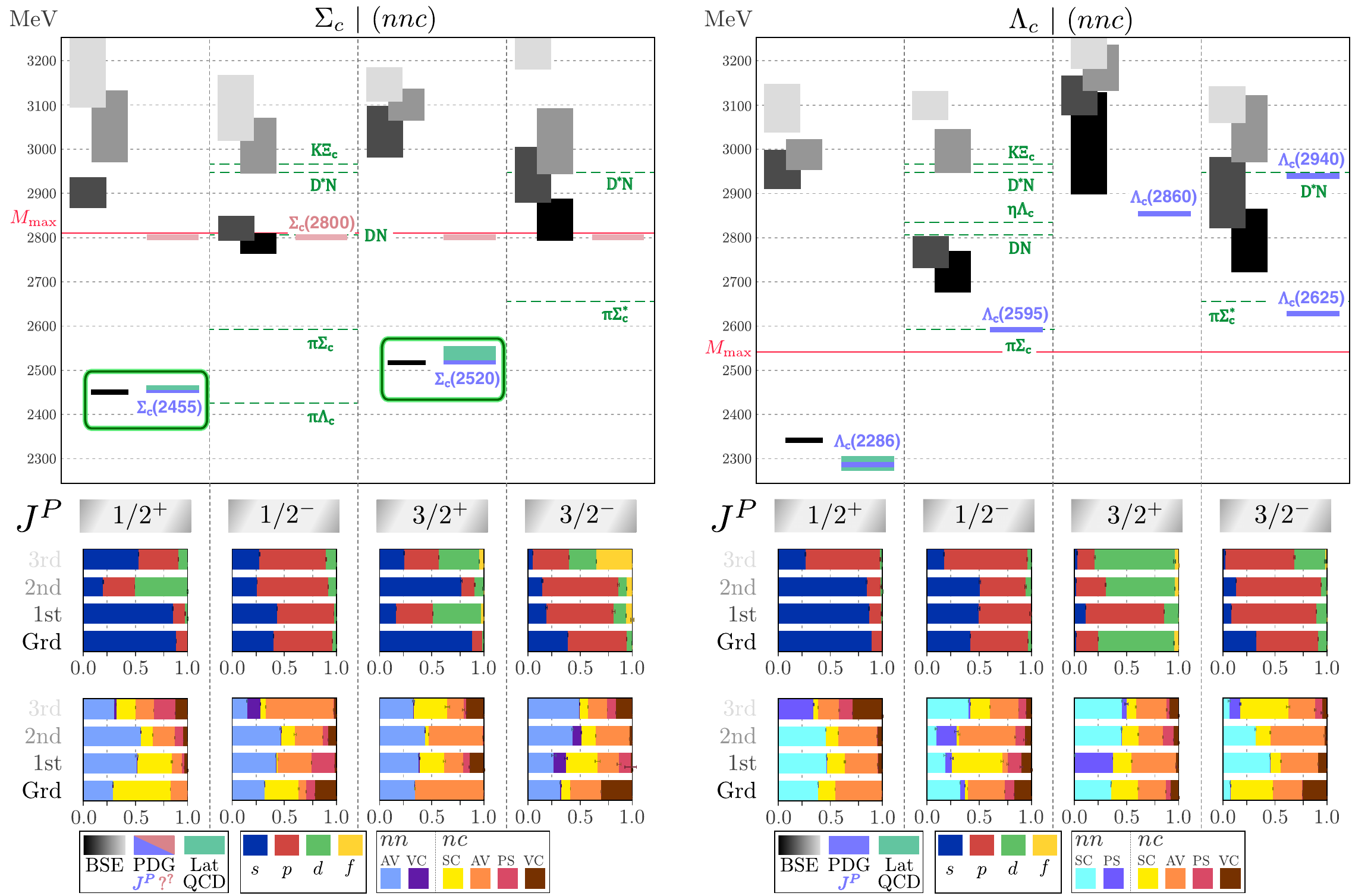}
		\caption{Results for the $\Sigma_c$ and $\Lambda_c$ ($nnc$) baryons.
        The lattice averages are from Refs.~\cite{Durr:2012dw,Briceno:2012wt,PACS-CS:2013vie,Padmanath:2013zfa,Brown:2014ena,Perez-Rubio:2015zqb,Chen:2017kxr,Alexandrou:2017xwd,Can:2019wts,Bahtiyar:2020uuj}. 
        The dashed green lines are  the  meson-baryon thresholds below $3000$~MeV
        in the negative-parity channels.
        The $\Sigma_c$ and $\Sigma_c^\ast$ ground states shown in boxes are used to readjust the scalar and axialvector $nc$ diquark normalizations.}
        \label{fig: Sigma_c_Lambda_c results}
	\end{figure*}

   $\bm{\Lambda}$ \textbf{spectrum}:   
   Also for the $\Lambda$ spectrum  in the right panel of Fig.~\ref{fig: Sigma_Lambda results} the unequal-mass $ns$ diquarks provide the dominant contributions,
   with $(69 \pm 15)\%$ averaged over all states.
   The $\Lambda$ states are subject to octet-singlet mixing, and our spectrum shows the mixed states.
   While in general there are no pure singlet states to compare with, 
   one can generate a   $\Lambda_1$ singlet spectrum artificially by switching off the $\{ns\}$ axialvector and vector diquark entries in the $\Lambda$ flavor matrix
   in Table~\ref{tab:flavor}, which leaves only the $[nn]$ and $[ns]$ scalar and pseudoscalar diquarks active.
   This yields again a full spectrum with orbital angular momentum and diquark weight vectors, 
   which we included in Fig.~\ref{fig:mixing} and Table~\ref{tab: Mass summary}.
   We use it together  with those of the nucleon states to determine the octet-singlet admixtures $a_{\bm{8}}$ and $a_{\bm{0}}$ like in Eq.~\eqref{f-mixture}.
   The resulting profiles for the mixed $\Lambda$ states are shown in the third block in Fig.~\ref{fig:mixing}.
   
   The $\Lambda(1/2^+)$ channel is populated by octet-like states. The $\Lambda$ ground state resembles the nucleon
   and is well reproduced in our calculation.
   The profiles of its excitations match those of the nucleon excitations, 
   except that the second and third excitations are swapped.
   We do not find a state in the vicinity of the $\Lambda(1600)$, which
    points  towards substantial coupled-channel dynamics. In corresponding studies 
   the most important channels are $\sigma \Lambda$, $\bar{K} N$ and $\pi \Sigma$,
   while for the analogous  $\Sigma(1660)$ these are $\sigma \Sigma$, $\pi\Lambda$, $\pi \Sigma$, $\bar{K} N$,
   $\pi \Lambda(1405)$ and others~\cite{Torres:2008qkx}.

   In the $\Lambda(1/2^-)$ channel, the lowest-lying PDG states correspond to the two-pole structure of the $\Lambda(1405)$ and $\Lambda(1380)$, 
   which are widely discussed as having dominant $\bar{K}N$ and $\pi\Sigma$ meson-baryon components~\cite{Oller:2000fj,Jido:2003cb,Hyodo:2011ur,Ikeda:2012au,Hall:2014uca,Hyodo:2020czb,Mai:2020ltx,Meissner:2020khl,Mai:2022eur,BaryonScatteringBaSc:2023zvt}.
   We do not find a state in this region but instead  three levels in the 1600--1800~MeV region.
   Fig.~\ref{fig:mixing} shows that two of those are octet-like and their profiles resemble those of the $N(1535)$ and $N(1650)$.
   The first excitation, on the other hand, is almost purely singlet as is also visible from its large scalar diquark component.
   This agrees with our singlet-only calculation, which returns a state with a mass around 1700~MeV and orbital and diquark profiles
   that are almost identical to the mixed state.
   Concerning the $\Lambda(1405)$ and its partner pole, our results therefore indicate that a five-quark admixture is necessary to describe both states.
   
   Similarly, the ground state in the $\Lambda(3/2^-)$ channel corresponding to the $\Lambda(1520)$ has a large scalar diquark component
   and is dominated by the singlet; the pure singlet state comes out around 1700~MeV, like in the $1/2^-$ case.
    The $\Lambda(1520)$ is also a prominent molecular candidate due to its proximity to the $\pi\Sigma(1385)$ threshold
   and its strong coupling to this channel in chiral unitary approaches~\cite{Kolomeitsev:2003kt,Sarkar:2004jh,Roca:2006sz,Aceti:2014wka}.
   Its remaining excitations are mainly octet-like.
   In the $\Lambda(3/2^+)$ channel, our ground state agrees with the $\Lambda(1890)$, and we find several further states nearby
   which are octet-singlet mixtures.

$\bm{\Sigma_c}$ \textbf{and} $\bm{\Lambda_c\!\!:}$  
Moving  on to  charmed baryons with a single charm quark and two light quarks,
the $\Sigma_c$ and $\Lambda_c$ spectra in Fig.~\ref{fig: Sigma_c_Lambda_c results} are similar to their hyperon partners in many respects.
The $\Sigma_c$ states are mixtures of octet and decuplet and the $\Lambda_c$ states mixtures of octet and singlet.
In Fig.~\ref{fig:mixing} one can see that these  admixtures are in fact very similar to $\Sigma$ and $\Lambda$.
In both cases the heavy-light $nc$ diquarks are dominant, with similar proportions as for $\Sigma$ and $\Lambda$: They contribute
$(60\pm 9)\%$ averaged over all $\Sigma_c$ states and $(65\pm 12)\%$ averaged over all $\Lambda_c$ states.
This implies that the consequences from exchanging the strange quark by a charm quark are rather modest,
and the light-quark spectra serve as useful expectations for the overall pattern of states.

In the $1/2^+$ channels, the $\Sigma_c(2455)$ and $\Lambda_c(2286)$ are the nucleon-like ground states.
Both have a similar admixture of scalar and axialvector diquarks and are mostly $s$ wave,
and the $p$-wave contributions are further diminished compared to their light- and strange-quark partners.
In the $3/2^+$ channel, the $\Sigma_c(2520)$ is the $\Delta$-like ground state, which is again mostly $s$ wave
and completely dominated by axialvector diquarks.
In addition, one can identify Roper-like excitations in the $\Sigma_c(1/2^+)$ and $\Lambda_c(1/2^+)$ channels.

Apart from the octet- and decuplet-like ground states, the PDG    lists
the $\Lambda_c(2595)1/2^-$, $\Lambda_c(2625)3/2^-$,
$\Lambda_c(2860)3/2^+$ and $\Lambda_c(2940)3/2^-$ (excluding one-star and higher-spin resonances),
and the $\Sigma_c(2800)$ whose $J^P$ is not established.
Coupled-channel dynamics is expected to be important
given that several  meson-baryon thresholds in the $1/2^-$ and $3/2^-$ channels are open.  
In addition, there can be an interplay 
between meson-baryon configurations with light mesons and a charmed baryon and also those with charmed mesons and light baryons.
The thresholds below 3~GeV are shown by the dashed green lines in Fig.~\ref{fig: Sigma_c_Lambda_c results}.
Especially striking is the proximity of the $\Lambda_c(2595)$ to the $\pi\Sigma_c$ threshold and, to a lesser extent 
the  proximity of the $\Lambda_c(2625)$ to $\pi\Sigma_c^\ast$.
These are the charmed analogues of the $\Lambda(1405)$ and $\Lambda(1520)$, and there is extensive literature
on their possible dynamical generation through coupled-channel interactions~\cite{Garcia-Recio:2008rjt,Romanets:2012hm,Liang:2014kra}.
Another molecular candidate is the $\Lambda_c(2940)$, which is close to $D^\ast N$.
The $\Sigma_c(2800)$ with undetermined quantum numbers  is close to the $DN$ threshold, which would suggest its quantum numbers to be $1/2^-$.

Our results for the $\Sigma_c$ and $\Lambda_c$ states with $J^P = 1/2^-$ and $3/2^-$ in Fig.~\ref{fig: Sigma_c_Lambda_c results}
are similar to those for  $\Sigma$ and $\Lambda$ in Fig.~\ref{fig: Sigma_Lambda results}.
We find three states in the vicinity of the $\Sigma_c(2800)$: two with $1/2^-$ which are more octet-like,
and one decuplet-like $3/2^-$ state as the analogue of the $\Delta(1700)$.
In the $\Lambda_c$ sector, the predominantly singlet-like state is again the $\Lambda_c(1/2^-)$ first excitation, 
while for the $\Lambda_c(3/2^-)$ states the mixing effects are stronger compared to the $\Lambda$ spectrum.

As discussed in Sec.~\ref{sec:parameters}, the heavy-light diquarks come with additional uncertainties
due to $SU(4)_F$ breaking and the need for extrapolations.
These are largely absorbed by readjusting the scalar $[nc]$ and axialvector $\{nc\}$ diquark normalizations
to match the $\Sigma_c(2455)1/2^+$ and $\Sigma_c(2520)3/2^+$ ground states, which are shown in boxes in Fig.~\ref{fig: Sigma_c_Lambda_c results}.
However, some remnants remain, as is visible in our $\Lambda_c(1/2^+)$ ground state,
which is too high by about 55~MeV.
If we had instead used the $\Lambda_c(1/2^+)$ to adjust the axialvector $\{nc\}$ diquark,
the masses in the $\Lambda_c$ spectrum would move down overall since most states have large $\{nc\}$ components,
and also the observed discrepancies for the $\Lambda_c(2595)1/2^-$ and $\Lambda_c(2625)3/2^-$ would shrink. 
The actual mismatches with experiment for the $\Lambda_c$ states would then be smaller than in the $\Lambda$ sector 
and reduce the necessity for coupled-channel interactions, although they also do not exclude them.

$\bm{\Xi}$ \textbf{and} $\bm{\Omega_c}:$ 
Moving on to the doubly-strange baryons $\Xi$ and $\Omega_c$, their flavor matrices in Table~\ref{tab:flavor}
are identical to $\Sigma$ and $\Sigma_c$, so the only differences in the calculation
come from the different quark content. We  expect again mixtures of octet- and decuplet-like states, 
and Fig.~\ref{fig:mixing} shows  that the `fingerprints' of these states are indeed strikingly similar 
across the spectrum. Also here the unequal-mass diquarks are dominant, with similar strengths
as before: $(62\pm 14)\%$ for $\Xi$ and $(59\pm 8)\%$ for $\Omega_c$ averaged over the whole spectrum.

\begin{figure}[t]
		\centering
		\includegraphics[width=\columnwidth]{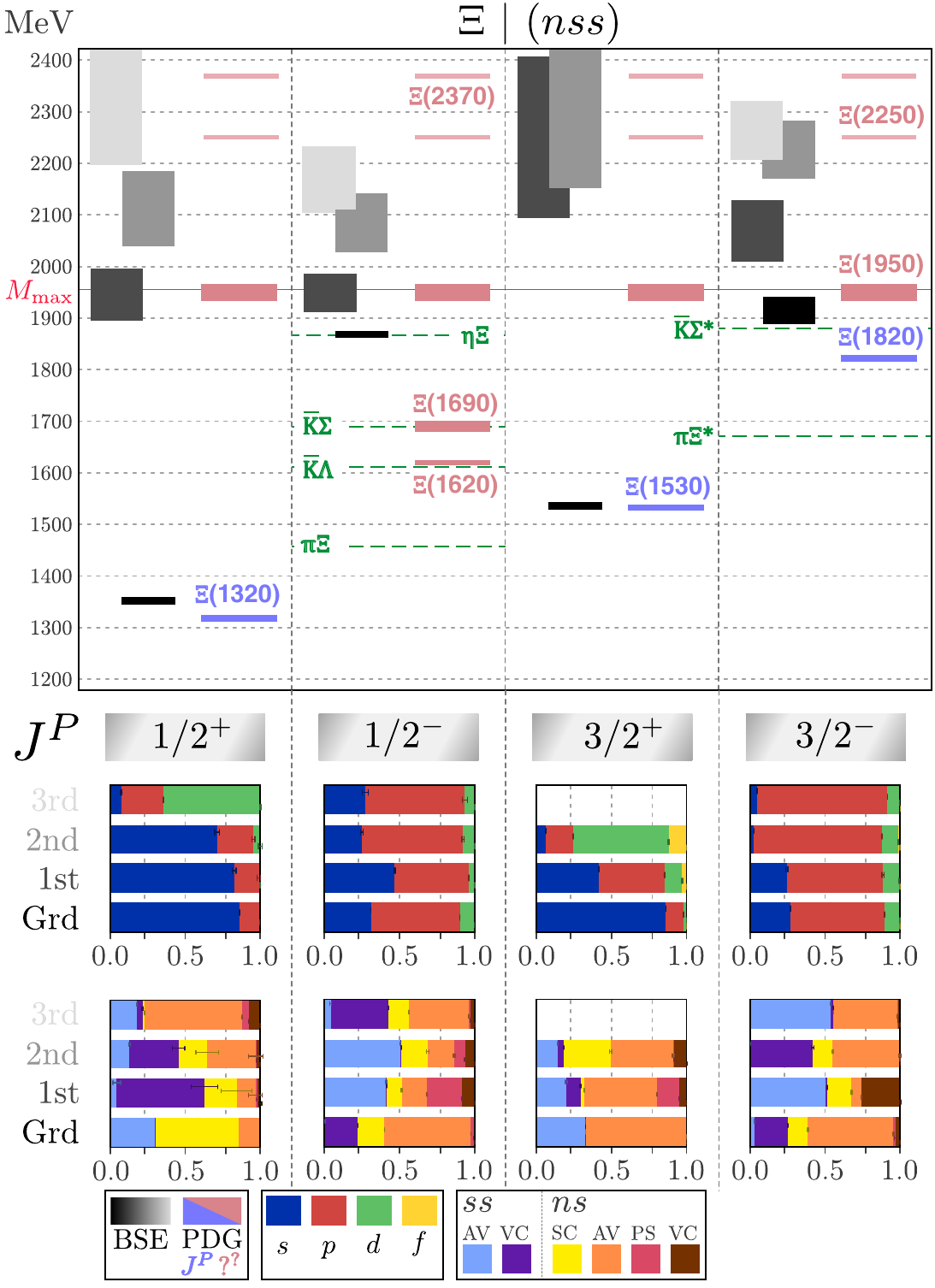}
		\caption{Results for the $\Xi$ ($nss$) baryons.
         Experimental states without established $J^P$ quantum numbers are assigned according to Ref.~\cite{Garcia-Recio:2003ejq}
         or shown in all channels.
         The meson-baryon  thresholds below 2000~MeV are shown by dashed green lines.
        }\label{fig: Xi results}
	\end{figure}

In the $\Xi$ spectrum in Fig.~\ref{fig: Xi results},
the $\Xi(1320)1/2^+$ and $\Sigma(1530)3/2^+$ are the nucleon and $\Delta$ analogues 
which are well reproduced in our calculation. Note that 
 the $ns$ diquark normalizations were fixed by the $\Sigma$ ground states,
so all $\Xi$ states are predictions. 
Among the higher-lying states, the quantum numbers of the $\Xi(1620)$ and $\Xi(1690)$ are not yet determined
but likely $J^P = 1/2^-$~\cite{Garcia-Recio:2003ejq,Crede:2024hur}. Their masses are unusually low compared to our results
and also compared to quark-model predictions, but since they are close to the $\bar{K}\Lambda$ and $\bar{K}\Sigma$ thresholds
and the $\Xi(1620)$ couples strongly to $\pi\Xi$,
they are  candidates for molecules~\cite{Ramos:2002xh,Feijoo:2023wua,Li:2023olv,Nishibuchi:2023acl}. 
The $\Xi(1820)3/2^-$ is somewhat below our $3/2^-$ ground state. 
The quantum numbers of the $\Xi(1950)$ and  higher-lying states are not yet resolved. %

\begin{figure}[t]
		\centering
		\includegraphics[width=\columnwidth]{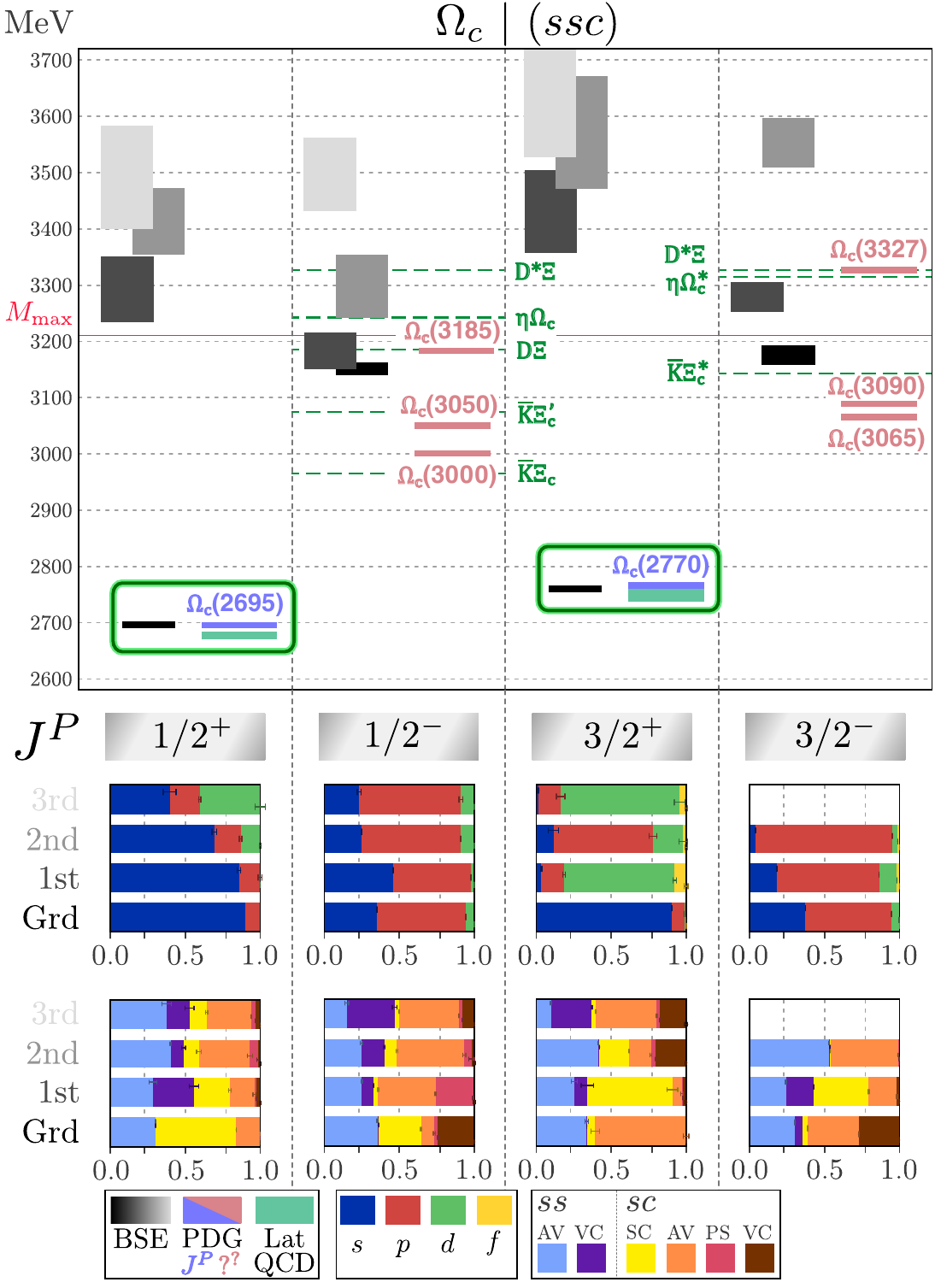}
		\caption{Results for  $\Omega_c$ ($ssc$) baryons. Lattice QCD averages are from~\cite{Briceno:2012wt,Durr:2012dw,PACS-CS:2013vie,Brown:2014ena,Perez-Rubio:2015zqb,Alexandrou:2017xwd,Chen:2017kxr,Bahtiyar:2020uuj}. The placement of states
        without $J^P$ assignment is based on the lattice mass ordering~\cite{Padmanath:2017lng}; the $\Omega_c(3120)$
        is not included as it would correspond to $5/2^-$.
        The meson-baryon  thresholds below 3350~MeV are shown by dashed green lines.
        The $\Omega_c$ and $\Omega_c^\ast$ ground states in the boxes are used to readjust the scalar and axialvector $sc$ diquark normalizations.}\label{fig: Omega_c results}
	\end{figure}

The $\Omega_c$ spectrum in Fig.~\ref{fig: Omega_c results} is also rather similar to those of $\Sigma$, $\Sigma_c$ and $\Xi$.
The $\Omega_c(2695)$ and $\Omega_c(2770)$ are the nucleon and $\Delta$-like ground states,
which we use to fix the $sc$ diquark normalizations.
So far seven new $\Omega_c$ states have been found by LHCb~\cite{LHCb:2023sxp} but their
quantum numbers have not yet been determined. We arranged them based on the lattice mass ordering 
in Ref.~\cite{Padmanath:2017lng}, 
which is also consistent with the seven-state counting of the $1p$ band in the quark model.
The $\Omega_c(3120)$ would then correspond to the $5/2^-$ state and is thus not visible in the plot.
However, different quantum number assignments have been proposed~\cite{Montana:2017kjw,Debastiani:2017ewu,LHCb:2021ptx,Zhang:2025gar}.

Our calculated mass pattern  is broadly consistent with this counting 
although the masses show discrepancies. Especially the two nearby levels in the $3/2^-$ channel 
seem difficult to accomplish, and the other octet- and decuplet-like channels generally also do not show such a property.
Concerning meson-baryon channels, the $\Omega_c$ spectrum features an interplay of $(ssc)(n\bar{n})$, 
$(nsc)(s\bar{n})$, $(nss)(c\bar{n})$ and other channels.
The $\Omega_c(3185)$ and $\Omega_c(3327)$ are interesting molecular candidates
because of their almost exact coincidence with the $D\Xi$ and $D^\ast \Xi$ thresholds, respectively~\cite{Xin:2023gkf}.
A molecular interpretation for the $\Omega_c(3050)$ and $\Omega_c(3090)$ with $J^P = 1/2^-$
and $\Omega_c(3120)$ but with $3/2^-$
has been suggested in Refs.~\cite{Montana:2017kjw,Debastiani:2017ewu}.

    	\begin{figure}[t]
		\centering
		\includegraphics[width=\columnwidth]{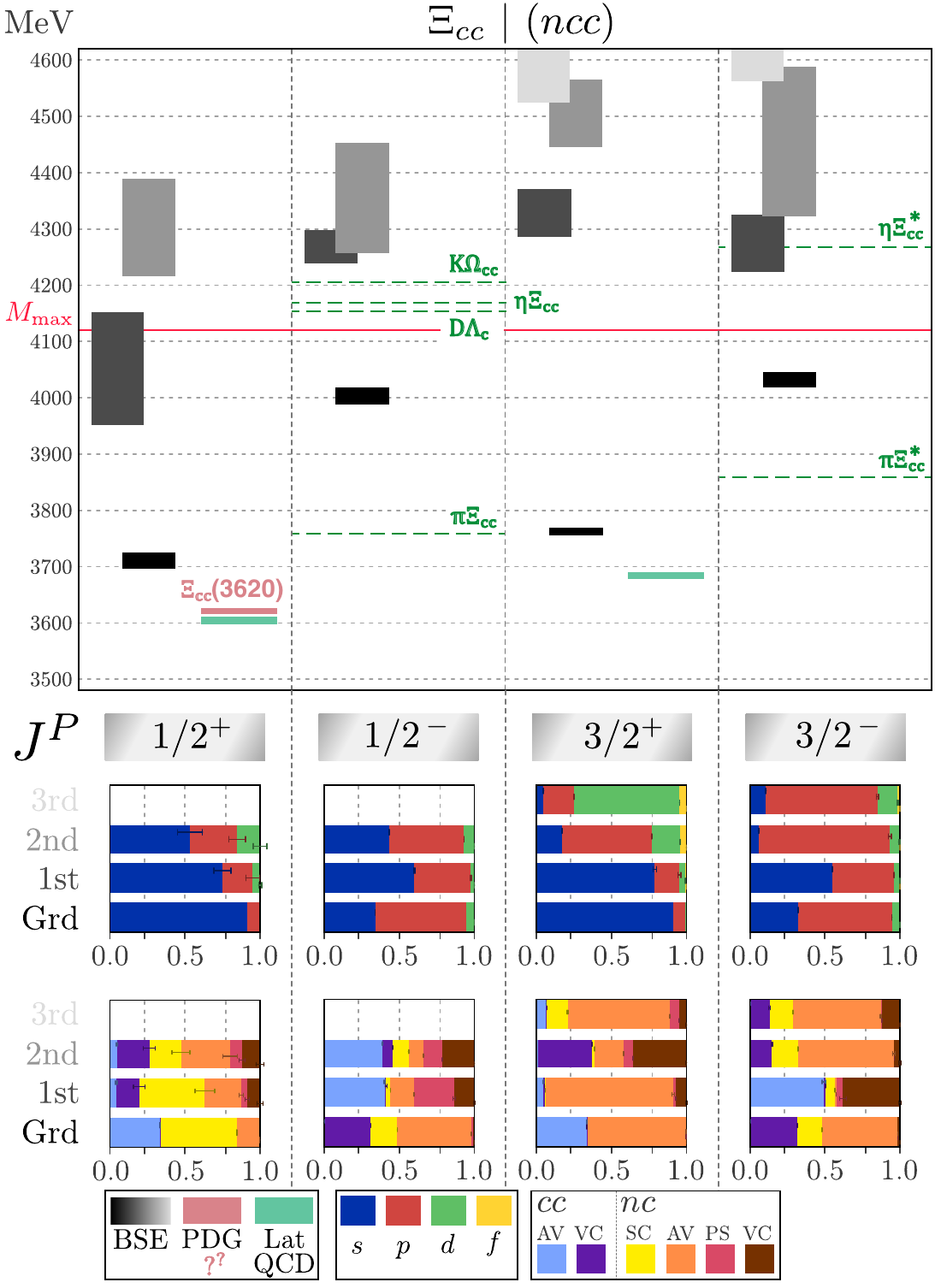}
		\caption{Results for  $\Xi_{cc}$ ($ncc$) baryons. Lattice averages are from Refs.~\cite{Briceno:2012wt,PACS-CS:2013vie,Brown:2014ena,Perez-Rubio:2015zqb,Alexandrou:2017xwd,Bahtiyar:2020uuj}.
         The meson-baryon  thresholds below 4280~MeV are shown by dashed green lines.}\label{fig: Xi_cc results}
	\end{figure}

	\begin{figure}[t]
		\centering
		\includegraphics[width=\columnwidth]{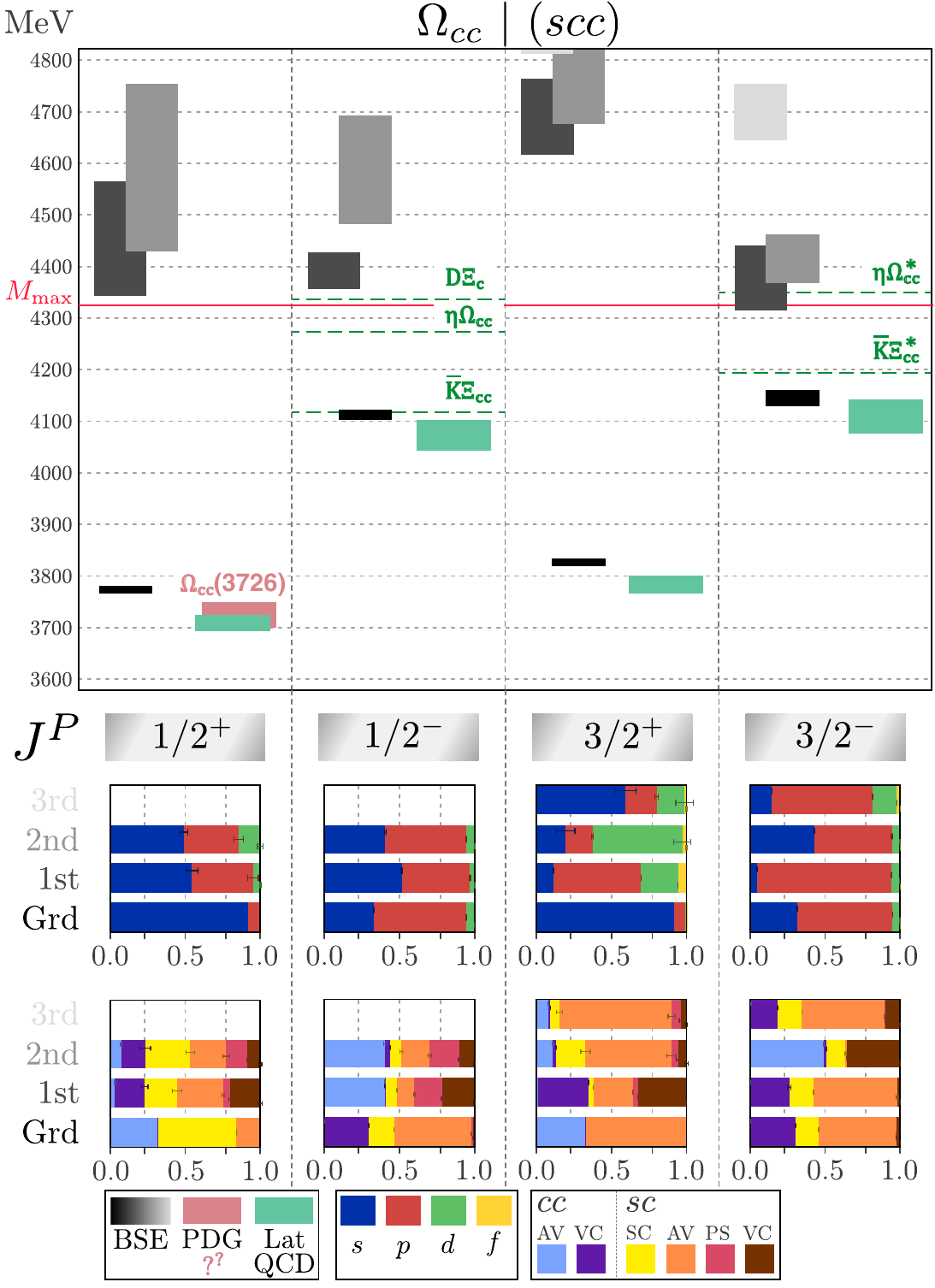}
		\caption{Results for  $\Omega_{cc}$ ($scc$) baryons. The experimental $1/2^+$ ground state mass is from~\cite{LHCb:2026lnj},
         and lattice results are from~\cite{Mathur:2018rwu}.
        The meson-baryon  thresholds below 4400~MeV are shown by dashed green lines.}\label{fig: Omega_cc results}
	\end{figure}

$\bm{\Xi_{cc}}$ \textbf{and} $\bm{\Omega_{cc}}:$ 
The doubly-charmed baryons shown in Figs.~\ref{fig: Xi_cc results} and~\ref{fig: Omega_cc results} are  experimentally  only poorly understood.  
The only measured states are the $\Xi_{cc}(3620)$ and the $\Omega_{cc}(3726)$, both of which were observed recently  by LHCb~\cite{LHCb:2017iph,LHCb:2026pxn,LHCb:2026lnj}.
Their quantum numbers are not yet determined but they are very likely the nucleon-like
ground states in the $1/2^+$ channel. 
Our results for the ground states are somewhat higher, but this is presumably a remnant mismatch
since the $nc$ and $sc$ diquark normalizations were fixed by other baryons.

The $\Xi_{cc}$ and $\Omega_{cc}$ spectra are again mixtures of octet- and decuplet-like states analogous to the $\Sigma$.
Their spectra look rather similar, and
their orbital angular momentum, diquark and mixing profiles in Fig.~\ref{fig:mixing} 
resemble the $\Sigma$, $\Sigma_c$, $\Xi$ and $\Omega_c$, except that the vector diquark contributions have become more prominent.
Interestingly, the heavy-light diquark contributions are even larger for the doubly-charmed baryons, 
namely $(72\pm 14)\%$ for $\Xi_{cc}$ and $(71\pm 12)\%$ for $\Omega_{cc}$.
This can  be  understood from the structure of the quark-diquark BSE,
which for doubly-charmed baryons is analogous to Fig.~\ref{fig: Sigma_c BSE matrix}
if one exchanges $n \leftrightarrow c$. The binding of the heavy-light $nc$ diquarks then proceeds
through a light quark exchange, while for the $cc$ diquark it requires the exchange of a charm quark which induces suppression.

In general, dynamically generated resonances are expected for both $\Xi_{cc}$ and $\Omega_{cc}$ baryons. 
For $\Xi_{cc}$ those can contain doubly-charmed baryons $(ncc)(n\bar n)$~\cite{Yan:2018zdt}
or singly-charmed baryons $(nnc)(c\bar{n})$~\cite{Dias:2018qhp}; the latter are the doubly-charmed analogues
of the hidden-charm pentaquarks. 
The $\Omega_{cc}$ is  interesting because its isospin $I=0$ and quark content
restrict the options for low-lying meson-baryon thresholds in the negative-parity channels. The lowest thresholds are $\bar K\,\Xi_{cc}$ in the $1/2^-$ channel and $\bar K\,\Xi_{cc}^*$ for $3/2^-$  (the $\Xi_{cc}^*$ is not measured, so we assumed a mass of $3700$~MeV). Molecular $\Omega_{cc}$ candidates are therefore plausible near these thresholds~\cite{Romanets:2012hm,Guo:2017vcf,Yan:2018zdt,Sheng:2024hkf}.

On the other hand, Fig.~\ref{fig: Omega_cc results} shows that the lowest $1/2^-$ and $3/2^-$ states in our calculation 
are compatible with the lattice results of  Ref.~\cite{Mathur:2018rwu}.
Given that our $\Xi_{cc}$ and $\Omega_{cc}$ spectra are predictions because the 
$nc$ and $sc$ diquark normalizations are determined by other baryons,
this provides an independent validation of our results.

    \textbf{Summary:} Baryons with two different flavors fall in two categories: 
    $\Sigma$-like baryons are octet--decuplet mixtures and $\Lambda$-like baryons octet--singlet mixtures. 
    Their spectra resemble superpositions of the $N$, $\Delta$ and singlet patterns, but with fewer states than a naive superposition would give. 
    Within each category, the orbital angular momentum and diquark profiles of these baryons are very similar.
    In almost all cases the unequal-mass diquarks dominate, with about $60 \dots 70\%$ averaged over all states. 
    Roper-like states, the $\Lambda(1405)$ region and the lowest negative-parity charmed states are overestimated, 
    which suggests meson--baryon admixtures.

	\begin{figure}[t]
		\centering
		\includegraphics[width=\columnwidth]{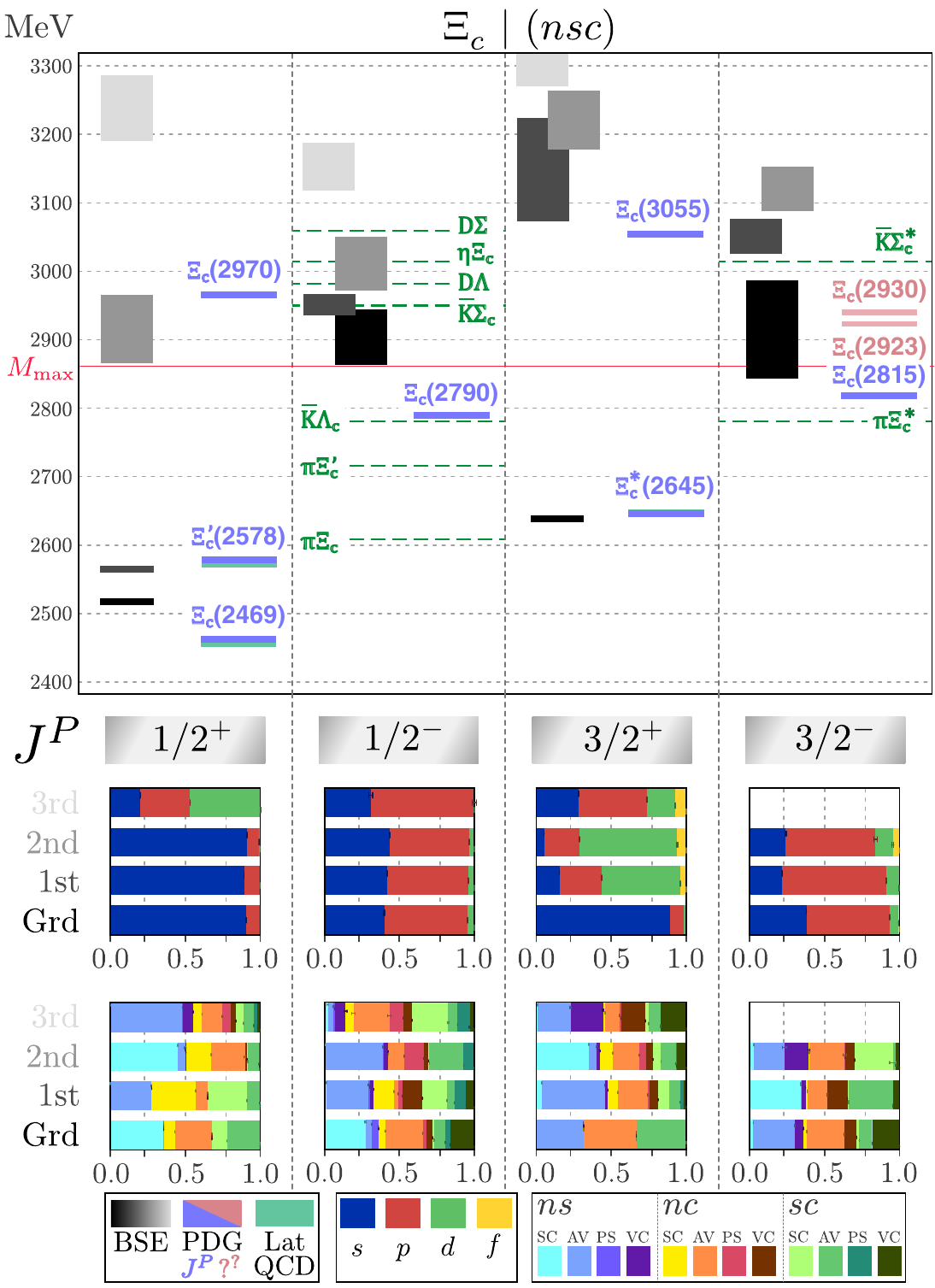}
		\caption{Results for $\Xi_c$ ($nsc$) baryons. Lattice averages are from~\cite{Briceno:2012wt,PACS-CS:2013vie,Brown:2014ena,Perez-Rubio:2015zqb,Alexandrou:2017xwd,Bahtiyar:2020uuj}.
        The $\Xi_c(3080)$ from the PDG with presumed quantum numbers $5/2^+$ is not included. 
        The dashed green lines are the meson-baryon  thresholds below 3100~MeV.}\label{fig: Xi_c results}
        \vspace{12mm}
	\end{figure}

	\subsection{Baryons with three different flavors}
	\label{subsec: Baryons with three unequal flavors}

The $\Xi_c$ baryons with quark content $nsc$ and isospin $I=1/2$ carry the richest structure of all baryons.
They have three different diquark configurations $(ns)c$, $(nc)s$ and $(sc)n$. 
Their flavor wave functions appear in all $SU(4)_F$ multiplets $\mathbf{20}_S$, $\mathbf{20}_M$, $\mathbf{20}_M$ and $\mathbf{4}_A$, 
but because isospin does not distinguish them all multiplets mix.  
One should thus expect a mixture of two nucleon-like spectra, a $\Delta$-like spectrum and a singlet spectrum.
The mixed $\Xi_c$ spectrum is shown in Fig.~\ref{fig: Xi_c results}. 
Because the $ns$, $nc$ and $sc$ diquark normalizations have been adjusted by other baryons,
all states are predictions.

The nucleon-like $1/2^+$ ground states are the $\Xi_c(2469)$ and $\Xi_c'(2578)$, 
where the former is the $\Lambda$-like state belonging to the $SU(3)_F$  $\bar{\mathbf{3}}$ which contains the $[ns]$ diquark,
and the latter is the $\Sigma$-like state in  the $\bar{\mathbf{6}}$ and contains the $\{ns\}$ diquark (see Fig.~\ref{fig:flavor}). 
However, because $SU(3)_F$ is broken these assignments are not exact.
In the bottom block for $\Xi_c$ in Fig.~\ref{fig:mixing} one can see that the lowest three states clearly
show nucleon-like characteristics, with two nucleon-like states and a Roper-like second excitation.
Fig.~\ref{fig: Xi_c results} shows that the mass patterns of these states are also well reproduced in our calculation.
The third excitation in the $\Xi_c(1/2^+)$ channel is $\Delta$-like.

In the $\Xi(3/2^+)$ sector, the $\Xi_c^\ast(2645)$ ground state  has a clear $\Delta$-like profile.
The same is true for  its first excitation; it has a large mass gap relative to the ground state
but this is compatible with the $\Xi_c(3055)$.
In Fig.~\ref{fig:mixing} one can  see
that the $\Xi(3/2^+)$ ground state is also $\Delta$-like, whereas  the remaining $\Xi(1/2^+)$ and $\Xi(3/2^+)$ states are typically
mixtures of singlet, octet and decuplet.

As discussed in Sec.~\ref{sec:flavor}, in principle we could calculate the `unmixed' states
by deleting the $\{ns\}$ diquark for the $\Xi_c$ and the $[ns]$ diquark for the $\Xi_c'$. 
Even then, however, it turns out that the $\Xi_c$ spectrum carries traces of the $\Xi_c'$
(two additional low-lying $1/2^+$ and $3/2^+$ excitations whose profiles match the nucleon and $\Delta$ in Fig.~\ref{fig:mixing}),
and the $\Xi_c'$ spectrum contains an additional low-lying nucleon-like excitation. 
Thus, even the `unmixed' spectra  carry  knowledge about their mixing partners.
We also tried to model the $\Xi_c$ profiles as mixtures of $\Sigma$ and $\Lambda$ (or $\Sigma_c$ and $\Lambda_c$), but the similarities
of the input profiles induce large uncertainties and prevent clear statements.

The quark content of $\Xi_c$ allows for many possible meson-baryon configurations and corresponding thresholds, especially in the $1/2^-$ channel.
One has flavor arrangements $(nsc)(n\bar{n})$, $(nnc)(s\bar{n})$, $(nns)(c\bar{n})$ and $(nnn)(c\bar{s})$, 
as well as configurations involving additional $s\bar{s}$.
Unlike in the $\Omega_c$ sector, however, there is no obvious group of established molecular candidates immediately
below a common threshold, although there are several experimental states in the 2900~MeV mass region with unresolved quantum numbers.

    \textbf{Summary:} The $\Xi_c$ baryons with three different flavors mix all four multiplets
    and thus produce a superposition of two nucleon-like spectra, a $\Delta$-like spectrum and a singlet spectrum.
    The three diquark flavors share the ground states about equally, so neither heavy quark acts as a spectator.



	\subsection{Final remarks}
	\label{subsec: Final remarks}

    To summarize our findings, we identify several main trends that are visible across all baryon spectra.
    
    The first observation is that the $SU(3)_F$ multiplet structure does indeed proliferate from light and strange to charmed baryons.
    $\Sigma$-like baryons ($\Sigma$, $\Sigma_c$, $\Xi$, $\Omega_c$, $\Xi_{cc}$ and $\Omega_{cc}$)  are octet-decuplet-like mixtures, and
    their spectra  essentially look like superpositions of those of the nucleon and $\Delta$ baryons.
    $\Lambda$-like baryons ($\Lambda$, $\Lambda_c$) are octet-singlet-like mixtures and resemble the nucleon,
    but with additional $1/2^-$ and $3/2^-$ states. 
    The $\Xi_c$ baryons are mixtures of everything and their spectrum resembles a mixture of 
    two nucleon-like spectra, a $\Delta$-like spectrum and further singlet states.

    Of course, one could have inferred this also from the  experimentally known states. 
    In the $1/2^+$ channels, Roper-like states are known for the nucleon, $\Sigma$, $\Lambda$ and $\Xi_c$,
    and their radial splittings with the nucleon-like ground states are all in the range 400 \dots 500~MeV.
    In the $1/2-$ and $3/2^-$ channels, the orbital splittings decrease from 570~MeV for the nucleon
    to roughly 300~MeV for the $\Xi_c$ states.
    For the decuplet-like states ($\Delta$, $\Omega$, $\Omega_{ccc}$), the  mass splitting between the $3/2^-$ and $3/2^+$ states
    decreases from 455~MeV for three light quarks to about 300~MeV for three charm quarks (the latter is our result, which is consistent with lattice results). Therefore, it is clear that the excitation patterns proliferate and the spectra for light and charmed quarks should be similar.
    
    This also implies that many states remain to be discovered in experiment.
    On the other hand, our results show that the mixed spectra are not \textit{truly} superpositions. For example,
    in the $\Sigma(1/2^-)$ channel we do not find five states in the 1700 \dots 2000~MeV mass region, as one could expect
    from superimposing three nucleon and two $\Delta$ states, but still only three. 
    Instead, these states  show both nucleon- and $\Delta$-like characteristics, as can be seen in Fig.~\ref{fig:mixing},
    so they are clearly mixtures. The same observation holds for other quantum numbers.
    The perhaps cleanest systems are the doubly-charmed baryons in Figs.~\ref{fig: Xi_cc results} and~\ref{fig: Omega_cc results}: In both $1/2^-$
    and $3/2^-$ channels we  find only three states up to about 4500~MeV, and for the $\Omega_{cc}$
    the lowest ones also agree with lattice calculations. Therefore, the number of states 
    in the low mass region usually does \textit{not} increase with the mixing.

    Going back to Fig.~\ref{fig:mixing}, one can furthermore see   that the `fingerprints' of baryons belonging to the same mixing class
    are very similar. In fact, they are  so similar that it is even difficult to make out distinguishing features. For the $\Sigma$-like baryons,
    which are octet-decuplet-like mixtures:
    
    (i) The $1/2^+$ ground states are  copies of the nucleon, with the same
    orbital-angular momentum profile (mostly $s$ wave) and  diquark content (scalar and axialvector).

    (ii) The $3/2^+$ ground states are copies of the $\Delta(1232)$, with the same orbital-angular momentum content (mostly $s$ wave) 
    and only  axialvector diquarks.
    
    (iii) The orbital excitations ($1/2^-$ and $3/2^-$) are mostly $p$ wave, like in the quark model,
    but with $s$- and $d$-wave admixtures. They are dominated by axialvector diquarks.
   In the $1/2^-$ channel there is always a low-lying state with a sizeable pseudoscalar-diquark contribution.

    (iv) The $3/2^+$ excitations are mixtures of $p$ and $d$ waves (in the quark model they would be purely $d$-wave) and dominated
    by axialvector diquarks. The vector diquarks become more important for doubly-charmed baryons.

    (v) The $1/2^+$ excitations are mixtures of $s$, $p$ and $d$  and mixtures of scalar and axialvector diquarks.

    The $\Lambda$-like states have similar features, except there is no $\Delta$-like $3/2^+$ ground state,
    the scalar diquarks are more important than the axialvector diquarks, and in the $1/2^-$ and $3/2^-$ channels
    there are additional states with a large singlet admixture.

    Concerning the question of missing multiquark admixtures, this is clearly more difficult to judge since
    not every discrepancy with experiment automatically has a physical meaning.
    There are uncertainties from the extrapolations, and in some cases even the ground states do not match,
    which is most likely due to the problems with the unequal-mass diquarks. 
    Discrepancies up to about 100~MeV may thus not be overly significant.
    However, there are several trends that proliferate throughout the spectra 
    and point towards  five-quark candidates: 

    (i) The Roper-like states in the octet $1/2^+$ channels usually come out too high in our calculations.
    This is visible in the nucleon, $\Sigma$ and $\Lambda$ spectra (but not for the $\Xi_c$), where corresponding experimental states are known.
    Fig.~\ref{fig:mixing} also shows that for the $\Sigma$-like states, the profile of the Roper is usually diluted by the decuplet admixture,
    while for $\Lambda$-like states the profile survives.
    
    (ii) For the Roper-like states in the $3/2^+$ decuplet-like channels, the situation might be similar but is less clear, 
    because with the exception of the $\Delta(1600)$ and $\Xi_c(3055)$ there are no experimental candidates to compare with.
    For the octet-singlet mixtures ($\Lambda$, $\Lambda_c$), our lowest $3/2^+$ states are compatible with experiment,
    but those are also not Roper-like but the analogues of the $N(1720)$, and they also share the same profile.
    
    (iii) In the $1/2^-$ channels there are many meson-baryon thresholds, which makes mixing with five-quark states favorable.
    The most prominent example is the $\Lambda(1405)$, where our lowest $1/2^-$ state is almost 300~MeV above the lower pole
    and 200~MeV about the higher pole. For the $\Lambda_c(2595)$ the discrepancy is smaller.
    Also for $\Xi$ and $\Omega_c$ there are similar candidates for dynamically generated states, so this feature is not limited to singlet-like states. 
    
    (iv) For the $3/2^-$ states, the situation is less clear. The larger deviations appear for $\Lambda$ and $\Lambda_c$ and smaller ones for $\Sigma$, $\Xi$ and $\Xi_c$,
    but they are not overly significant.
    
    Another observation concerns the diquark content. Fig.~\ref{fig:mixing} shows that for almost all states which contain
    two identical quarks, the unequal-mass diquark is the dominant one. This pattern is the same for $nns$, $nnc$, $nss$, $ssc$, $ncc$ and $scc$
     baryons. In fact, for the doubly-charmed $\Xi_{cc}$ and $\Omega_{cc}$, the heavy-light diquark contribution is even larger.
      Although this may seem counterintuitive in view of heavy-quark spin and heavy-quark-diquark symmetry,
     we note again that there is no conflict because those symmetries do not imply that the $nn$ or $cc$ diquark contributions are dominant.
     While a heavy $QQ$ diquark should be spatially compact, it must still exchange quarks because otherwise it cannot bind a baryon.

     In a similar context, Fig.~\ref{fig:mixing}  shows that the orbital angular momentum contributions do not substantially change
     when one, two or all three quarks are charmed, i.e., these baryons do not become nonrelativistic. 
     For the $s$-wave dominated ground states in the $1/2^+$ and $3/2^+$ channels, we do observe a slight increase of the $s$-wave content.
     For example, the $p$-wave admixture  decreases  from about 14\% in the $\Delta$ to about 6\% in the $\Omega_{ccc}$. 
     However, the $p$-wave dominated $1/2^-$ and $3/2^-$ states do not become purely $p$-wave, and the $3/2^+$ states do not become purely $d$-wave.
     In fact, there is not much of a visible change at all.
     For singly- and doubly-charmed baryons this is not unexpected because as long as light quarks are involved, the system is still relativistic.
     However, even for the $\Omega_{ccc}$ there is no clear trend for  a homogenization:
     compared to $\Delta$ and $\Omega$, the $p$ waves have slightly increased in the $1/2^-$ states
     and the $d$ waves in the $3/2^+$ states,
     but the mixing is still substantial and in the $1/2^+$ and $3/2^-$ channels there is no obvious trend at all.
     Therefore, we conclude that charmed baryons are still relativistic, and in fact almost as relativistic as  light baryons. 
     Overall, our results suggest that charmed baryons are not substantially different from light baryons.


	\section{Conclusions and outlook}
	\label{sec: Conclusions}

    In this work we calculated the baryon ground and excitation spectrum for all baryons made of light ($n$), strange ($s$) and charm ($c$) quarks
    and for quantum numbers $J^P=\{1/2^+,1/2^-,3/2^+,3/2^-\}$. We employed the quark-diquark approach, which is derived from
    the three-quark Faddeev equation, and included scalar, axialvector, pseudoscalar and vector diquarks.
    All quark and diquark ingredients are calculated consistently using a rainbow-ladder truncation for the quark-quark interaction,
    together with the corresponding mesons.
    For scalar and axialvector mesons we decreased the interaction strength to simulate effects beyond rainbow-ladder,
    which simultaneously affects the pseudoscalar and vector diquarks and thereby the orbital excitations in the baryon spectrum.
    Moreover, we employed a spectral reconstruction to eliminate complex conjugate eigenvalues.
    Due to technical limitations, we readjusted the $ns$, $nc$ and $sc$ scalar and axialvector diquark normalizations to the 
    $\Sigma$, $\Sigma^\ast$, $\Sigma_c$, $\Sigma_c^\ast$, $\Omega_c$ and $\Omega_c^\ast$ ground states. 
    All other baryons are predictions, and no further parameters are needed in the baryon sector.
    
    The same approach was previously shown to work well for the light baryon spectrum, where it induces
    a one-to-one correspondence with the experimentally known nucleon and $\Delta$ states~\cite{Eichmann:2016hgl,Eichmann:2016yit}.
    Based on this benchmark, in the present work we  extended the approach to strange and charm baryons.
    In addition to their spectra, we calculated the orbital angular momentum distributions and diquark profiles for over 200 baryons.
    
    Our results show several interesting features. 
    Our main observation is that the $SU(3)_F$ multiplet structure proliferates to charmed baryons.
    There are five groups of baryons with common features. In $SU(3)_F$ language these are
    the pure octet states (nucleons), pure decuplet- or $\Delta$-like states ($\Delta$, $\Omega$, $\Omega_{ccc}$), 
    octet-decuplet-like mixtures or $\Sigma$-like states ($\Sigma$, $\Sigma_c$, $\Xi$, $\Omega_c$, $\Xi_{cc}$ and $\Omega_{cc}$), 
    octet-singlet-like mixtures or $\Lambda$-like states ($\Lambda$, $\Lambda_c$),
    and mixtures of everything ($\Xi_c$). The members within each group show very similar features: 
    similar excitation patterns, ground and excited states with similar orbital-angular momentum profiles, and similar diquark content.
    In fact, the similarities are so striking that it is even difficult to identify distinguishing features 
    even if the light quarks are replaced by strange and charm quarks.
    
    For example, the orbital angular momentum profiles do not change substantially if light or strange quarks are replaced by charm quarks.
    Baryons are mixtures of different rest-frame orbital angular momenta, and we find that the mixing is substantial.
    Nonrelativistically, one would expect the $1/2^+$ and $3/2^+$ ground states to be $s$ waves, the first orbital excitations are  $p$ waves, 
    the second orbital excitations $d$ waves etc. However, we do not observe such a homogenization when going to the charm sector.
    Singly and doubly charmed baryons are still relativistic because they involve light quarks, 
    but even for the $\Omega_{ccc}$ the overall mixing patterns remain intact and there are only slight trends towards
    the nonrelativistic expectations. Therefore, we conclude that charmed baryons are not substantially different from light baryons.
    
    Regarding the diquark contributions, we find that for all baryons containing two different quark flavors
    ($nns$, $nnc$, $nss$, $ssc$, $ncc$, $scc$) the unequal-mass diquarks are dominant. 
    Averaged over all states, they contribute $65\%$ to the norm, whereas the equal-mass diquarks provide the rest.
    This may just reflect the combinatorics of unequal-mass diquarks counting twice in the three-body amplitude,
    e.g., $\Psi_{nnc} = \Psi_{(nn)c} + \Psi_{(nc)n} + \Psi_{(cn)n}$, 
    although the dynamics can change this in the presence of heavy quarks 
    (and these ratios can also be quite different for individual baryons).
    In any case, our results refute the popular picture where a singly-charmed baryon is made of a charmed quark and a light diquark,
    or a doubly-charmed baryon consists of a light quark and a $cc$ diquark.
    If only such configurations where kept in the quark-diquark equations, these would fall apart
    because a static diquark that does not break up cannot exchange quarks.
    
    All these trends are also reflected in the excitation patterns. The $\Delta$-like baryons are similar ro the $\Delta$ spectrum,
    the $\Sigma$-like baryons resemble a superposition of nucleon and $\Delta$ spectra, and the $\Lambda$-like baryons
    resemble the nucleon spectrum  with additional singlet admixtures in the $1/2^-$ and $3/2^-$ channels.
    The $\Xi_c$ spectrum behaves like a superposition of two nucleon spectra, the $\Delta$ spectrum, and the singlet states.
    However, this does usually not lead to a multiplicity of states like in the quark model: 
    Except for some cases, the counting of states is similar to the individual spectra, but the corresponding states
    display a mixing behavior.
    
    Overall, we find a reasonable agreement with experiment and lattice results where corresponding results are available.
    In some channels there are large deviations, which also proliferate throughout the spectra:
     The Roper-like states come out too high across the spectrum, as does the singlet-like state in the $\Lambda(1/2^-)$ channel
     and a few other states. This suggests that meson-baryon dynamics is essential and one should expect a mixing
     of such states with five-quark components.

     As for the next steps, it will be interesting to extend our calculations to the bottom sector,
     which should provide a cleaner picture of the transition from
     relativistic to nonrelativistic dynamics and the  dominant diquark components for heavy quarks.
     Baryon form factors and decays can be computed in the same setup to provide further insight into the nature of these states.
     On a technical level, it would be advantageous to implement contour deformations,
     which would allow for direct calculations of higher-lying baryons without extrapolations.
     Finally, it is desirable to include five-quark components in the calculations
     to describe the interplay between three-quark dynamics and meson-baryon interactions.
     In summary, since our calculations are based on a $q\bar{q}$ interaction fixed in the meson sector and avoid further approximations,
     they constitute a significant step towards a systematic description of the baryon spectrum.

	\section*{Acknowledgments}

    We are grateful to Eduardo Ferreira, Christian Fischer and Joshua Hoffer for discussions
    and work on related projects.
    This work was supported by the Portuguese Science Foundation FCT under contracts CERN/FIS-PAR/0023/2021 and LA/P/0016/2020, and under the scholarship 2022.11694.BD, and by the Austrian Science Fund FWF under grant numbers 10.55776/DOC3389025 and 10.55776/PAT2089624.
    This work contributes to the aims of the USDOE ExoHad Topical Collaboration, contract DE-SC0023598.

    \pagebreak
	\appendix

		\section{Euclidean conventions}
	\label{appendix: Euclidean metric}

    We use Euclidean conventions 
    throughout this work, see Appendix A in Ref.~\cite{Eichmann:2016yit} for details.
    Euclidean four-vectors and $\gamma$-matrices are related to their Minkowski counterparts, denoted by subscript $M$, by
    \begin{equation}
       a^\mu = \left( \vect{a}_M \atop ia^0_M \right), \quad
       \gamma^\mu = \left( -i \vect{\gamma}_M \atop \gamma^0_M\right), \quad 
       \gamma^5 = \gamma^5_M\,.
    \end{equation}
    This entails $a \cdot b = -a_M\cdot b_M$ and $a^2 = -a_M^2$,
    such that a vector is spacelike if $a^2 > 0$ and timelike if $a^2 < 0$.
    Because the metric tensor $\delta^{\mu\nu}$ is positive, the distinction between upper and lower components disappears. 
    The $\gamma$ matrices are hermitian and satisfy $\{\gamma^\mu, \gamma^\nu\} = 2\delta^{\mu\nu}$, $\slashed{a} = a \cdot \gamma = i\slashed{a}_M$ and $\gamma^5 = -\gamma^1 \gamma^2 \gamma^3 \gamma^4$.
    In the standard representation, they read
    \begin{equation}\label{eq: Gamma matrices in Euclidean metric}
    \gamma^k = \begin{pmatrix}
    0 & - i \tau_k\\ i \tau_k & 0\end{pmatrix}, \;\; 
    \gamma^4 = \begin{pmatrix}
    \mathds{1} & 0 \\ 0 & -\mathds{1}\end{pmatrix}, \;\; 
    \gamma^5 = \begin{pmatrix}
    0 & \mathds{1} \\ \mathds{1} & 0
    \end{pmatrix},
    \end{equation}    
    where $\tau_k$ are the Pauli matrices. The generators of the Clifford algebra are given by $\sigma^{\mu\nu} = -\frac{i}{2}[\gamma^\mu,\gamma^\nu]$.
    The charge-conjugation matrix is defined as $C = \gamma^4 \gamma^2$ and satisfies
    $C^{\dagger} = C^T = C^{-1} = -C$, $C (\gamma^{\mu})^T C^T = -\gamma^{\mu}$ and $C (\gamma^5)^T C^T = \gamma^5$.
    
    Four-momenta are  conveniently expressed through hyperspherical coordinates,
    \begin{equation}\label{four-vector}
       p^\mu = \sqrt{p^2} \left( \begin{array}{l} \sqrt{1-z^2} \,\sqrt{1-y^2} \,\sin\phi \\ \sqrt{1-z^2} \,\sqrt{1-y^2} \,\cos\phi \\ \sqrt{1-z^2}\,y \\ z \end{array}\right),
    \end{equation}
    and a four-momentum integration reads
    \begin{equation}
    \begin{split}
        \int_p = \int \!\! \frac{d^4p}{(2\pi)^4} &= \frac{1}{(2\pi)^4} \,\frac{1}{2} \int_0^\infty dp^2 p^2 \\
               & \times \int_{-1}^1 dz \sqrt{1-z^2} \int_{-1}^1 dy \int_0^{2\pi} d\phi\,.
    \end{split}
    \end{equation}
    
    An onshell momentum satisfies $p^2 = -M^2$, where $M$ is the mass of the onshell particle.
    Therefore, its four-vector necessarily has complex entries, e.g. for~\eqref{four-vector} in the rest frame: $p^\mu = iM \,(0,0,0,1)$.
   This is why the ingredients of a BSE are usually tested at complex momenta.


	\section{Quark and diquark ingredients}
	\label{appendix: Diquark BSE}

    The solution of the quark-diquark BSE, Eq.~\eqref{qdq-bse}, relies on the quark propagators for different quark flavors, 
    the diquark Bethe-Salpeter amplitudes and the diquark propagators
    as inputs. We solve them consistently in a rainbow-ladder truncation as outlined in Refs.~\cite{Eichmann:2009zx,Eichmann:2016yit}.
    In this appendix we  provide more details on these calculations.

	\subsection{Quark DSE and diquark BSE} \label{sec:q+dq}
    
    The basic quantity appearing in all equations is the dressed quark propagator
	\begin{equation}\label{qprop}
		S(p) =  \frac{1}{A(p^2)} \frac{ -i\slashed{p} + M(p^2) }{ p^2 + M^2(p^2) }\,.
	\end{equation}
    It satisfies the quark DSE
    \begin{equation}\label{quark-dse}
    \begin{split}
      S^{-1}(p) &= Z_2 \,(i\slashed{p} + Z_m m_q) \\
                &- Z_{1f} g^2 C_F \int_q i\gamma^\mu S(q) \Gamma^\nu_{\text{qg}}(q,p) D^{\mu\nu}(k)\,,
    \end{split}
    \end{equation}
    which is an exact equation.
    The first term on the r.h.s. is the tree-level quark propagator, where the current-quark mass $m_q$ for light, strange or charm quarks
    enters as an input; their values are listed in Table~\ref{tab:mesons-diquarks}. $D^{\mu\nu}(k)$ is the dressed gluon propagator
    with gluon momentum $k=q-p$, $\Gamma^\nu_{\text{qg}}(q,p)$ is the dressed quark-gluon vertex, $C_F = 4/3$ is the color factor,
    and $Z_2$, $Z_m$ and $Z_{1f}$ are renormalization constants which are determined by setting appropriate renormalization conditions. 
    Thus, if the gluon propagator and quark-gluon vertex are known,
    one can solve the quark DSE for each current-quark mass $m_q$ to obtain the quark dressing functions $A(p^2)$ and $M(p^2)$, 
    the latter of which is the quark mass function.

The diquark Bethe-Salpeter amplitudes are obtained by solving the diquark BSEs
\begin{equation}\label{bse-diquark}
           \begin{split}
            &\mathbf\Gamma_{\alpha\beta}^{(\mu)}(p,P)
            = \int_q \mathbf{K}(p,q,P)_{\alpha\gamma,\beta\delta} \\
            & \qquad \times\left[ S(q_+)\,\mathbf\Gamma^{(\mu)}(q,P)\,S^T(-q_-)\right]_{\gamma\delta}\,,
            \end{split}
\end{equation}
which depend on the quark-quark interaction kernel $\mathbf{K}$.
Here, $P$ with $P^2 = -m_\text{dq}^2$ is the total diquark momentum, 
$p$ and $q$ are the relative momenta between the quarks,
and $\pm q_\pm = \pm q + (1\pm \sigma) P/2$ are the quark momenta
with an arbitrary momentum partitioning parameter $\sigma \in [-1,1]$.
Like above, we suppress the flavor labels to keep the expressions manageable;
e.g., for an $nc$ diquark amplitude one  propagator in Eq.~\eqref{bse-diquark}
corresponds to a light quark and the other to a charm quark.

We work in Landau gauge and use a rainbow-ladder truncation, 
where the $qq$ kernel is approximated by gluon exchange.
This amounts to the replacements
\begin{equation}
\begin{split}
   & Z_{1f} g^2 \Gamma^\nu_{\text{qg}}(q,p) D^{\mu\nu}(k) \to Z_2^2\,\frac{4\pi\alpha(k^2)}{k^2}\,T^{\mu\nu}_k i\gamma^\nu\,, \\
   & \mathbf{K}(p,q,P)_{\alpha\gamma,\beta\delta} \to Z_2^2\,\frac{4\pi\alpha(k^2)}{k^2}\,i \gamma^\mu_{\alpha\gamma} T^{\mu\nu}_k i\gamma^\nu_{\beta\delta} 
\end{split}
\end{equation}
in the quark DSE and diquark BSE,
where the transverse projector for the gluon is $T^{\mu\nu}_k = \delta^{\mu\nu} - k^\mu k^\nu / k^2$.
In this way, the gluon propagator and quark-gluon vertex combine into an effective interaction $\alpha(k^2)$
multiplying the tree-level vertices. The quark-antiquark analogue of the interaction kernel $\mathbf{K}$, 
which appears in the corresponding meson BSE,
is then related to the quark self-energy by the axialvector Ward-Takahashi identity, which ensures the correct implementation
of chiral symmetry and its dynamical breaking pattern. 
As a consequence, the meson and diquark BSEs are identical up to a color factor in front of the kernel, which is $4/3$ for the meson BSE
and $2/3$ for the diquark BSE. This provides the link between pseudoscalar mesons and scalar diquarks, vector mesons and axialvector diquarks, etc.,
discussed in Sec.~\ref{sec:parameters}. 

For the effective interaction we employ the Maris-Tandy interaction~\cite{Maris:1999nt,Maris:1997tm}
\begin{equation}\label{mt}
   \alpha(k^2) = \pi \eta^7 x^2 e^{-\eta^2 x} + \alpha_\text{UV}(k^2)\,,
\end{equation}
with $x=k^2/\Lambda^2$, $\Lambda = 0.74$~GeV and $\eta = 1.8$.
The scale parameter $\Lambda$ is fixed to reproduce the experimental decay constant $f_\pi$.
A variation of the parameter $\eta \in [1.6, 2.0]$ changes the shape of $\alpha(k^2)$
at momenta $k^2 \lesssim 2~\text{GeV}^2$ substantially but leaves many hadron observables unchanged.
This implies that the actual shape of the interaction is not important and only its integrated strength
is relevant to describe the nonperturbative properties. The UV term
\begin{equation}
   \alpha_\text{UV}(k^2) = \frac{ 2 \pi \gamma_m \left( 1 - e^{- k^2/\Lambda_0^2} \right) }{\textrm{ln} \left[ e^2 -1 + \left( 1 + k^2/\Lambda_{\textrm{QCD}}^2 \right)^2 \right]} 
\end{equation}
with $\Lambda_0 = 1$~GeV, $\Lambda_{QCD} = 0.234$~GeV and $\gamma_m = 12/25$
ensures the correct perturbative running but is otherwise not  essential.
The Maris-Tandy interaction and similar parametrizations~\cite{Qin:2011dd} have been extensively
used in the calculation of meson, baryon and tetraquark properties, see~\cite{Maris:2005tt,Krassnigg:2009zh,Eichmann:2016yit,Hoffer:2024fgm} and references therein.

	\subsection{Quarks in the complex plane} \label{sec:q-complex}

The meson, diquark and quark-diquark BSEs sample the quark propagator for complex quark momenta $p^2 \in \mathds{C}$
inside parabolas. For example,
in the diquark BSE~\eqref{bse-diquark} the squared quark momenta are given by
\begin{equation}\label{qpm2-ex}
   (\pm q_\pm)^2 = q^2 - \frac{(1\pm\sigma)^2}{4}\,m_\text{dq}^2 \pm (1\pm\sigma)\,q\cdot P\,,
\end{equation}
where $q\cdot P = im_\text{dq} \sqrt{q^2}\,z$ and $z = \hat{q}\cdot\hat{P} \in [-1,1]$
is the cosine of an angle (the hat denotes a normalized four-momentum). Writing
\begin{equation}
   a = \sqrt{q^2} \geq 0\,, \quad
   b = \frac{1\pm \sigma}{2}\,m_\text{dq} \geq 0\,,
\end{equation}
Eq.~\eqref{qpm2-ex} has the structure $(\pm q_\pm)^2 = a^2 - b^2 \pm 2iab z$
and hence describes the interior of a parabola $(a\pm ib)^2$ with apex $-b^2$ on the real axis.
For $b=0$ the parabola reduces to the positive real axis.
Thus, for any $m_\text{dq} > 0$ one needs the quark dressing functions in Eq.~\eqref{qprop}
for complex momentum variables. 

To solve the quark DSE~\eqref{quark-dse} for complex $p^2 \in \mathds{C}$,
we employ the Cauchy method described in~\cite{Krassnigg:2008bob,Fischer:2008sp}.
We integrate over the gluon momentum $k$ instead of the quark momentum $q$, such that $k^2$ and $\alpha(k^2)$ are always real.
Instead, the  quark momentum $q^2$ in the loop becomes complex and lies inside a parabola defined by the external point $p^2$.
We then solve the quark DSE iteratively on a complex parabola for $p^2 \in \mathds{C}$,
and in each iteration step we use the Cauchy formula to obtain the propagator for $q^2 \in \mathds{C}$ inside that parabola
which appears in the loop integral.
At large $q^2$ we close the parabola by a vertical line and determine the propagator
beyond that value by fitting to the known perturbative behavior.

The Cauchy method is extremely robust and also more reliable compared to other methods
for calculating the propagator in the complex plane.
The Schlessinger extrapolation, which amounts to continued fractions and thus rational extrapolations,
can produce spurious poles when analytically continued deep into the complex plane.
The direct method (`one more iteration'), where complex $p^2$ values are plugged into Eq.~\eqref{quark-dse}
and the DSE is solved once more using the converged propagator solution for real $q^2$, 
is only applicable for the Maris-Tandy interaction, whose
$k^4$ infrared behavior cancels the $1/k^2$ singularities from the gluon and  transverse projector.

On the other hand, those methods are superior for computing the quark propagator beyond the nearest singularities in $p^2$, 
which are dynamically generated by the DSE, or even in the whole complex plane.
In the rainbow-ladder truncation the nearest singularities are typically complex conjugate poles,
but their location changes with the shape parameter $\eta$. At the lower end of the interval, $\eta \sim 1.6$,
the complex poles merge to a real pole. The fact that many hadron properties are insensitive to $\eta$ thus also 
implies that the actual singularity structure of the quark propagator has little impact on observables.

The minimal implementation of the Cauchy method is only applicable up to the nearest singularities.
The parabola that intersects those singularities defines the quark pole mass $m_q^\text{pole}$ in Table~\ref{tab:mesons-diquarks};
the apex of that parabola is $p^2 = -(m_q^\text{pole})^2$. Comparing with the apex of the parabola on which the BSE is solved, $p^2 = -b^2$, 
this yields the constraint $|b| < m_q^\text{pole}$ and thus
\begin{equation}\label{mdq-constraint}
    m_\text{dq} < \frac{2m_q^\text{pole}}{1\pm \sigma}\,.
\end{equation}
Therefore, the quark singularities provide constraints on the largest diquark mass that can be reached.

Eq.~\eqref{mdq-constraint} further implies that one can optimize the momentum partitioning parameter $\sigma \in [-1,1]$
to maximize the diquark mass $m_\text{dq}$. Rewriting it as
\begin{equation}
    m_\text{dq} < f(\sigma) = \min\left\{ \frac{2m_q^\text{pole}}{1 + \sigma}\,, \,  \frac{2m_q^\text{pole}}{1 - \sigma} \right\},
\end{equation}
one must determine the value of $\sigma$ that maximizes $f(\sigma)$.
For equal quark masses this entails equal momentum partitioning $\sigma = 0$ and thus $m_\text{dq} < M_\text{max} = 2m_q^\text{pole}$,
with $M_\text{max}$ given in Table~\ref{tab:mesons-diquarks}.
For unequal quark pole masses $m_1$ and $m_2$, e.g., for light and charm quarks, the optimal value is
\begin{equation}\label{mdq-constraint-2}
   \sigma = \frac{m_1 - m_2}{m_1 + m_2} \quad \Rightarrow \quad m_\text{dq} < M_\text{max} = m_1 + m_2\,.
\end{equation}
While $\sigma$ is arbitrary and different choices for $\sigma$ cannot change $m_\text{dq}$,
the diquark amplitudes calculated from the BSE depend on it. Therefore, when implemented in the quark-diquark BSE,
the quark momenta emanating from a diquark amplitude must depend on the same $\sigma$.
Moreover, similar constraints as in Eq.~\eqref{mdq-constraint} arise in the quark-diquark BSE, where one has various combinations
of pole conditions for quarks and diquarks with different flavors. 

	\subsection{Diquark tensor basis} \label{sec:dq-basis}

    To solve the diquark BSEs in Eq.~\eqref{bse-diquark}, we must specify the structure of the diquark amplitudes.
    Their general form is that of Eq.~\eqref{diquark-BSA}, where the flavor wave functions are given in Table~\ref{fig:dq-flavor}.
    The remaining Lorentz-Dirac part can be expanded in a basis similar to Eqs.~(\ref{phi-decomp-12}--\ref{phi-decomp-32}),
    \begin{equation}\label{dq-onb}
       \mathbf{\Gamma}^{(\mu)}(p,P) = \sum_k h_k(p^2,z)\,\rho_k^{(\mu)}(p,P)\,,
    \end{equation}
    where the diquark dressing functions $h_k$ depend on the squared relative momentum $p^2$ and the angular variable $z = \hat{p}\cdot\hat{P} \in [-1,1]$.
    
    In our calculations we include the full Lorentz-Dirac tensor bases allowed by Poincaré covariance.
    This entails four tensors for scalar and pseudoscalar diquarks and eight tensors for axialvector and vector diquarks.
    Using Gram-Schmidt orthogonalization, one can write down a complete basis by defining~\cite{Eichmann:2011aa,Eichmann:2026ttr}
    \begin{equation}
       d^\mu = \hat{P}^\mu\,, \quad r^\mu = \widehat{p_\perp}^\mu\,, \quad p^\mu_\perp = T^{\mu\nu}_P\,p^\nu\,,
    \end{equation}
    where $T^{\mu\nu}_P = \delta^{\mu\nu} - \hat{P}^\mu \hat{P}^\nu$ is the transverse projector with respect to the diquark momentum $P$.
    Then $d$ and $r$ are unit vectors with $d^2 = r^2 = 1$ and $d\cdot r = 0$.
    A complete, orthonormal basis for the scalar and pseudoscalar diquark amplitudes is then given by
    \begin{equation}\label{dq-onb-1}
       \rho_k \in  \left\{ \mathds{1}\,, \; \slashed{r}\,, \; \slashed{d}\,, \; \slashed{r}\,\slashed{d} \right\} \times \left\{ \gamma_5 C, \, C \right\},
    \end{equation}
    where $\gamma_5 C$ and $C$ apply to the scalar and pseudoscalar diquark, respectively, and $C = \gamma^4 \gamma^2$ is the charge-conjugation matrix 
    (see Appendix~\ref{appendix: Euclidean metric}).
    These tensors are orthonormal with respect to $\tfrac{1}{4} \,\text{Tr}\left\{ \conjg\rho_k\,\rho_l\right\} = \delta_{kl}$,
    where $\conjg\rho_k(p,P) = C \rho_k(-p,-P)^T C^T$ is the charge-conjugate amplitude.
    For the axialvector and vector diquarks, we define the doubly-transverse $\gamma$-matrices
    \begin{equation}
       \gamma^\mu_{\perp\perp} = T^{\mu\nu}_r\,T^{\nu\sigma}_P\,\gamma^\sigma = \gamma^\mu - d^\mu \slashed{d} - r^\mu \slashed{r}\,,
    \end{equation}
    which implies $\gamma^\mu_{\perp\perp}\gamma^\mu_{\perp\perp}=2$ and $r\cdot \gamma_{\perp\perp} = d\cdot \gamma_{\perp\perp} = 0$.
    A complete, orthonormal basis is then given by
    \begin{equation}\label{dq-onb-2}
       \rho_k^\mu \in \left\{ \frac{\gamma^\mu_{\perp\perp}}{\sqrt{2}}\,, \; r^\mu \right\} \times 
       \left\{ \mathds{1}\,, \; \slashed{r}\,, \; \slashed{d}\,, \; \slashed{r}\,\slashed{d} \right\} \times \left\{ C, \, \gamma_5 C \right\},
    \end{equation}
    where $C$ and $\gamma_5 C$ apply to the axialvector and vector diquark, respectively, and the  orthonormality relation is
    $\tfrac{1}{4} \,\text{Tr}\left\{ \conjg\rho_k^\mu\,\rho_l^\mu\right\} = \delta_{kl}$
    with $\conjg\rho_k^\mu(p,P) = -C \rho_k^\mu(-p,-P)^T C^T$.
    
    Using these tensor bases, it is straightforward to solve the diquark BSEs~\eqref{bse-diquark}.
    This yields the  dressing functions $h_k(p^2,z)$ as well as the masses $m_\text{dq}$ of the diquarks,
    which are listed in Table~\ref{tab:mesons-diquarks}.
    As explained in Sec.~\ref{sec:parameters}, we further multiply the kernels of  the pseudoscalar and vector diquark BSEs with factors $c_n$, $c_s$ or $c_c$
    depending on the diquark content to mimic effects beyond rainbow-ladder.
    
    \subsection{Diquark normalization} 
    
    The overall normalization of the diquark amplitudes cannot be determined by the homogeneous BSE~\eqref{bse-diquark}
    but follows from the canonical normalization condition, which is derived from the two-quark scattering equation. The latter is
    schematically written as
    \begin{equation}\label{scattering-eq}
       \bT = \bK + \bK\,\bG_0 \bT \quad \Leftrightarrow \quad \bT^{-1} = \bK^{-1} - \bG_0\,,
    \end{equation}
    where $\bT$ is the two-body scattering matrix that reduces to $\bT \to  \bGamma\,\conjg{\bGamma} / (P^2 + m_\text{dq}^2)$
    at a given diquark pole, $\bK$ is the $qq$ kernel, and $\bG_0$ is the product of the two dressed quark propagators.
    At the pole, comparing the residues on both sides of the equation  yields the homogeneous diquark BSE $\bGamma = \bK\,\bG_0 \bGamma$.
    The canonical normalization condition then follows from evaluating the derivative $d\bT/dP^2 = \bT' = - \bT\,(\bT^{-1})'\, \bT$ at the pole
    and comparing the most singular terms, which yields
    \begin{equation}\label{dq-normalization-0}
       \conjg{\bGamma}\,(\bT^{-1})' \,\bGamma = 1\,.
    \end{equation}   
    This can be cast in a more convenient form by writing the homogeneous BSE as $\bK\,\bG_0 \bGamma = \lambda(P^2)\,\bGamma$, 
    where $\lambda(P^2)$ is the eigenvalue of the BSE that becomes 1 at the pole. Thus $\bK^{-1} \bGamma = \bG_0\,\bGamma/\lambda$,
    and from Eq.~\eqref{scattering-eq}: $\conjg{\bGamma}\,\bT^{-1} \bGamma = (\lambda^{-1} - 1)\,\conjg{\bGamma}\,\bG_0 \bGamma$.
    If we now take the derivative at the pole, only the term $\conjg{\bGamma}\,(\bT^{-1})' \,\bGamma$ survives and
    together with Eq.~\eqref{dq-normalization-0} yields the Nakanishi normalization~\cite{Nakanishi:1969ph} $-\lambda'\,\conjg{\bGamma}\,\bG_0 \bGamma = 1$,
    or written out explicitly:
    \begin{align}\label{dq-normalization}
       &-\frac{d\lambda(P^2)}{dP^2} \,\mN(P^2) \Big|_{P^2 = -m_\text{dq}^2} \stackrel{!}{=} 1\,, \\
       & \mN^{(\mu\nu)}(P^2) = \text{Tr} \int_p \conjg{\bGamma}^{(\mu)}(p,P)\,S(q_+)\,\bGamma^{(\nu)}(p,P)\,S^T(-q_-)  \,. \nonumber
    \end{align}
    This only requires the derivative of the eigenvalue at the pole, which is already known from the solution of the diquark BSE. 
    For axialvector and vector diquarks, $\mN = T^{\mu\nu}_P \mN^{\mu\nu}/3$ to project out the transverse component.
    In addition, for equal-mass diquarks we include a factor $1/2$ in the integral for $\mN^{(\mu\nu)}$, which absorbs a factor $2$ that would otherwise appear
    in the quark-diquark kernel~\eqref{qdq-bse} for equal-mass diquarks.

	\subsection{Offshell diquarks and diquark propagator} \label{sec:dq-offshell}

    The strategy described in the previous subsections is sufficient for solving the onshell diquark BSEs.
    While the diquark BSEs determine the diquark amplitudes only
    at the diquark pole positions, the derivation of the quark-diquark BSE~\eqref{qdq-bse} from the original three-body equation
    relies on the approximation
    \begin{equation}\label{t-matrix-ansatz}
       \bT(p,q,P) \approx \!\!\!\!\sum_\text{diquarks}\!\! \bGamma^{(\mu)}(p,P)\,D^{(\mu\nu)}(P^2)\,\conjg{\bGamma}^{(\nu)}(q,P)
    \end{equation}
    for the $qq$ scattering matrix $\bT$, which should hold for \textit{any} values of the momenta and hence  also for offshell momenta $P^2 \neq m_\text{dq}^2$.
    Here, $D^{(\mu\nu)}$ are the diquark propagators that will be discussed below. 
    The full dynamical information is therefore stored in the onshell diquark dressing functions $h_k(p^2,z)$ in Eq.~\eqref{dq-onb},
    which are computed at the timelike pole positions,
    but we must still ensure that their offshell continuation for general $P^2$ does not lead to unintended consequences for general momenta.
    
    Moreover, in the quark-diquark BSE all diquark momenta become complex for the same reasons as in Sec.~\ref{sec:q-complex}, i.e.,
    they depend on the total baryon momentum which is onshell and thus complex.
    Therefore, for a diquark amplitude dressing $h_k(p^2,z)$ both $p^2$ and $z$ become complex, as does the total momentum $P^2$ in the propagator.
     The squared momenta $p^2$ and $P^2$ are again tested inside parabolas in the complex plane.
     To obtain the amplitudes for complex $p^2$, we solve the onshell diquark BSEs~\eqref{bse-diquark}  once again for $p^2 \in \mathds{C}$
    using the converged solutions.
    Complex $P^2$ does not affect the diquark dressing functions $h_k(p^2,z)$, because they are only determined
    at the pole positions $P^2 = -m_\text{dq}^2$, but we  need to calculate the diquark propagator for $P^2 \in \mathds{C}$.
    The most unpleasant case is the angular dependence for complex~$z$: the onshell amplitudes are calculated for $z\in [-1,1]$ and 
    by analytic continuation via Chebyshev expansions one can  reach complex values $|z|<1$,
    but the quark-diquark BSE tests them also for $|z|>1$.

    To address these questions, we first convert the dressing functions $h_k(p^2,z)$,
    which correspond to the orthonormal bases in Eqs.~\eqref{dq-onb-1} and~\eqref{dq-onb-2}, 
    into the non-orthogonal bases
    \begin{equation}\label{tensorbasis-new}
    \begin{split} 
       \left\{ \mathds{1}\,, \; i\slashed{P}\,, \; i\slashed{p}\,, \; [\slashed{p},\slashed{P}] \right\} &\times \left\{ \gamma_5 C, \, C \right\}, \\
       \begin{array}{rl}
       \Big\{ \gamma^\mu, \, i[\gamma^\mu,\slashed{p}], \, i[\gamma^\mu,\slashed{P}], \,  i[\gamma^\mu,\slashed{p},\slashed{P}],& \!\!\!\! \\
       ip^\mu\,, \; p^\mu \slashed{p}\,, \; p^\mu \slashed{P}\,, \; p^\mu [\slashed{p},\slashed{P}]& \!\!\!\!\Big\} 
       \end{array} \!\! &\times \left\{ C, \, \gamma_5  C \right\}.
    \end{split}
    \end{equation}   
    Labelling these tensors by $\bm{S}_{1\dots 4}$, $\bm{P}_{1\dots 4}$, $\bm{A}^{\mu}_{1\dots 8}$ and $\bm{V}^{\mu}_{1\dots 8}$
    for the scalar, pseudoscalar, axialvector and vector cases, respectively, we furthermore attach a factor $p\cdot P$ to
    $\bm{S}_3$, $\bm{P}_2$, $\bm{V}^\mu_{2,7}$ and $\bm{A}^\mu_{1,2,4,6}$.
    This has several advantages. 
    First, these bases are free of kinematic singularities
    and thus automatically avoid any kinematic problems that might arise 
    from the normalized tensors and transverse projectors in the orthonormal bases.
    Second, the $i$ factors ensure that all dressing functions are real for $p^2 > 0$.
    
    Third and most importantly, the resulting tensors including the $p\cdot P$ factors, which we denote collectively by $\bm{T}_i^{(\mu)}$, 
     all have definite symmetry under quark exchange,
    $\bm{T}_i(p,P) = -\bm{T}_i(-p,P)^T$ and
     $\bm{T}_i^\mu(p,P) = \bm{T}_i^\mu(-p,P)^T$.
    For equal-mass diquarks, the Pauli antisymmetry of the full diquark amplitudes including flavor and color  
    then implies that the corresponding dressing functions must  be even in the angular variable $z$.
    In practice, it turns out that they are almost independent of $z$ and hence depend on $p^2$ only.
    This avoids the problem of complex $z$ from the start: 
    because the $z$ dependencies are negligible, the restriction to  zeroth Chebyshev moments 
    is an excellent approximation. For unequal-mass diquarks, which do not satisfy the Pauli antisymmetry,
    this is no longer true but even in those cases the $z$ dependencies in the bases~\eqref{tensorbasis-new} are rather mild.
    
    The drawback of Eq.~\eqref{tensorbasis-new} is that at large offshell momenta $P^2$
    the tensors with the highest powers in $P$ become dominant.
    This is certainly an unintended consequence, because at the diquark pole positions the leading diquark tensors
    are the momentum-independent ones like $\gamma_5C$, $\gamma^\mu C$, etc. To remedy this,
    we multiply each instance of $P^\mu$ in Eq.~\eqref{tensorbasis-new}, including the $p\cdot P$ factors,
    by $1/\sqrt{x+2}$, where $x = P^2/m_\text{dq}^2$ and $m_\text{dq}$ is the respective diquark mass.
    This does not change anything at the pole ($x=-1$), but induces suppression at large $P^2$.
    In addition, we multiply all tensors apart from $\mathds{1}$ and $\gamma^\mu$ by a factor $1/(x+2)$,
    which ensures that for large $P^2$ only the leading tensors survive.
    The results in the baryon sector are not overly sensitive to these suppression factors
    because their effects are largely compensated by the diquark propagators, to which we turn next.
    
    To obtain the diquark propagators $D^{(\mu\nu)}$, 
    one multiplies  Eq.~\eqref{t-matrix-ansatz} from the right with $\bT^{-1} \bGamma$ and uses the orthogonality of the different diquark amplitudes.
    This yields
    \begin{equation}\label{dq-prop}
       D^{-1} = \conjg{\bGamma}\,\bT^{-1} \bGamma = (\lambda^{-1} - 1)\,\mN\,,
    \end{equation}
    where $\mN = \conjg{\bGamma}\,\bG_0 \bGamma$ is the same integral that appears in the diquark normalization~\eqref{dq-normalization}.
    Therefore, $D^{-1}$  vanishes at the pole, 
    and its derivative with respect to $P^2$ is 1 by the canonical normalization condition,
    so that $D \sim 1/(P^2 + m_\text{dq}^2)$ in the vicinity of the pole.
    At large $P^2$, the propagators do not fall off with $1/P^2$ but  become constant.
    This is another  consequence of Eq.~\eqref{t-matrix-ansatz}, which for large $P^2$ should reproduce the two-body kernel, i.e., $\bT \to \bK$.
    Therefore, the diquark propagators calculated from~\eqref{dq-prop} ensure not only the correct pole behavior but
    effectively also the  large-momentum behavior. 
    This consistency is indeed crucial for the quark-diquark BSE, where two diquark amplitudes always appear in combination with a diquark propagator. 
    
    In practice, we calculate the integral $\mN(P^2)$ for general $P^2$ using the offshell continuation of the amplitudes described above. However,
    computing the eigenvalue $\lambda(P^2)$ is much harder as it would entail solving the diquark BSEs
    for many complex $P^2$ values inside a parabola. Therefore, for the term $\lambda^{-1} \mN$ in Eq.~\eqref{dq-prop} we employ a different strategy~\cite{Eichmann:2009zx}.
    Note that in the onshell limit $P^2 \to -m_\text{dq}^2$ we have
    \begin{equation}
    \begin{split}
       \left(\lambda^{-1}\mN\right)_\text{on} &= \mN_\text{on} =: m_\text{dq}^2 \,\alpha\,, \\
       \left( \lambda^{-1}\mN\right)'_\text{on} &= ( \mN' - \lambda' \mN )_\text{on} = 1 + \mN'_\text{on} =: \beta
    \end{split}
    \end{equation} 
    because $(-\lambda' \mN)_\text{on} = 1$ from the normalization condition. 
    Here the prime denotes again the derivative $d/dP^2$.
    $\alpha$ and $\beta$ are dimensionless numbers 
    determined by $\mN_\text{on}$ and $\mN'_\text{on}$.
    Then we can write
    \begin{equation}
       \lambda^{-1}\mN = m_\text{dq}^2 \left( \alpha + \beta\,F(x)\right), \quad x = \frac{P^2}{m_\text{dq}^2}\,,
    \end{equation}
    where the dimensionless function $F(x)$ must satisfy $F(-1) = 0$ and $F'(-1) = 1$.
    A rational form that satisfies these properties is
    \begin{equation}
       F(x) = \frac{1}{\gamma} \left( 1 + \frac{-1+(\gamma-n)(1+x)}{(x+2)^n}\right).
    \end{equation}
    Matching this to the actual calculations of $\lambda(P^2)$ and $\mN(P^2)$ yields 
    $\gamma\approx 4$, $n=3$ for scalar diquarks,
    $\gamma\approx 3$, $n=2$ for pseudoscalar diquarks and $\gamma\approx 2$, $n=2$ for axialvector and vector diquarks,
    which is what we use to compute $\lambda^{-1}\mN$ and thus the diquark propagators.

	\subsection{Diquark amplitudes beyond the contour limit} \label{sec:dq-beyond-contour}    

    One remaining practical issue is that the diquark masses obtained from the diquark BSE
    frequently lie above the limit $M_\text{max}$ defined by Eqs.~\eqref{mdq-constraint} and~\eqref{mdq-constraint-2}.
    This is always the case for the pseudoscalar and vector diquarks but it can also
    happen for heavy-light scalar and axialvector diquarks, as is visible in Table~\ref{tab:mesons-diquarks}.
    While extrapolating the diquark masses is straightforward, the quark-diquark BSE also relies
    on the diquark amplitudes, which therefore cannot be calculated directly.
    A clean solution would require contour deformations which is beyond the scope of our work.
    
    Here we implement a different strategy. Consider Fig.~\ref{fig:ns-ev}, which shows the ground-state eigenvalue
    for the $nc$ axialvector diquark. The diquark BSE is solved for different $M$, 
    and the  eigenvector at each $M$ is the corresponding  diquark amplitude.
    Let us assume that the eigenvectors do not vary strongly with the mass and only their normalization
    changes with $M$, so that $\bGamma(M) \approx g(M)\,\bGamma_0$ where $\bGamma_0$ is the
    unnormalized eigenvector for some diquark. 
    We can  read off $\bGamma_0$ at a mass $M < M_\text{max}$,
    which is equivalent to placing a factor $c>1$ in front of the BSE kernel to increase the $qq$ interaction strength
    and reduce the diquark mass. If the original eigenvalue satisfies $\lambda(M) = 1$ at the original mass $M_1$,
    the new eigenvalue must satisfy $c \lambda(M) = 1$ at the new mass $M_2$.
    The integral $\mN$ from Eq.~\eqref{dq-normalization} that enters in the diquark propagator can then also be written as $\mN(M) = g(M)^2\,\mN_0$, 
    and from $D^{-1} = (\lambda^{-1} - 1)\,\mN$ we obtain
    \begin{equation}
       \frac{g_2^2 \,D_2(P^2)}{g_1^2 \,D_1(P^2)} = c \,\frac{1-\lambda(P^2)}{1-c\lambda(P^2)} \approx c \,\frac{P^2+M_1^2}{P^2 + M_2^2}\,,
    \end{equation}
    where $\{g_1, D_1(P^2)\}$ and $\{g_2, D_2(P^2)\}$ are the normalizations and diquark propagators corresponding to the masses $M_1$ obtained 
    from $\lambda$ and $M_2$ obtained from $c\lambda$.
    This can be realized by setting $g_2 = \sqrt{c}\,g_1$ and $D_2 = D_1 (P^2 + M_1^2) / ( P^2 + M_2^2)$.
    
    Therefore, if a diquark mass lies above $M_\text{max}$, we solve the BSE with a factor $c$ in the kernel
    to push the mass below $M_\text{max}$, and we  then calculate the diquark normalization
    and  propagator as previously described. When implementing that diquark amplitude in the quark-diquark BSE,
    we `undo' this operation by dividing the diquark amplitude by $1/\sqrt{c}$ and replacing the propagator poles.
    We have checked this procedure for certain baryons by using different diquark masses below $M_\text{max}$ 
    and found the changes in the baryon mass to be negligible.

	\section{Quark-diquark BSE}    
	\label{subappendix: Singularities restrictions}

   In this appendix we provide more details on the quark-diquark BSE kinematics in Eq.~\eqref{qdq-bse} and Fig.~\ref{fig:qdq-bse}.
   The quark momenta $p_q$, $k_q$ and diquark momenta $p_d$, $k_d$ are 
\begin{equation}\label{bse-momenta}
\begin{aligned}
    p_q &= p + \frac{1+\varepsilon}{2}\,P\,, &
    k_q &= k + \frac{1+\varepsilon'}{2}\,P\,, \\
    p_d &= -p + \frac{1-\varepsilon}{2}\,P\,, &
    k_d &= -k + \frac{1-\varepsilon'}{2}\,P\,.
\end{aligned}
\end{equation}
Here, $p$ and $k$ are the external and internal relative momenta and $P$ is the total onshell baryon momentum with $P^2 = -M_B^2$.
We included  different momentum partitionings $\varepsilon, \varepsilon' \in [-1,1]$ for the external and internal momenta, because
these can be independent for quark-diquark amplitudes with different flavor content.
An example is the  $\Sigma_c$ in Fig.~\ref{fig: Sigma_c BSE matrix}, where the $(nn)c$ and $(nc)n$ amplitudes
can have different momentum partitionings.
From Eq.~\eqref{bse-momenta}, the exchanged quark momentum is
\begin{equation}\label{bse-momenta-2}
   q = p_d - k_q = k_d - p_q = -p - k - \frac{\varepsilon + \varepsilon'}{2}\,P\,.
\end{equation}
The relative momenta $p_r$, $k_r$ in the diquark amplitudes follow from
\begin{equation}
\begin{aligned}
    k_q &= p_r + \frac{1+\sigma}{2}\,p_d\,, &
    p_q &= k_r + \frac{1+\sigma'}{2}\,k_d\,, \\
    q &= -p_r + \frac{1-\sigma}{2}\,p_d\,, &
    q &= -k_r + \frac{1-\sigma'}{2}\,k_d\,.
\end{aligned}
\end{equation}
Here, $\sigma$ and $\sigma'$ are the  momentum partitionings attached to the diquark amplitudes with relative momenta $p_r$ and $k_r$, respectively,
which are determined in the course of solving the diquark BSE (see Eqs.~(\ref{mdq-constraint}--\ref{mdq-constraint-2}).
Together with Eqs.~(\ref{bse-momenta}--\ref{bse-momenta-2}), we arrive at
\begin{equation}
\begin{aligned}
   p_r &= k + \frac{1+\sigma}{2}\,p + \frac{1+\varepsilon + 2\varepsilon' - \sigma(1-\varepsilon)}{4}\,P \,, \\
   k_r &= p + \frac{1+\sigma'}{2}\,k + \frac{1+2\varepsilon + \varepsilon' - \sigma'(1-\varepsilon')}{4}\,P\,.
\end{aligned}
\end{equation}

Like in Sec.~\ref{sec:q-complex}, we can exploit the freedom in choosing the momentum partitioning parameters 
to maximize $M_\text{max}$, which is the largest reachable baryon mass for which the quark-diquark BSE can be solved directly;
these are the horizontal red lines in the results plots of Sec.~\ref{sec: Results}. Because the relative momenta $p$ and $k$ are real and 
the onshell momentum $P$ is complex, every momentum above has the form $l_\mu = a\,e_\mu + ib \,e_\mu'$,
where $a, b \in \mathds{R}$ and $e_\mu$, $e_\mu'$ are unit vectors with $e\cdot e' \in [-1,1]$.
Therefore, the Lorentz invariant $l^2 = a^2 - b^2 +2iab (e\cdot e')$ is tested inside a parabola $(a\pm ib)^2$ with apex $-b^2$ on the real axis.
The condition to avoid the quark or diquark singularities from the respective propagators, 
which  lie on a parabola defined by $l^2 = -m_\text{sing}^2$, is thus
$|b| < m_\text{sing}$.

Let us exemplify this for the $\Sigma_c$ in Fig.~\ref{fig: Sigma_c BSE matrix}.
We write the equation structurally as
\begin{equation}
   \left( \Gamma_1 \atop \Gamma_2 \right) = \left( \begin{array}{cc} 0 & K_{12} \\ K_{21} & K_{22} \end{array}\right)\left( \Gamma_1 \atop \Gamma_2 \right),
\end{equation}
where $\Gamma_1$ is the $(nn)c$ amplitude with momentum partitioning $\varepsilon_1$ and $\Gamma_2$ is the $(nc)n$ amplitude with momentum partitioning $\varepsilon_2$.
The kernel matrix then depends on the light and charm quark propagators with pole masses $m_n$ and $m_c$ (we drop the label `pole' for brevity) 
and the $nn$ and $nc$ diquark propagators with diquark masses $m_{nn}$ and $m_{nc}$.
The combined condition from $K_{12}$, $K_{21}$ and $K_{22}$ is then
\begin{equation}\label{mmax-baryon}
\begin{split}
  M_B < \min\,\Big\{ \,&\frac{2m_c}{1+\varepsilon_1},\, \frac{2m_n}{1+\varepsilon_2}, \, \frac{2m_n}{|\varepsilon_1 + \varepsilon_2|},\,
                    \frac{m_c}{|\varepsilon_2|},\, \\
        &\frac{2m_{nn}}{1-\varepsilon_1}, \, \frac{2m_{nc}}{1-\varepsilon_2} \,\Big\}\,,
\end{split}
\end{equation}
where the first two conditions come from the quark momenta $k_q$, the next two from the exchange quark momenta $q$
and the last two from the diquark momenta $k_d$. This defines a function of $(\varepsilon_1, \varepsilon_2)$ 
whose maximum  $M_\text{max}$ determines the optimal momentum partitioning parameters.
For example, with the values in Table~\ref{tab:mesons-diquarks}, the relevant intersection is between the first and fifth condition in Eq.~\eqref{mmax-baryon},
which comes entirely from $K_{21}$ and yields $M_\text{max} = m_c + m_{nn}$.

	\bibliographystyle{apsrev4-2}
	\bibliography{references}

\end{document}